\documentclass[a4paper,11pt]{article}
\usepackage{jheppub}
\usepackage[T1]{fontenc}
\usepackage{lmodern}
\usepackage[utf8]{inputenc}
\usepackage{mathtools}
\usepackage{booktabs}
\usepackage{enumitem}
\setlist{itemsep=2pt,topsep=4pt}
\usepackage{tikz}
\usetikzlibrary{arrows.meta,positioning,calc,decorations.markings}
\usepackage{tikz-cd}
\tikzset{pole/.style={circle,fill=blue!65!black,inner sep=0pt,minimum size=5pt},
         pt/.style={circle,fill=black!25,inner sep=0pt,minimum size=2.2pt},
         box/.style={draw,rounded corners=2pt,align=flush center,inner sep=5pt,font=\small}}

\newcommand{\ga}{\gamma^{(2)}}
\newcommand{\gr}{\gamma_r}
\newcommand{\gtr}{\widetilde{\gamma}_r}
\newcommand{\Gtr}{\widetilde{\Gamma}_r}

\newcommand{\Z}{\mathbb{Z}}
\newcommand{\R}{\mathbb{R}}
\newcommand{\C}{\mathbb{C}}
\newcommand{\red}[1]{\langle #1\rangle}

\newcommand{\sw}{\sqrt{\omega_1\omega_2}}

\title{An elliptic beta integral on \texorpdfstring{$L(r,-1)\times S^1$}{L(r,-1)xS1} and its applications}

\author[b,\frac{1}{b}]{\c{S}ahin \c{C}etin,}
\author[b,r]{Ilmar Gahramanov}
\author[b,\frac{1}{b}]{and Do\u{g}a Sa\u{g}lam}

\affiliation[b]{Department of Physics, Bo\u{g}azi\c{c}i University, 34342 Bebek, Istanbul, T\"urkiye}
\affiliation[\frac{1}{b}]{Department of Mathematics, Bo\u{g}azi\c{c}i University, 34342 Bebek, Istanbul, T\"urkiye}
\affiliation[r]{Center for Mathematics and its Applications, Khazar University, Mehseti St.\ 41, AZ1096, Baku, Azerbaijan}

\emailAdd{sahin.cetin@std.bogazici.edu.tr}
\emailAdd{ilmar.gahramanov@bogazici.edu.tr}
\emailAdd{doga.saglam@std.bogazici.edu.tr}

\abstract{We study the elliptic lift of the sum-residue lens block, which describes a chiral multiplet on $L(r,-1)\times S^1$. We prove the corresponding elliptic beta integral, in which the R-symmetry twist fixes the sum of the holonomy labels. From it we derive a $W(E_7)$ transformation and a lens version of the $W(F_4)$ symmetry of van de Bult, interpreted as S-duality of the $SU(2)$ theory with four flavors. Limits of the integral include a lens hyperbolic beta integral, the one-loop determinants of the topologically twisted index on $S^2\times S^1$ and lens basic hypergeometric integrals. Via the gauge/YBE correspondence we obtain a master solution of the star-triangle relation, whose quasi-classical limit couples Q4 to a $\Z_r$ spin model. Finally, we propose a determinant formula for hypergeometric $\tau$-functions of the elliptic Painlev\'e equation.}


\begin{document}
\maketitle
\flushbottom

\section{Introduction}

The elliptic beta integral is the top-level identity of the theory of elliptic hypergeometric integrals \cite{Spiridonov:2004short}, see \cite{Rosengren:2016qtr} for an introduction and \cite{Rosengren:2017ujl} for its generalizations to root systems. In gauge theory it is the equality of the superconformal indices \cite{Romelsberger:2005eg,Kinney:2005ej} of the four-dimensional $\mathcal N=1$ $SU(2)$ theory with six fundamental chiral multiplets and of the Wess-Zumino model of its fifteen mesons \cite{Dolan:2008qi,Spiridonov:2009za}. In the gauge/YBE correspondence \cite{Spiridonov:2010em,Yamazaki:2012cp,Terashima:2012cx,Yamazaki:2013nra,Gahramanov:2015cva,Gahramanov:2017ysd,Gahramanov:2022qge}, see \cite{Yamazaki:2018xbx} for a review, the same identity gives the master solution of the star-triangle relation found by Bazhanov and Sergeev \cite{Bazhanov:2010kz}. Their solution contains the previously known solutions of this type as special cases, for example the Kashiwara-Miwa, chiral Potts and Faddeev-Volkov models. In the quasi-classical limit it gives the Q4 equation of the Adler-Bobenko-Suris list \cite{Bazhanov:2016ajm,Adler:2003abs}. Moreover, elliptic hypergeometric integrals with eight parameters give hypergeometric solutions of the elliptic Painlev\'e equation \cite{Kajiwara:2003ell,Rains:2005lkc,Noumi:2016tau}.

All these structures have lens space versions. On $L(r,1)\times S^1$ the elliptic beta integral is replaced by the rarefied elliptic beta integral \cite{Kels:2015bda,Spiridonov:2016uae}. It gives the lens master solution of the star-triangle relation, whose roots of unity limits contain the Kashiwara-Miwa, Fateev-Zamolodchikov and chiral Potts models \cite{Kels:2017vbc}. The $W(E_7)$ transformations of the lens sum/integrals with eight parameters were derived by Kels and Yamazaki \cite{Kels:2017toi}. The hyperbolic limit of the rarefied integral gives the lens hyperbolic beta integral and, after further limits, lens pentagon identities \cite{Gahramanov:2016ilb,Mullahasanoglu:2021xyf,Bag:2022kla,Mullahasanoglu:2024stv}. Kels and Yamazaki also constructed the corresponding lens $\tau$-functions of the elliptic Painlev\'e equation \cite{Kels:2018xnf}. Lens partition functions and their integrability properties were studied further in \cite{Sarkissian:2018ppc,Bozkurt:2020gyy,Catak:2021coz,Dede:2022ofo,Gahramanov:2022jxz,Mullahasanoglu:2023nes,Bulbul:2025ryz}. Degenerations of such identities to basic hypergeometric integrals with coupled continuous and discrete variables were studied by Gahramanov and Rosengren \cite{Gahramanov:2013rda,Gahramanov:2014ona,Gahramanov:2016wxi}, and the corresponding biorthogonal functions in \cite{Rosengren:2018plo}. Recently, a beta integral which does not appear to arise as a degeneration of the lens elliptic beta integral was obtained from gauge theory on $\mathbb{RP}^2\times S^1$ \cite{Gahramanov:2026iqe}.

In \cite{Cetin:2026ctu} we replaced the residue condition $a-c\equiv y\pmod r$ of the lens chiral block by $a+c\equiv y\pmod r$. We showed that the resulting sum-residue block describes a chiral multiplet on the lens space $L(r,-1)$, where the Killing spinor is invariant only after an R-symmetry twist. Using this block we proved a lens pentagon identity and the five-term relation of Alexandrov and Pioline \cite{Alexandrov:2015xir}. In this paper we study the elliptic lift of the sum-residue block, which describes a chiral multiplet on $L(r,-1)\times S^1$.

Jejjala, Lei, van Leuven and Li proposed an index on general lens spaces using modular factorization and studied the free chiral multiplet and SQED in that framework \cite{Jejjala:2022lrm}. Here we instead evaluate the $SU(2)$ theory with six fundamental chiral multiplets with the sum-residue projection. For this projection the elementary factors with exponents $(a,c)=(1,0)$ and $(0,1)$ carry the same label, while for the standard rarefied projection they carry opposite labels. Therefore for $r\ge3$ the two blocks are not related by a relabeling of the holonomy. The star-triangle and Painlev\'e constructions below follow the lens frameworks of \cite{Kels:2017vbc,Kels:2018xnf}, with the block replaced.

The point of departure is the elliptic beta integral on $L(r,-1)\times S^1$. We prove it by adapting the method of Spiridonov \cite{Spiridonov:2004short,Spiridonov:2016uae}. The R-symmetry twist fixes $\sum n_a\equiv-2\pmod r$, and in the normalized integral we choose representatives satisfying $\sum n_a=-2$. We then study several limits of this identity. The hyperbolic limit gives the $L(r,-1)$ lens hyperbolic beta integral. At fixed flux the large $r$ limit reproduces the one-loop determinants of the topologically twisted index on $S^2\times S^1$ \cite{Benini:2015noa}, while for the standard family the same limit gives the superconformal index. In the limit $p\to0$ we obtain a lens version of the Nassrallah-Rahman integral. We also obtain formal lens versions of the residue limits of van de Bult and Rains \cite{vandeBult:2009br,vandeBult:2013more}. Both are finite sums over holonomy sectors of basic hypergeometric integrals and series. The beta integral also implies the $W(E_7)$ transformation of the integral with eight parameters. With the argument of van de Bult \cite{vandeBult:2009F4} it gives a lens version of his $W(F_4)$ symmetry. Following Gadde, Pomoni, Rastelli and Razamat \cite{Gadde:2009kb}, we interpret the latter as S-duality of the $SU(2)$ theory with four flavors on $L(r,-1)\times S^1$. Here we use the $\mathcal N=1$ lens index of this theory.

In the gauge/YBE correspondence the new identity gives a master solution of the star-triangle relation. In this solution the two Boltzmann weights carry different R-twist charges, so crossing shifts the twist. At roots of unity our comparison of edge weights suggests that it gives the mirror images of the $\Z_{rN}$ models of \cite{Kels:2017vbc}. Following Bazhanov, Kels and Sergeev \cite{Bazhanov:2016ajm}, we also study its quasi-classical limit. At leading order one obtains the Q4 equation, and the lens space is invisible. At the next order the discrete holonomies form a $\Z_r$ spin model on the classical background, which satisfies its own star-triangle relation. Finally, following Kels and Yamazaki \cite{Kels:2018xnf}, we use the $W(E_7)$ transformation to propose a determinant formula for hypergeometric $\tau$-functions of the elliptic Painlev\'e equation on $L(r,-1)$.

\paragraph{Main results.} We prove the elliptic beta integral (\ref{eq:ellbeta}) for the sum-residue elliptic block. From it we derive the $W(E_7)$ transformation (\ref{eq:E7mult}). Adapting the argument of van de Bult, we also obtain a lens version of the $W(F_4)$ symmetry (\ref{eq:F4}). In the $\mathcal N=1$ lens index of the $SU(2)$ theory with four flavors, the latter takes the form of the crossing symmetry (\ref{eq:crossing}). The limits of (\ref{eq:ellbeta}) give a lens hyperbolic beta integral (\ref{eq:hypbeta}) and a proposed twisted-index beta integral (\ref{eq:twbeta}). The Nassrallah-Rahman limit (\ref{eq:lensNR}) is a sum over the holonomy sectors of lowest Casimir energy. Formal residue limits give lens versions (\ref{eq:reslim}) of the identities of van de Bult and Rains. The mirror lens master solution (\ref{eq:STRmaster}) of the star-triangle relation has a quasi-classical limit coupling Q4 to $\Z_r$ spins (\ref{eq:STRZr}). At roots of unity, a comparison of edge weights relates it to the mirror images of known $\Z_{rN}$ models, including the chiral Potts model. For $r=2$ one obtains an Ising model with antiferromagnetic bonds (Table~\ref{tab:master}). Finally, following Kels and Yamazaki, we propose a determinant formula for the hypergeometric $\tau$-function (\ref{eq:taun}) of the elliptic Painlev\'e equation on $L(r,-1)$ (Table~\ref{tab:tau}).

\begin{figure}[t]
\centering
\resizebox{\textwidth}{!}{\begin{tikzpicture}[font=\footnotesize,
  bx/.style={draw,rounded corners=3pt,thick,align=flush center,inner sep=3pt,text width=3.1cm,minimum height=0.9cm,fill=#1},bx/.default=white,
  ar/.style={-{Stealth[length=5pt]},thick}]
\node[bx=white,text width=5.6cm] (G) at (0,1.6) {sum-residue elliptic block $\mathcal G_r$\\ on $L(r,-1)\times S^1$, R-symmetry twist\\ Section~\ref{sec:loc}};
\node[bx=white,text width=5.6cm] (B) at (0,0) {elliptic beta integral (\ref{eq:ellbeta}), Section~\ref{sec:ell}\\ $\prod t_a=pq$, \ $\sum n_a=-2$};
\node[bx=white,text width=3.7cm] (L) at (-5.2,-2.1) {limits, Section~\ref{sec:limits}\\ $L(r,-1)_b$, twisted index,\\ basic hypergeometric};
\node[bx=white] (S) at (0,-2.1) {star-triangle relation\\ Section~\ref{sec:master}};
\node[bx=white] (E) at (5.2,-2.1) {$W(E_7)$ and $W(F_4)$\\ Sections~\ref{sec:E7mult} and \ref{sec:F4}};
\node[bx=white] (S1) at (-2.0,-4.2) {quasi-classical limit:\\ Q4 and $\Z_r$ spins};
\node[bx=white] (S2) at (2.0,-4.2) {roots of unity:\\ $\Z_{rN}$ models, Ising};
\node[bx=white] (E1) at (5.6,-4.2) {S-duality, crossing};
\node[bx=white,text width=4.8cm] (E2) at (5.6,-6.0) {$\tau$-functions of the elliptic\\ Painlev\'e equation, Section~\ref{sec:tau}};
\draw[ar] (G) -- (B);
\draw[ar] (B) -- (L); \draw[ar] (B) -- node[right]{gauge/YBE} (S); \draw[ar] (B) -- (E);
\draw[ar] (S) -- (S1); \draw[ar] (S) -- (S2);
\draw[ar] (E) -- node[left]{$W(F_4)$} (E1);
\draw[ar] (E.east) to[out=-10,in=10,looseness=1.3] node[right]{$W(E_7)$} (E2.east);
\node[bx=white,text width=2.9cm] (P) at (-5.6,-4.2) {pentagon identity\\ \cite{Cetin:2026ctu}};
\draw[ar,dashed,black!60] (L) -- (P);
\end{tikzpicture}}
\caption{The structure of the paper. The elliptic beta integral on $L(r,-1)\times S^1$ is the starting point. Its limits lead to the hyperbolic level studied in \cite{Cetin:2026ctu}, the gauge/YBE correspondence gives a master solution of the star-triangle relation, and its consequences $W(E_7)$ and $W(F_4)$ lead to the $\tau$-functions of the elliptic Painlev\'e equation and to S-duality.}
\label{fig:map2}
\end{figure}
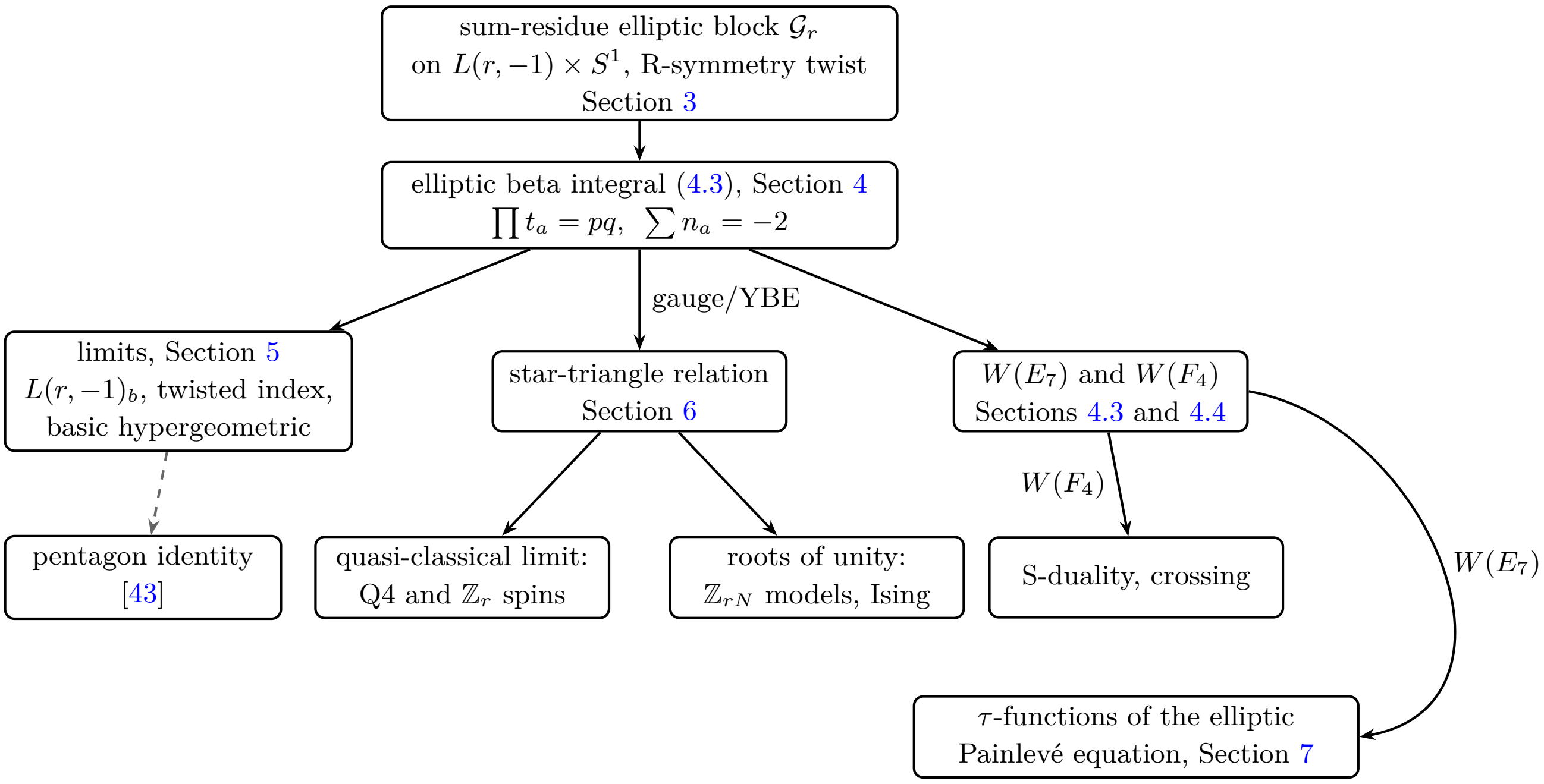

The structure of the paper is shown in Figure~\ref{fig:map2}. The rest of this paper is organized as follows. In Section~\ref{sec:not} we briefly recollect basic definitions. In Section~\ref{sec:loc} we recall the sum-residue block and introduce its elliptic lift. In Section~\ref{sec:ell} we prove the elliptic beta integral on $L(r,-1)\times S^1$ and derive from it the $W(E_7)$ transformation and the $W(F_4)$ symmetry. We interpret the latter as S-duality of the $\mathcal N=2$ $SU(2)$ theory with four flavors and discuss the corresponding two-dimensional topological field theory. In Section~\ref{sec:limits} we study the limits of the beta integral: the hyperbolic limit, the fixed-flux limit relevant to the topologically twisted index, and the basic hypergeometric limits $p\to0$. In Section~\ref{sec:master} we construct the mirror lens master solution of the star-triangle relation and study its quasi-classical limit and its roots of unity limits. In Section~\ref{sec:tau} we propose a determinant formula for lens $\tau$-functions of the elliptic Painlev\'e equation. We conclude with a few remarks and open problems in Section~\ref{sec:concl}. The special functions are collected in Appendix~\ref{app:sf}, and the $W(E_7)$ transformation is derived in Appendix~\ref{app:WE7}.

\section{Notation and conventions}\label{sec:not}

In what follows $r$ denotes a positive integer, $\omega=\omega_1+\omega_2$, and for an integer $y$ we write $\red{y}\in\{0,\ldots,r-1\}$ for its residue modulo $r$. Integral identities are formulated for $\omega_1,\omega_2>0$, unless stated otherwise, and extended to other parameters by meromorphic continuation. In every integral the contour separates the two families of poles.

The hyperbolic gamma function \cite{Ruijsenaars:1997,Faddeev:1999fe,vandeBult:2007} is defined for $\Re\omega_j>0$ and $0<\Re y<\Re\omega$ by
\begin{equation}
\ga(y;\omega_1,\omega_2)=\exp\left(-\int_0^\infty\left[\frac{\sinh(2y-\omega_1-\omega_2)x}{2\sinh(\omega_1x)\sinh(\omega_2x)}
-\frac{2y-\omega_1-\omega_2}{2\omega_1\omega_2x}\right]\frac{dx}{x}\right).
\end{equation}
After meromorphic continuation it obeys
\begin{equation}\label{eq:gprop}
\ga(y+\omega_1;\omega_1,\omega_2)=2\sin\frac{\pi y}{\omega_2}\,\ga(y;\omega_1,\omega_2),\qquad
\ga(y;\omega_1,\omega_2)\,\ga(\omega_1+\omega_2-y;\omega_1,\omega_2)=1 ,
\end{equation}
and it is invariant under the rescaling $(y,\omega_1,\omega_2)\to(\lambda y,\lambda\omega_1,\lambda\omega_2)$, $\lambda>0$. When
$\mathrm{Im}(\omega_1/\omega_2)>0$ it factorizes into infinite products
\cite{Faddeev:2000if}
\begin{equation}\label{eq:gprod}
\ga(y;\omega_1,\omega_2)=e^{-\frac{i\pi}{2}B_{2,2}(y;\omega_1,\omega_2)}\,
\frac{(e^{2\pi iy/\omega_1}\tilde q;\tilde q)_\infty}{(e^{2\pi iy/\omega_2};q)_\infty},\qquad q=e^{2\pi i\frac{\omega_1}{\omega_2}},\quad
\tilde q=e^{-2\pi i\frac{\omega_2}{\omega_1}},
\end{equation}
where
\[
B_{2,2}(y;\omega_1,\omega_2)=\frac{y^2}{\omega_1\omega_2}-\frac{y}{\omega_1}-\frac{y}{\omega_2}+\frac16\left(\frac{\omega_1}{\omega_2}+\frac{\omega_2}{\omega_1}\right)+\frac12
\]
is the multiple Bernoulli polynomial and $(x;q)_\infty=\prod_{j\ge0}(1-xq^j)$ is the $q$-Pochhammer symbol. The nomes $q$ and $\tilde q$ of (\ref{eq:gprod}) are used only in the hyperbolic setting and should not be confused with the elliptic nome $q$ below. In the hyperbolic setting we often use $\omega_1=b$, $\omega_2=b^{-1}$ and $Q=b+b^{-1}$.

The lens blocks of this paper are built from the elliptic gamma function \cite{Ruijsenaars:1997,Felder:1999qhl}, given for $|p|,|q|<1$ by
\begin{equation}\label{eq:egamma}
\Gamma(x;p,q)=\prod_{i,j\ge0}\frac{1-x^{-1}p^{i+1}q^{j+1}}{1-xp^iq^j},
\end{equation}
with the basic properties
\begin{equation}\label{eq:egprop}
\Gamma(qx;p,q)=\theta(x;p)\,\Gamma(x;p,q),\qquad \Gamma(x;p,q)\,\Gamma(pq/x;p,q)=1.
\end{equation}
Here $\theta(x;p)=(x;p)_\infty(p/x;p)_\infty$ is the theta function. It obeys $\theta(px;p)=-x^{-1}\theta(x;p)$, and we write $\theta(x_1,\ldots,x_k;p)=\prod_i\theta(x_i;p)$. Appendix~\ref{app:sf} lists further properties of the elliptic gamma function and of its lens versions.

\section{Lens spaces and sum-residue blocks}\label{sec:loc}

In this section we recall the sum-residue block of \cite{Cetin:2026ctu} and introduce its elliptic lift. Let $(u,v)\in\C^2$ with $|u|^2+|v|^2=1$. Following \cite{Gang:2009qdj}, we define the lens spaces $L(r,\pm1)=S^3/\Z_r$ by the generator
\begin{equation}\label{eq:Zp}
(u,v)\ \mapsto\ \big(e^{\pm2\pi i/r}u,\ e^{2\pi i/r}v\big).
\end{equation}
For $L(r,1)$ the Killing spinor is invariant, and one obtains the standard lens space background of \cite{Benini:2011nc,Imamura:2012rq}. For $L(r,-1)$ the group $\Z_r$ lies in the $SU(2)_L$ under which the Killing spinor is charged \cite{Alday:2012au}. As shown in that paper, the invariance is restored by a compensating R-symmetry rotation, see also \cite{Closset:2018ghr}, where the opposite orientation convention is used. We call this rotation the R-symmetry twist. As manifolds $L(r,1)$ and $L(r,-1)$ are related by an orientation reversal, but for $r\ge3$ the two supersymmetric backgrounds are different.

\subsection{Hyperbolic blocks}\label{sec:blocks}

On the squashed lens space $L(r,1)_b$, which for $r=1$ is the squashed sphere of \cite{Hama:2011ea}, see also \cite{Kapustin:2009kz,Jafferis:2010un,Hama:2010av}, the chiral multiplet is described by the function \cite{Imamura:2012rq,Benini:2011nc,Gahramanov:2016ilb}
\begin{equation}\label{eq:gr}
\gr(z,y)=\prod_{\substack{a,c=0\\ a-c\,\equiv\, y\ (\mathrm{mod}\ r)}}^{r-1}\ga(z+a\omega_1+c\omega_2;\,\omega_1r,\omega_2r),\qquad 0\le y\le r-1,
\end{equation}
which satisfies $\gr(z,y+r)=(-1)^y\gr(z,y)$ when it is extended to all $y\in\Z$. Here $z$ combines the real mass and the R-charge, and $y$ labels the holonomy. Localization on $L(r,-1)$ gives instead the sum-residue block \cite{Cetin:2026ctu}
\begin{equation}\label{eq:gtr}
\gtr(z,y)=\prod_{\substack{a,c=0\\ a+c\,\equiv\, y\ (\mathrm{mod}\ r)}}^{r-1}\ga(z+a\omega_1+c\omega_2;\,\omega_1r,\omega_2r).
\end{equation}
In the conventions of \cite{Dimofte:2014zga} and \cite{Closset:2018ghr}, the same function is the tetrahedron block on $L(r,-1)_b$ and the chiral multiplet on $L(r,-1)_b$, respectively. It is periodic in $y$. Its poles are at $z=-M\omega_1-N\omega_2$ with $M,N\ge0$ and $M+N\equiv y\pmod r$, and it satisfies the reflection relation
\begin{equation}\label{eq:gtrrefl}
\gtr(z,y)\,\gtr(\omega-z,-y-2)=1 .
\end{equation}

The label shift $-2$ comes from the R-symmetry twist. Each unit of R-charge contributes $(\frac\omega2,0)$ on $L(r,1)$ and $(\frac\omega2,-1)$ on $L(r,-1)$ to the pair of continuous and discrete labels, see \cite{Cetin:2026ctu}. Therefore a superpotential, which has R-charge two, is allowed only if
\begin{equation}\label{eq:Wrule}
\sum_i z_i=\omega,\qquad \sum_i y_i\equiv\begin{cases}0& \text{on }L(r,1),\\ -2&\text{on }L(r,-1),\end{cases}\pmod r .
\end{equation}
The vector multiplet contributes as an adjoint chiral multiplet with R-charge two. For $\omega_1\omega_2=1$ one finds, up to a sign depending on $\alpha(m)$,
\begin{equation}\label{eq:vec}
Z_{\rm vec}^{L(r,-1)_b}=\prod_{\alpha>0}4\sinh\frac{\pi\big(b\,\alpha(\sigma)+i\alpha(m)\big)}{r}\,\sinh\frac{\pi\big(b^{-1}\alpha(\sigma)+i\alpha(m)\big)}{r}.
\end{equation}

For $\omega_1=b$, $\omega_2=b^{-1}$ and $\Im b^2>0$ the block (\ref{eq:gtr}) is, up to a Gaussian factor, a ratio of two $q$-Pochhammer symbols. Following \cite{Cetin:2026ctu}, we remove a discrete phase and define
\begin{equation}\label{eq:Gtr}
\Gtr(z,y)=e^{-\frac{i\pi}{2r}\left(\red{y}^2-(r-2)\red{y}\right)}\,\gtr(z,y).
\end{equation}
Let $\zeta=e^{2\pi i/r}$, and let
\[
q_-=e^{\frac{2\pi i}{r}(b^2-1)},\qquad \widetilde q_-=e^{-\frac{2\pi i}{r}(b^{-2}-1)}
\]
be the nomes of the sum-residue block, which have modulus less than one for $\Im b^2>0$. Then one finds there
\begin{equation}\label{eq:Gt-qp}
\Gtr(z,y)=C_r\,e^{-\frac{i\pi}{2r}z(z-Q)}\,D_r(z,y),\qquad D_r(z,y)=\frac{\big(e^{\frac{2\pi iz}{rb}}\zeta^y\,\widetilde q_-;\widetilde q_-\big)_\infty}{\big(e^{\frac{2\pi izb}{r}}\zeta^y;q_-\big)_\infty},
\end{equation}
where $C_r=e^{\frac{i\pi r}{12}-\frac{i\pi}{2}-\frac{i\pi}{12r}(b-b^{-1})^2}$.

\subsection{Lens index on \texorpdfstring{$L(r,\pm1)\times S^1$}{L(r,+-1)xS1} and elliptic blocks}\label{sec:ellblock}

The projection of \cite{Cetin:2026ctu} can also be applied to four-dimensional $\mathcal N=1$ theories on $L(r,\pm1)\times S^1$. In the lens index a chiral multiplet contributes the plethystic exponential of its single-letter index, restricted to the modes which are invariant under $\Z_r$ \cite{Benini:2011nc,Razamat:2013opa}. Let $p$ and $q$ be the fugacities of the rotations of $u$ and $v$, and let $x$ combine the flavor fugacity with the R-charge. On $L(r,-1)\times S^1$ the bosonic letters are $xp^Aq^K$ with $A,K\ge0$ and $A+K\equiv y$, and the fermionic letters are $x^{-1}p^Aq^K$ with $A,K\ge1$ and $A+K\equiv-y\pmod r$. As for the hyperbolic block, the label of the fermions is shifted by the R-symmetry twist. Summing the letters one finds the sum-residue elliptic block
\begin{equation}\label{eq:Gell}
G_r(x,y)=\prod_{\substack{A,K\ge0\\ A+K\equiv y}}\frac{1}{1-xp^Aq^K}\prod_{\substack{A,K\ge1\\ A+K\equiv -y}}\Big(1-\frac{p^Aq^K}{x}\Big)
=\prod_{\substack{a,c=0\\ a+c\,\equiv\, y\ (\mathrm{mod}\ r)}}^{r-1}\Gamma\big(xp^aq^c;p^r,q^r\big).
\end{equation}
There is also a quotient expression. For $Y=\red y$ and $0<|p|<|q|<1$ it reads
\begin{equation}\label{eq:Gquotient}
G_r(x,y)=\frac{\Gamma(xq^Y;q^r,p/q)}{\Gamma(xp^{Y+1}/q;p^r,p/q)} .
\end{equation}
Indeed, grouping the bosonic letters by total degree gives
\[
H_Y(p,q)=\sum_{\substack{A,K\ge0\\ A+K\equiv Y\ (\mathrm{mod}\ r)}}p^Aq^K
=\sum_{j\ge0}\frac{q^{Y+jr+1}-p^{Y+jr+1}}{q-p}
=\frac{1}{1-p/q}\left(\frac{q^Y}{1-q^r}-\frac{p^{Y+1}/q}{1-p^r}\right).
\]
In the logarithm of the quotient, the letters proportional to $x$ therefore sum to $xH_Y(p,q)$. The reflected letters have coefficient $-pqH_{\red{-Y-2}}(p,q)/x$: the two reflected powers correspond to degree $r-Y-2$, and for $Y=r-1$ the extra term of degree $-1$ in the geometric sum vanishes. Applying this calculation to $(x^k,p^k,q^k)$ and summing with weight $1/k$ proves (\ref{eq:Gquotient}) wherever the logarithmic expansions converge, and then by meromorphic continuation in $x$. For $|q|<|p|$ one exchanges $p$ and $q$. On $|p|=|q|$ the original product (\ref{eq:Gell}) remains available.

\begin{figure}[t]
\centering
\begin{tikzpicture}[scale=0.5]
\foreach \side/\sgn/\ttl in {0/-1/{$L(r,1)$: \ $a-c\equiv y$},13/1/{$L(r,-1)$: \ $a+c\equiv y$}}{
 \begin{scope}[xshift=\side cm]
  \foreach \M in {0,...,8}{\foreach \N in {0,...,8}{
    \pgfmathtruncatemacro{\k}{mod(\M+\sgn*\N+30,3)}
    \ifnum\k=1 \node[circle,fill=blue!70!black,inner sep=0pt,minimum size=4.2pt] at (\M,\N) {};
    \else\ifnum\k=2 \node[circle,draw=red!70!black,fill=red!15,inner sep=0pt,minimum size=4.2pt] at (\M,\N) {};
    \else \node[circle,fill=black!25,inner sep=0pt,minimum size=2.6pt] at (\M,\N) {}; \fi\fi}}
  \draw[-{Stealth[length=4pt]}] (-0.6,0) -- (9.2,0) node[right] {$a$};
  \draw[-{Stealth[length=4pt]}] (0,-0.6) -- (0,9.2) node[above] {$c$};
  \node[font=\small] at (4,10.4) {\ttl};
 \end{scope}}
\foreach \xs/\qlab/\plab in {0/{y\to y-1}/{y\to y+1},13/{y\to y+1}/{y\to y+1}}{
\begin{scope}[xshift=\xs cm]
 \draw[-{Stealth[length=6pt]},very thick,orange!85!black] (4,3) -- node[left=1pt,font=\footnotesize,fill=white,inner sep=1pt]{$q$} (4,4);
 \draw[-{Stealth[length=6pt]},very thick,teal!80!black] (4,3) -- node[below=1pt,font=\footnotesize,fill=white,inner sep=1pt]{$p$} (5,3);
 \node[circle,fill=blue!70!black,inner sep=0pt,minimum size=4.2pt] at (4,3) {};
 \node[font=\footnotesize,align=left,anchor=north west] at (-0.4,-0.9) {\textcolor{orange!85!black}{$x\to qx$}: \ $\qlab$\\ \textcolor{teal!80!black}{$x\to px$}: \ $\plab$};
\end{scope}}
\begin{scope}[yshift=-1.6cm]
\node[circle,fill=black!25,inner sep=0pt,minimum size=2.6pt,label={[font=\footnotesize]right:{label $y=0$}}] at (4,-2) {};
\node[circle,fill=blue!70!black,inner sep=0pt,minimum size=4.2pt,label={[font=\footnotesize]right:{label $y=1$}}] at (9,-2) {};
\node[circle,draw=red!70!black,fill=red!15,inner sep=0pt,minimum size=4.2pt,label={[font=\footnotesize]right:{label $y=2$}}] at (14,-2) {};
\end{scope}
\end{tikzpicture}
\caption{Bosonic letters $xp^aq^c$ of the two elliptic blocks for $r=3$, grouped by the label. A shift of $x$ by $q$ or $p$ moves the letters by one step in the $c$ or $a$ direction. For $L(r,1)$ the two steps change the label in opposite directions, while for $L(r,-1)$ both raise it. As a result, the symmetry $p\leftrightarrow q$ is exact for the sum-residue block.}
\label{fig:shifts}
\end{figure}
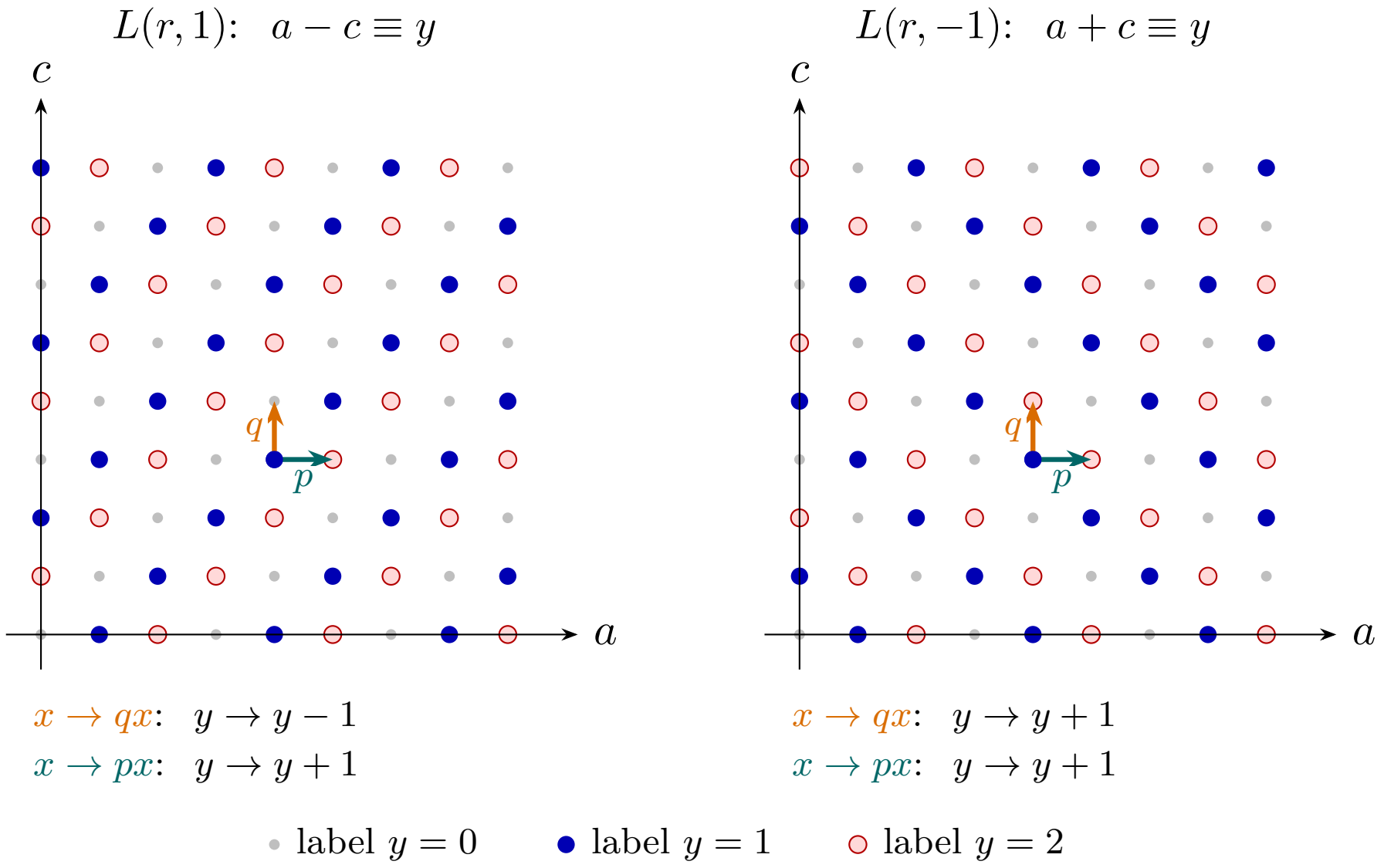

For the residue condition $a-c\equiv y$ the product (\ref{eq:Gell}) is the lens elliptic gamma function of \cite{Kels:2015bda}, which describes a chiral multiplet on $L(r,1)\times S^1$. The block (\ref{eq:Gell}) is periodic in $y$ and symmetric under $p\leftrightarrow q$. The two families differ in the way the label responds to a shift of $x$. Using (\ref{eq:egprop}) one finds
\begin{equation}\label{eq:Gshift}
G_r(qx,y)=\theta\big(xp^{\red{y+1}};p^r\big)\,G_r(x,y+1),\qquad G_r(px,y)=\theta\big(xq^{\red{y+1}};q^r\big)\,G_r(x,y+1).
\end{equation}
After the relabeling $c\to c-1$ only the factor with $c=r$ leaves the range of the product. Thus both shifts raise the label by one. For the lens elliptic gamma function the shift $x\to px$ raises the label and $x\to qx$ lowers it. This difference reflects the sign in the generator (\ref{eq:Zp}), see Figure~\ref{fig:shifts}.

For the integral identities it is convenient to extend $G_r$ from $0\le y\le r-1$ to all $y\in\Z$ by
\begin{equation}\label{eq:Gext}
\widetilde G_r(x,y+r)=(-x)^{y+1}(pq)^{\frac{y(y+1)}{2}}\,\widetilde G_r(x,y),\qquad \widetilde G_r(x,y)=G_r(x,y)\quad(0\le y\le r-1),
\end{equation}
and to define, following \cite{Spiridonov:2016uae},
\begin{equation}\label{eq:Gcal}
\mathcal G_r(x,y)=\Big(-\frac{pq}{x}\Big)^{\frac{y(y+1)}{2}}\widetilde G_r(x,y).
\end{equation}
Iterating (\ref{eq:Gshift}) $r$ times and using $\theta(p^rx;p^r)=-x^{-1}\theta(x;p^r)$, one finds that (\ref{eq:Gext}) is the unique extension for which the shift relations hold for all $y\in\Z$ without the reduction $\red{\cdot}$. The extensions defined by the $q$-shift and by the $p$-shift agree. For $r=1$ the ratio of successive label sectors is
$\mathcal G_1(x,y+1)/\mathcal G_1(x,y)=(pq)^{(y+1)(y+2)/2}$.
Hence $\mathcal G_1(x,y)=(pq)^{F(y)}\Gamma(x;p,q)$ for all integers $y$, where $F(y)=y(y+1)(y+2)/6$. The function (\ref{eq:Gcal}) has the following properties:
\begin{equation}\label{eq:Gcalprop}
\begin{gathered}
\mathcal G_r(x,-1)=G_r(x,r-1),\qquad \mathcal G_r(x,0)=G_r(x,0),\qquad \mathcal G_r(x,y)\,\mathcal G_r\Big(\frac{pq}{x},-y-2\Big)=1,\\
\mathcal G_r(qx,y)=\Big(-\frac xp\Big)^{y+1}q^{-\frac{(y+1)(y+2)}{2}}\,\theta\big(xp^{y+1};p^r\big)\,\mathcal G_r(x,y+1),
\end{gathered}
\end{equation}
and the same recurrence with $p$ and $q$ exchanged. The inversion relation follows from (\ref{eq:egprop}), since
\begin{equation}\label{eq:invpf}
\frac{p^rq^r}{xp^aq^c}=\frac{pq}{x}\,p^{r-1-a}q^{r-1-c},\qquad (r-1-a)+(r-1-c)\equiv-y-2\pmod r .
\end{equation}
It shifts the label by $-2$, as in (\ref{eq:gtrrefl}). Thus the R-symmetry twist of $L(r,-1)$ is already present at the elliptic level. By (\ref{eq:Gext}) and (\ref{eq:Gcal}), $\mathcal G_r(x,y)$ differs from $G_r(x,\red y)$ only by a monomial in $x$, so it has the same poles and zeros. They are located at
\begin{equation}\label{eq:Gpoles}
\begin{aligned}
\text{poles:}&\quad x=p^{-A}q^{-K},\qquad A,K\ge0,\quad A+K\equiv y\pmod r,\\
\text{zeros:}&\quad x=p^{A}q^{K},\qquad\ \ A,K\ge1,\quad A+K\equiv-y\pmod r.
\end{aligned}
\end{equation}
The factor $(a,c)=(0,0)$ of $G_r(x,0)$ gives
\begin{equation}\label{eq:Gres}
\lim_{x\to1}(1-x)\,\mathcal G_r(x,0)=\frac{1}{(p^r;p^r)_\infty(q^r;q^r)_\infty},
\end{equation}
because the remaining factors cancel in pairs, $\Gamma(p^aq^{r-a};p^r,q^r)\,\Gamma(p^{r-a}q^{a};p^r,q^r)=1$. Finally, the vector multiplet is an adjoint chiral multiplet with R-charge two, as in Section~\ref{sec:blocks}. Applying the inversion relation and the two recurrences once, one finds
\begin{equation}\label{eq:Gvec}
\frac{1}{\mathcal G_r(z^2,2m)\,\mathcal G_r(z^{-2},-2m)}=-z^{8m-2}(pq)^{-m(2m+1)}\,\theta\big(z^2p^{2m};p^r\big)\,\theta\big(z^2q^{2m};q^r\big).
\end{equation}
This expression is holomorphic in $z\in\C^*$. It is the elliptic analogue of (\ref{eq:vec}).

\paragraph{Hyperbolic limit.} When the circle $S^1$ shrinks, the lens index on $L(r,-1)\times S^1$ should reduce to the partition function on $L(r,-1)_b$ \cite{Dolan:2011rp,Gahramanov:2013gpo}. The elliptic block must therefore reduce to the hyperbolic block $\gtr$ of Section~\ref{sec:blocks}. This is a check of the elliptic lift. The same limit gives the hyperbolic beta integral of Section~\ref{sec:limits} and the hyperbolic star-triangle relation of Section~\ref{sec:master}. Let $x=e^{2\pi ivz}$, $p=e^{2\pi iv\omega_1}$ and $q=e^{2\pi iv\omega_2}$. For $v\to0^+$ each factor of (\ref{eq:Gell}) tends to a hyperbolic gamma function with the periods $(r\omega_1,r\omega_2)$ times an exponential. Summing the exponents over the $r$ pairs $(a,c)$ one obtains a factor which does not depend on $y$, namely
\begin{equation}\label{eq:ehlim}
\lim_{v\to0^+}G_r\big(e^{2\pi ivz},y;e^{2\pi iv\omega_1},e^{2\pi iv\omega_2}\big)\,e^{\frac{\pi i(2z-\omega)}{12rv\omega_1\omega_2}}=\gtr(z,y).
\end{equation}
In other words, $\gtr$ is the dimensional reduction of the sum-residue elliptic block. For the extended block (\ref{eq:Gext}) one has to be careful, since its monomial does not disappear in the limit but tends to the sign $(-1)^{y+1}$. To keep track of this sign we use the signed block
\begin{equation}\label{eq:ghat}
\widehat\gamma_r(z,y)=\epsilon_r(y)\,\gtr(z,y),\qquad \epsilon_r(Y+kr)=(-1)^{k(Y+1)+rk(k-1)/2},
\end{equation}
where $0\le Y\le r-1$. It satisfies $\widehat\gamma_r(z,y+r)=(-1)^{y+1}\widehat\gamma_r(z,y)$, which should be compared with the sign $(-1)^y$ of the standard block (\ref{eq:gr}).

\paragraph{Casimir normalization.} The block $G_r$ counts the states of a chiral multiplet in a given holonomy sector, but the full lens index also weights each sector by its zero-point energy \cite{Benini:2011nc,Razamat:2013opa}, see also \cite{Assel:2014paa,Martelli:2015kuk} for the supersymmetric Casimir energy. This factor depends on the sector, so it matters whenever different sectors are compared. In the limit $p\to0$ of Section~\ref{sec:basic} it decides which sectors survive, and at roots of unity in Section~\ref{sec:roots} it is needed for a consistent star-triangle relation. The zero-point energy $E_0$ is obtained by the zeta-function regularization of $\frac12\sum_{\rm bosons}E-\frac12\sum_{\rm fermions}E$ over the letters, where $E=-\log(\text{letter})$ is the energy of a letter. For the standard sectors this reproduces the normalization of the lens elliptic gamma function of \cite{Kels:2015bda}. For the sum-residue sectors one finds
\[
E_0(Y)-E_0(0)=\frac{Y(r-Y)(2Y-r+3)}{12r}\,\log\frac1{pq}-\frac{Y(r-2-Y)}{2r}\,\log x,\qquad Y=\red y.
\]
This expression is symmetric under $p\leftrightarrow q$. We define the normalized block
\begin{equation}\label{eq:GCas}
\widehat\Gamma_r(x,y)=\epsilon_r(y)\,(pq)^{\frac{Y(r-Y)(2Y-r+3)}{12r}}\,x^{\frac{Y(r-2-Y)}{2r}}\,G_r(x,y).
\end{equation}
Here the fractional power is defined through the additive variable, $x^c=e^{2\pi icz}$ for $x=e^{2\pi iz}$. The normalized block satisfies
\[
\widehat\Gamma_r(x,y+r)=(-1)^{y+1}\widehat\Gamma_r(x,y),\qquad \widehat\Gamma_r(x,y)\,\widehat\Gamma_r\Big(\frac{pq}{x},-y-2\Big)=(-1)^{y+1}(pq)^{\frac{(r-1)(r-2)}{6r}}.
\] The exponent $Y(r-2-Y)/2r$ of $x$ in (\ref{eq:GCas}) is the same quadratic expression which appears in the phase (\ref{eq:Gtr}). The block (\ref{eq:Gcal}) is convenient for the proofs in Sections~\ref{sec:ell} and \ref{sec:tau}, since its monomials are integer powers and its inversion relation is exact. The block (\ref{eq:GCas}) is convenient at roots of unity in Section~\ref{sec:master}. The two normalizations differ by monomials only.

\section{Elliptic beta integral on \texorpdfstring{$L(r,-1)\times S^1$}{L(r,-1)xS1}}\label{sec:ell}

In this section we prove the elliptic beta integral on $L(r,-1)\times S^1$ for the block $\mathcal G_r$ of Section~\ref{sec:ellblock}. It is the counterpart of the rarefied elliptic beta integral on $L(r,1)\times S^1$ \cite{Kels:2015bda,Spiridonov:2016uae}, and for $r=1$ it reduces to the elliptic beta integral of Spiridonov \cite{Spiridonov:2004short}. We discuss its gauge theory meaning, prove it by adapting his method, and derive from it the $W(E_7)$ transformation and a lens version of the $W(F_4)$ symmetry. Its limits are studied in Section~\ref{sec:limits}.

\subsection{The identity and its gauge theory meaning}

Let $t_a\in\C^*$ and $n_a\in\Z+\nu$ with $a=1,\dots,6$ and $\nu\in\{0,\frac12\}$, and let
\begin{equation}\label{eq:Deltar}
\Delta_r(z,m)=\frac{\prod_{a=1}^6\mathcal G_r(t_az,n_a+m)\,\mathcal G_r(t_az^{-1},n_a-m)}{\mathcal G_r(z^2,2m)\,\mathcal G_r(z^{-2},-2m)},\qquad m\in\Z+\nu .
\end{equation}
Our main elliptic identity has the following form. For $|t_a|<1$ and
\begin{equation}\label{eq:ellbal}
\prod_{a=1}^6t_a=pq,\qquad \sum_{a=1}^6n_a=-2,
\end{equation}
one has
\begin{equation}\label{eq:ellbeta}
\frac{(p^r;p^r)_\infty(q^r;q^r)_\infty}{4\pi i}\sum_{m\in\Z_r+\nu}\ \oint_{|z|=1}\Delta_r(z,m)\,\frac{dz}{z}=\prod_{1\le a<b\le6}\mathcal G_r(t_at_b,n_a+n_b).
\end{equation}
Here the sum runs over $m=\nu,\nu+1,\ldots,\nu+r-1$. The summand is periodic in $m$ with period $r$, so any set of representatives can be used. For $|t_a|<1$ the poles of $\mathcal G_r(t_az^{-1},\cdot)$ lie inside the unit circle and the poles of $\mathcal G_r(t_az,\cdot)$ lie outside, for every $m$. By (\ref{eq:Gvec}) the vector multiplet factor has no poles. Thus the unit circle separates the two families of poles. For general $t_a$ the identity holds by analytic continuation with a deformed contour.

We make a few comments on (\ref{eq:ellbeta}).
\begin{itemize}
\item For $r=1$ there is a single sector. The powers of $pq$ cancel between the two sides, since $\sum_a n_a=-2$ gives
\[
\sum_a\big[F(n_a+m)+F(n_a-m)\big]-F(2m)-F(-2m)
=\sum_{a<b}F(n_a+n_b)
\]
by expansion of the cubic. Thus (\ref{eq:ellbeta}) is the elliptic beta integral of \cite{Spiridonov:2004short}.
\item For $r\ge2$ it is the $L(r,-1)$ counterpart of the rarefied elliptic beta integral \cite{Kels:2015bda,Spiridonov:2016uae}. In the standard case the balancing condition for the discrete variables is $\sum n_a+3\epsilon=0$ with $\epsilon\in\{0,1\}$. Here it is replaced by $\sum n_a=-2$, and the two sectors $\nu=0,\frac12$ play the role of $\epsilon=0,1$. The differences between the two cases are summarized in Table~\ref{tab:rarefied}.
\item For $r=2$ the residue conditions $a+c\equiv y$ and $a-c\equiv y$ coincide. Then (\ref{eq:ellbeta}) is the rarefied integral of Spiridonov with the discrete variables shifted by the R-symmetry twist.
\end{itemize}

\begin{figure}[t]
\centering
\begin{tikzpicture}[font=\small]
\node[circle,draw,very thick,minimum size=1.15cm,fill=blue!6] (G) at (0,0) {$SU(2)$};
\node[draw,very thick,minimum size=0.95cm,fill=black!5] (F) at (3.3,0) {$6$};
\draw[-{Stealth[length=6pt]},very thick] (G) -- node[above,font=\footnotesize]{$Q_a$} node[below,font=\footnotesize]{$(t_a,\,n_a)$} (F);
\node[align=flush center,font=\footnotesize] at (1.65,-1.55) {$\textstyle\prod_a t_a=pq,\quad \sum_a n_a=-2$};
\node at (1.65,-2.35) {electric theory};
\node at (4.75,0) {\Large$\Longleftrightarrow$};
\begin{scope}[xshift=7.05cm]
\foreach \i in {1,...,6}{\coordinate (v\i) at ({90-60*(\i-1)}:1.35);}
\foreach \i in {1,...,6}{\foreach \j in {\i,...,6}{\ifnum\i<\j \draw[black!45] (v\i) -- (v\j);\fi}}
\foreach \i in {1,...,6}{\node[circle,fill=white,draw,inner sep=1.2pt,font=\scriptsize] at (v\i) {$\i$};}
\node[font=\footnotesize,anchor=west] at (1.75,0.55) {$M_{ab}=Q_aQ_b$};
\node[font=\footnotesize,anchor=west] at (1.75,0) {$(t_at_b,\,n_a+n_b)$};
\node[font=\footnotesize,anchor=west] at (1.75,-0.55) {$W=\mathrm{Pf}\,M$};
\node at (0.9,-2.35) {fifteen mesons};
\end{scope}
\end{tikzpicture}
\caption{The duality behind (\ref{eq:ellbeta}). Each chiral multiplet carries a fugacity and a discrete label on $L(r,-1)\times S^1$. The fifteen mesons are the edges of the complete graph on the six chiral multiplets. Every term of the superpotential $\mathrm{Pf}\,M$ contains each chiral multiplet once, which gives the conditions (\ref{eq:ellbal}).}
\label{fig:su2}
\end{figure}
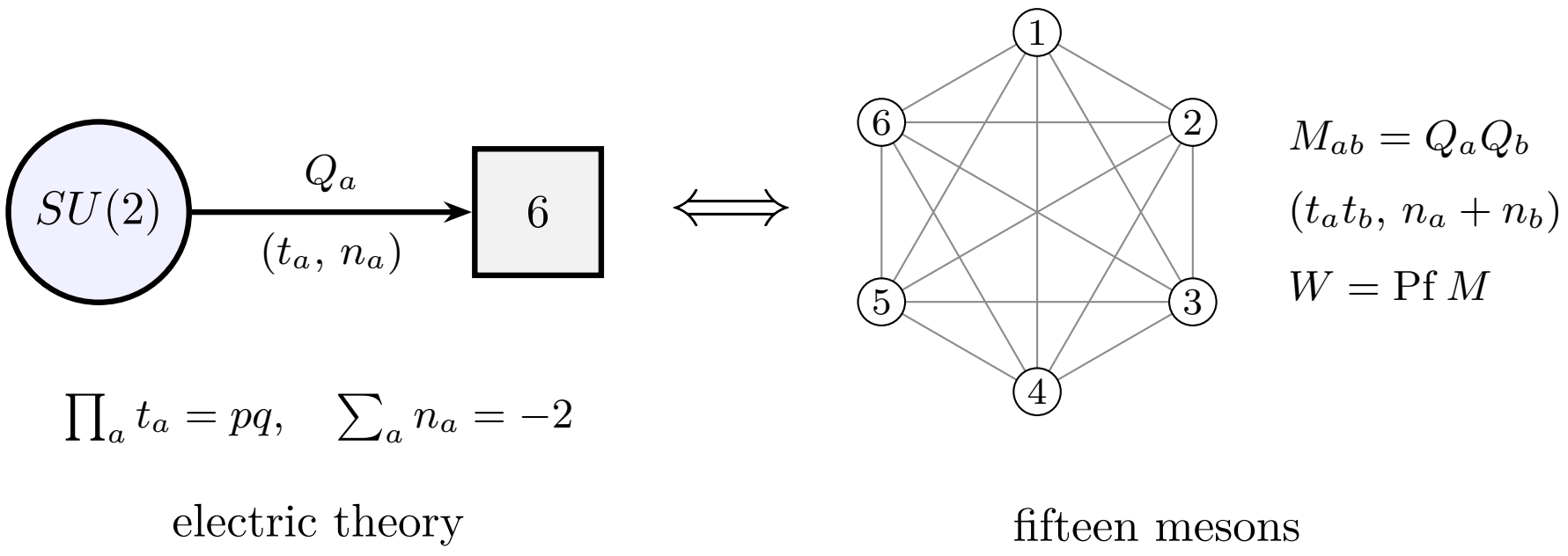

The identity (\ref{eq:ellbeta}) has a natural gauge theory meaning, see Figure~\ref{fig:su2}. For $r=1$ this interpretation is due to Dolan and Osborn \cite{Dolan:2008qi}, and for the rarefied integral on $L(r,1)$ it was given in \cite{Kels:2015bda,Spiridonov:2016uae}. The left-hand side is the lens index \cite{Benini:2011nc,Razamat:2013opa} of the $SU(2)$ theory with six fundamental chiral multiplets $Q_a$ on $L(r,-1)\times S^1$. In the integral sector, the sum over $m$ runs over gauge holonomies, and the integral over $z$ projects onto gauge-invariant states. The right-hand side is the index of the fifteen mesons $M_{ab}=Q_aQ_b$ with the superpotential $W=\mathrm{Pf}\,M$, which describe the confined phase of the electric theory \cite{Seiberg:1994bz}. The labels of the mesons are the sums of the labels of the constituents. Every term of $\mathrm{Pf}\,M$ is a product of three mesons which contains each chiral multiplet once. Thus (\ref{eq:Wrule}) fixes the product of fugacities and gives $\sum_a n_a\equiv-2\pmod r$. We choose lifts by shifting one label by a multiple of $r$ so that $\sum_a n_a=-2$, as required in (\ref{eq:ellbal}). Further changes of lifts must preserve this sum. Section~\ref{sec:ellproof} shows how their factors cancel in the normalized integrand.

For the gauge theory interpretation the two sectors require a distinction. Write the gauge lift as \[U_m=\operatorname{diag}(e^{2\pi i m/r},e^{-2\pi i m/r}).\] Then $U_m^r=\mathbf{1}$ for integral $m$ and $U_m^r=-\mathbf{1}$ for half-integral $m$. In the latter sector the flavor lifts also act by a minus sign after $r$ turns, so the combined action on each doublet is single-valued, as the integral labels $n_a\pm m$ show. A bundle interpretation requires specifying a common central quotient of the gauge and background symmetry groups, including the R-twist. Here we use the half-integral sector as a statement about the sum/integral. A sector-changing Weyl transformation compares these choices of lifts.

\begin{table}[t]
\centering
\small
\renewcommand{\arraystretch}{1.25}
\begin{tabular}{@{}lll@{}}
\toprule
 & rarefied integral on $L(r,1)$ & identity (\ref{eq:ellbeta}) on $L(r,-1)$\\
\midrule
residue condition & $a-c\equiv y$ & $a+c\equiv y$\\
label under $x\to qx$, $x\to px$ & $y\to y-1$, $y\to y+1$ & $y\to y+1$ for both\\
inversion & $(x,y)\mapsto(pq/x,-y)$ & $(x,y)\mapsto(pq/x,-y-2)$\\
quasi-periodicity sign (hyperbolic) & $(-1)^y$ & $(-1)^{y+1}$\\
balancing & $\prod t_a=pq$, $\sum n_a+3\epsilon=0$ & $\prod t_a=pq$, $\sum n_a=-2$\\
symmetry $p\leftrightarrow q$ & combined with $y\to-y$ & exact\\
poles of the integrand & depend on $n_a\pm m$ & depend only on residues\\
constant & $(p^r;p^r)_\infty(q^r;q^r)_\infty/4\pi i$ & $(p^r;p^r)_\infty(q^r;q^r)_\infty/4\pi i$\\
\bottomrule
\end{tabular}
\caption{The two lens elliptic beta integrals.}
\label{tab:rarefied}
\end{table}

\subsection{Proof of the identity}\label{sec:ellproof}

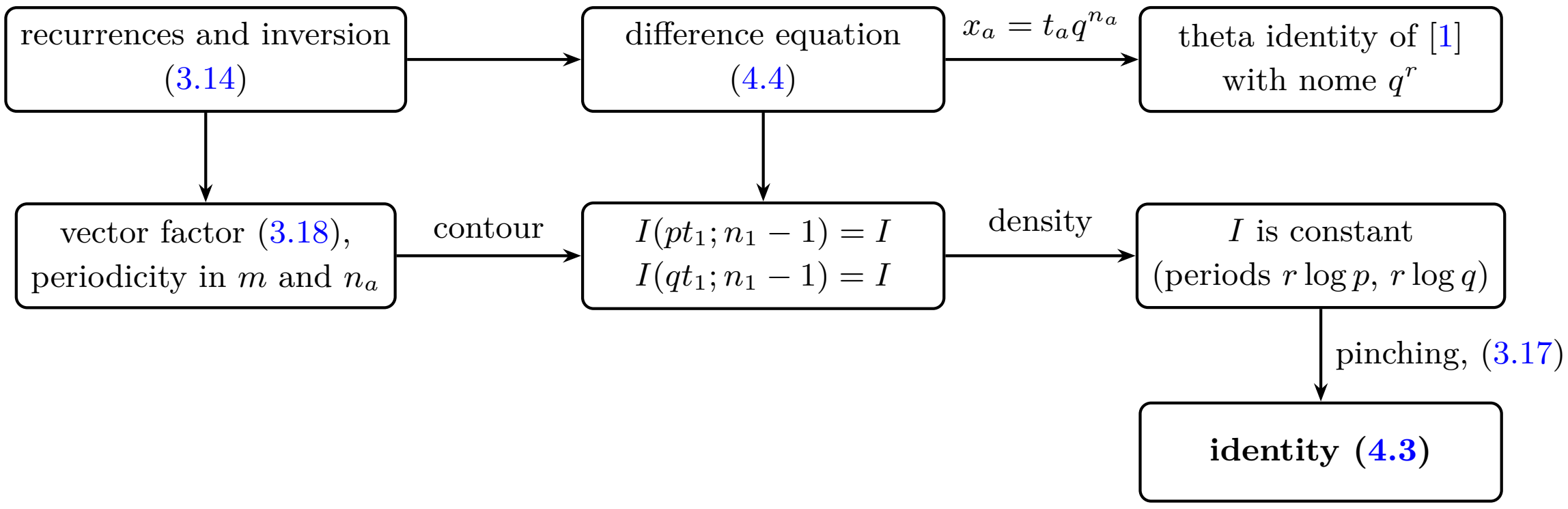
\begin{figure}[t]
\centering
\begin{tikzpicture}[font=\footnotesize,
  st/.style={draw,rounded corners=3pt,thick,align=flush center,inner sep=4pt,minimum height=0.95cm,minimum width=3.5cm,fill=#1},st/.default=white,
  ar/.style={-{Stealth[length=5pt]},thick}]
\node[st=white] (a) at (0,0) {recurrences and inversion\\ (\ref{eq:Gcalprop})};
\node[st=white] (b) at (5.4,0) {difference equation\\ (\ref{eq:keyell})};
\node[st=white] (c) at (10.8,0) {theta identity of \cite{Spiridonov:2004short}\\ with nome $q^r$};
\node[st=white] (d) at (0,-1.9) {vector factor (\ref{eq:Gvec}),\\ periodicity in $m$ and $n_a$};
\node[st=white] (e) at (5.4,-1.9) {$I(pt_1;n_1-1)=I$\\ $I(qt_1;n_1-1)=I$};
\node[st=white] (f) at (10.8,-1.9) {$I$ is constant\\ (periods $r\log p$, $r\log q$)};
\node[st=white] (g) at (10.8,-3.8) {\textbf{identity (\ref{eq:ellbeta})}};
\draw[ar] (a) -- (b);
\draw[ar] (b) -- node[above=1pt]{$x_a=t_aq^{n_a}$} (c);
\draw[ar] (a) -- (d); \draw[ar] (d) -- node[above=1pt]{contour} (e); \draw[ar] (b) -- (e);
\draw[ar] (e) -- node[above=1pt]{density} (f);
\draw[ar] (f) -- node[right]{pinching, (\ref{eq:Gres})} (g);
\end{tikzpicture}
\caption{Structure of the proof of (\ref{eq:ellbeta}).}
\label{fig:proof}
\end{figure}

We prove (\ref{eq:ellbeta}) by adapting the method of \cite{Spiridonov:2004short} to the rarefied case \cite{Spiridonov:2016uae}, see Figure~\ref{fig:proof}. We eliminate $(t_6,n_6)$ by (\ref{eq:ellbal}), put $A=\prod_{a=1}^5t_a=pq/t_6$ and $N=\sum_{a=1}^5n_a=-2-n_6$, and divide the integrand by the right-hand side of (\ref{eq:ellbeta}),
\[
\rho(z,m;t,n)=\frac{\Delta_r(z,m)}{\prod_{1\le a<b\le6}\mathcal G_r(t_at_b,n_a+n_b)},\qquad I(t,n)=\sum_{m\in\Z_r+\nu}\oint_{|z|=1}\rho(z,m;t,n)\,\frac{dz}{z}.
\]
By the quasi-periodicity (\ref{eq:Gext}), $\rho$ is periodic with period $r$ in $m$ and in each $n_a$, $a\le5$, with $n_6$ compensating. Indeed, the powers of $z$ and $t_a$ cancel by $\sum n_a=-2$, and the powers of $pq$ and the signs cancel by $\prod t_a=pq$. With
\[
g(z,m;t,n)=\rho(z,m;t,n)\,\frac{\prod_{a=1}^5\theta(t_azq^{n_a+m};q^r)\ \theta(t_1Aq^{n_1+N};q^r)}{\prod_{a=2}^5\theta(t_1t_aq^{n_1+n_a};q^r)\ \theta(z^2q^{2m},Azq^{N+m};q^r)}\,\frac{t_1q^{n_1}}{zq^{m}}
\]
one has the difference equation
\begin{equation}\label{eq:keyell}
\rho(z,m;pt_1,t_2,\ldots,t_5;n_1-1,n_2,\ldots,n_5)-\rho(z,m;t,n)=g(p^{-1}z,m+1;t,n)-g(z,m;t,n).
\end{equation}
To see this, let $x_a=t_aq^{n_a}$, $w=zq^m$ and $X=\prod_{a=1}^5x_a=Aq^N$. By (\ref{eq:Gcalprop}) all ratios in (\ref{eq:keyell}) are theta functions with the nome $q^r$ of these variables, so the discrete labels are absorbed into the continuous ones:
\begin{align*}
\frac{\rho(z,m;pt_1,\ldots;n_1-1,\ldots)}{\rho(z,m;t,n)}&=\frac{\theta(x_1w,x_1w^{-1};q^r)}{\theta(Xw,Xw^{-1};q^r)}\prod_{j=2}^5\frac{\theta(Xx_j^{-1};q^r)}{\theta(x_1x_j;q^r)},\\
\frac{g(p^{-1}z,m+1)-g(z,m)}{\rho(z,m)}&=\frac{x_1\,\theta(x_1X;q^r)}{w\,\theta(w^2;q^r)\prod_{j=2}^5\theta(x_1x_j;q^r)}\left(\frac{w^4\prod_{j=1}^5\theta(x_jw^{-1};q^r)}{\theta(Xw^{-1};q^r)}-\frac{\prod_{j=1}^5\theta(x_jw;q^r)}{\theta(Xw;q^r)}\right).
\end{align*}
Thus (\ref{eq:keyell}) divided by $\rho$ is the theta function identity used by Spiridonov \cite{Spiridonov:2004short} for $r=1$, with the nome $q^r$ and the variables $(x_j,w)$. Both sides are elliptic functions of $\log w$ with the same poles and residues, and they agree at $w=x_1$. In the standard rarefied case \cite{Spiridonov:2016uae} the absorption is $x_a=t_aq^{-n_a}$ instead, since the two shifts change the label in opposite directions.

\begin{figure}[t]
\centering
\begin{tikzpicture}[font=\footnotesize,scale=0.95]
\fill[red!8] (0,0) circle (3.15);
\fill[white] (0,0) circle (2.55);
\fill[green!10] (0,0) circle (2.0);
\fill[white] (0,0) circle (1.0);
\fill[red!8] (0,0) circle (0.55);
\foreach \a in {20,95,170,250,320}{\node[red!70!black,font=\scriptsize] at (\a:0.3) {$\times$};}
\foreach \a in {10,60,130,200,280,340}{\node[red!70!black,font=\scriptsize] at (\a:2.85) {$\times$};}
\draw[very thick,blue!70!black,postaction={decorate},decoration={markings,mark=at position 0.3 with {\arrow{Stealth[length=5pt]}}}] (0,0) circle (1.0);
\draw[very thick,blue!70!black,dashed,postaction={decorate},decoration={markings,mark=at position 0.3 with {\arrow[solid]{Stealth[length=5pt]}}}] (0,0) circle (2.0);
\draw[-{Stealth[length=5pt]},thick,black!65] (135:1.93) -- (135:1.08) node[pos=0.5,right=2pt,fill=green!10,inner sep=1pt]{$z\to pz$};
\node[blue!70!black,fill=green!10,inner sep=1pt] at (270:1.27) {$|z|=1$};
\node[blue!70!black] at (270:2.28) {$|z|=|p|^{-1}$};
\node[anchor=west,align=flush left] at (3.6,1.5) {inner poles, $|z|\le|t_6/p|<1$:\\ $1/\mathcal G_r(pAz,N+m-1)$};
\node[anchor=west,align=flush left] at (3.6,0.0) {holomorphic annulus\\ $1\le|z|\le|p|^{-1}$, for every $m$};
\node[anchor=west,align=flush left] at (3.6,-1.5) {outer poles, $|z|\ge\min\big(|pt_a|^{-1},|t_6|^{-1}\big)$:\\ $\mathcal G_r(pt_az,n_a+m-1)$, \ $1/\mathcal G_r(A/z,N-m)$};
\draw[black!40] (3.55,1.5) -- (40:0.5);
\draw[black!40] (3.55,0.0) -- (1.7,0.3);
\draw[black!40] (3.55,-1.5) -- (2.75,-0.8);
\end{tikzpicture}
\caption{The contour argument in the proof of (\ref{eq:ellbeta}) for $|t_6|<|p|,|q|$. By (\ref{eq:gpoles}) the function $g(z,m)$ has no poles in the annulus $1\le|z|\le|p|^{-1}$, and the pole positions depend only on the residues of the labels. The change $z\to pz$ maps the circle $|z|=|p|^{-1}$ to the unit circle, so the integrals of the right-hand side of (\ref{eq:keyell}) cancel after the sum over $m$.}
\label{fig:annulus}
\end{figure}
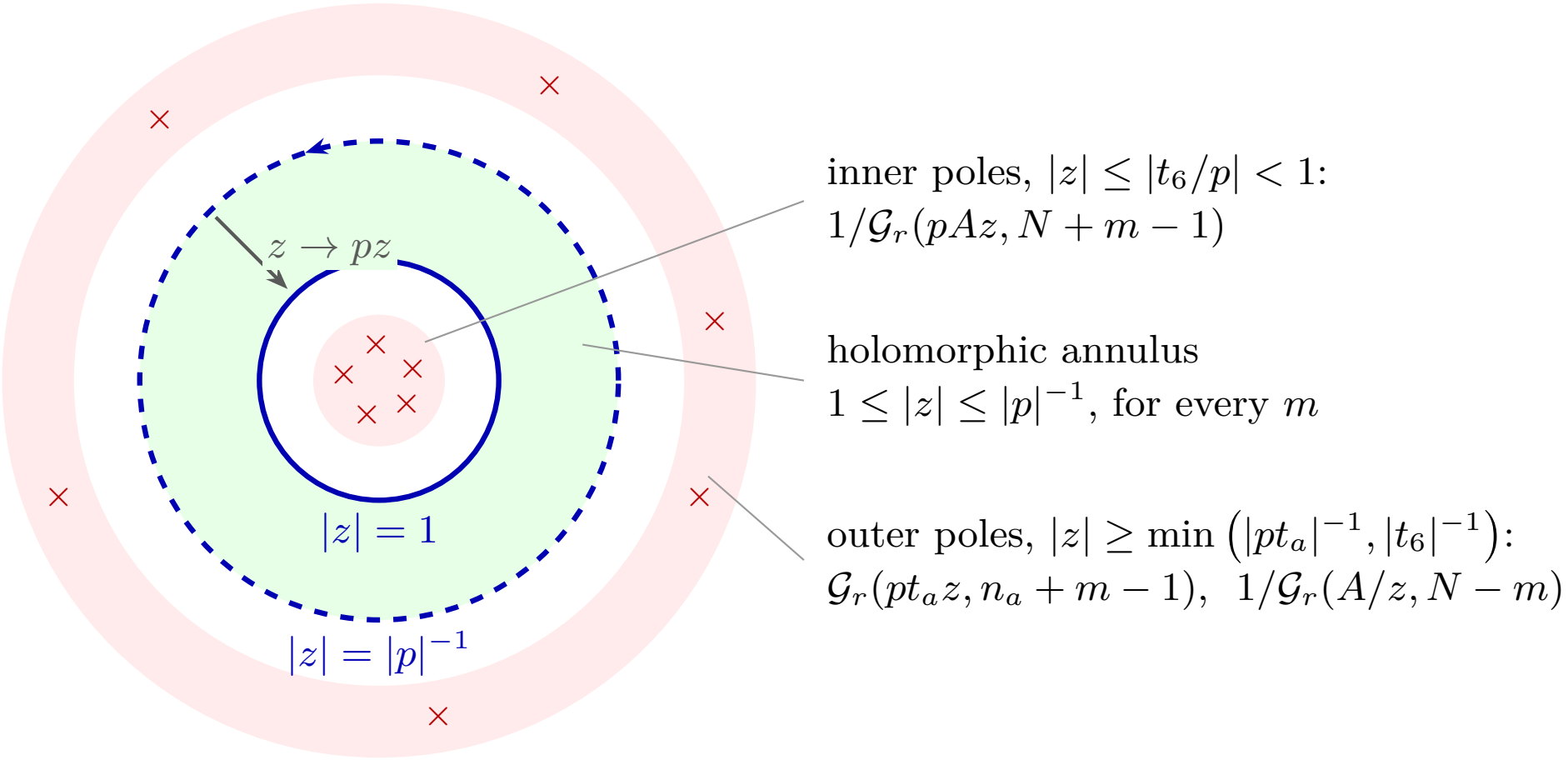

Assume now in addition that $|t_6|<|p|$ and $|t_6|<|q|$. By (\ref{eq:Gcalprop}), (\ref{eq:Gvec}) and the inversion relation, the factors of $g$ which depend on $z$ satisfy, up to monomials in $z$,
\begin{equation}\label{eq:gpoles}
\begin{aligned}
\theta(t_azq^{n_a+m};q^r)\,\mathcal G_r(t_az,n_a+m)&\ \propto\ \mathcal G_r(pt_az,n_a+m-1), &&\text{poles in } |z|\ge(|p||t_a|)^{-1},\\
\mathcal G_r(t_6z,n_6+m)&\ =\ \frac{1}{\mathcal G_r(A/z,N-m)}, &&\text{poles in } |z|\ge|t_6|^{-1},\\
\frac{\mathcal G_r(t_6/z,n_6-m)}{\theta(Azq^{N+m};q^r)}&\ \propto\ \frac{1}{\mathcal G_r(pAz,N+m-1)}, &&\text{poles in } |z|\le|t_6/p|<1,\\
\frac{1}{\theta(z^2q^{2m};q^r)\,\mathcal G_r(z^2,2m)\,\mathcal G_r(z^{-2},-2m)}&\ \propto\ \theta(z^2p^{2m};p^r), &&\text{no poles in } \C^*,
\end{aligned}
\end{equation}
where $a=1,\ldots,5$. Hence $g(z,m)$ is holomorphic in the annulus $1\le|z|\le|p|^{-1}$, for every $m$, since the pole positions depend only on the residues of the labels. We integrate (\ref{eq:keyell}) over the unit circle, sum over $m$, and change $z\to pz$ in the first term on the right-hand side, using the periodicity of $g$ in $m$. The right-hand side becomes the difference of the integrals of $g$ over $|z|=|p|^{-1}$ and $|z|=1$, which vanishes, see Figure~\ref{fig:annulus}, so
\begin{equation}\label{eq:shiftell}
I(pt_1,t_2,\ldots,t_5;n_1-1,n_2,\ldots,n_5)=I(t,n).
\end{equation}

We first continue (\ref{eq:shiftell}) meromorphically in the independent parameters, deforming the contour to keep the pole families separated. Iterating (\ref{eq:shiftell}) $r$ times and using the periodicity in $n_1$ gives $I(p^rt_1,\ldots)=I(t_1,\ldots)$, and by the symmetry $p\leftrightarrow q$ also $I(q^rt_1,\ldots)=I(t_1,\ldots)$. In the standard case this step requires in addition the reflection $n_a\to-n_a$ \cite{Spiridonov:2016uae}. As a function of $\log t_1$, $I$ is therefore meromorphic with the periods $2\pi i$, $r\log p$ and $r\log q$. For generic $p$ and $q$ these periods generate a dense subgroup of $\C$, so $I$ does not depend on $t_1$, and by symmetry on any $t_a$. By (\ref{eq:shiftell}) it does not depend on the $n_a$ either, so that $I=c_\nu(p,q)$.

To compute $c_0$ we take $\nu=0$, $n_1=n_2=0$, and continue to $t_1t_2\to1$. The factor $1/\mathcal G_r(t_1t_2,0)$ in $\rho$ then vanishes, so only the pinching poles contribute. They lie in the sector $m=0$: the poles $z=t_1$ and $z=t_2$ of $\mathcal G_r(t_1/z,0)$ and $\mathcal G_r(t_2/z,0)$ approach $z=t_2^{-1}$ and $z=t_1^{-1}$ from the other side. We deform the contour across $z=t_1,t_2$. By (\ref{eq:Gres}) each of the two residues of $\rho/z$ tends to $1/((p^r;p^r)_\infty(q^r;q^r)_\infty)$, because for $t_3t_4t_5t_6=pq$ and $n_3+\ldots+n_6=-2$ the mesons of the remaining four chiral multiplets cancel in pairs by the inversion relation, e.g.\ $\mathcal G_r(t_3t_4,n_3+n_4)\,\mathcal G_r(t_5t_6,n_5+n_6)=1$. Hence
\[
c_0=\frac{2\cdot2\pi i}{(p^r;p^r)_\infty(q^r;q^r)_\infty}.
\]
For $\nu=\frac12$ we take $n_1=-n_2=\frac12$. The pinching poles at $z=t_1$ and $z=t_2$ then lie in the sectors $m=\frac12$ and $m=-\frac12\pmod r$, in each of which the pinching block has label zero, and the Weyl symmetry $(z,m)\mapsto(z^{-1},-m)$ pairs them. For $r>1$ the two sectors contribute one residue each, and for $r=1$ both residues occur in the same sector. This gives $c_{1/2}=c_0$. Finally, analytic continuation removes the auxiliary conditions on $t_6$ and the genericity of $p$ and $q$, which proves (\ref{eq:ellbeta}).

\subsection{\texorpdfstring{$W(E_7)$}{W(E7)} transformation and 72 dual theories}\label{sec:E7mult}

In this subsection we derive the first consequence of the elliptic beta integral (\ref{eq:ellbeta}), the $W(E_7)$ transformation of the lens index of the $SU(2)$ theory with eight fundamental chiral multiplets on $L(r,-1)\times S^1$. For $r=1$ it is the transformation of the elliptic hypergeometric $V$-function of Spiridonov and Rains \cite{Spiridonov:2003theta,Rains:2005lkc}, and on $L(r,1)\times S^1$ the corresponding transformations were obtained by Kels and Yamazaki \cite{Kels:2017toi}. It is the main input for the $W(F_4)$ symmetry of Section~\ref{sec:F4} and for the $\tau$-functions of Section~\ref{sec:tau}. Its hyperbolic limit, the lens $V$-function on $L(r,-1)_b$, is studied in \cite{Cetin:2026ctu} in connection with the $b$-$6j$ symbols of Teschner and Vartanov \cite{Teschner:2012em}.

Let us consider the sum/integral
\begin{equation}\label{eq:I8mult}
I_r(t,n)=\frac{(p^r;p^r)_\infty(q^r;q^r)_\infty}{4\pi i}\sum_{m\in\Z_r+\nu}\oint_{|z|=1}\frac{\prod_{j=1}^8\mathcal G_r(t_jz,n_j+m)\,\mathcal G_r(t_jz^{-1},n_j-m)}{\mathcal G_r(z^2,2m)\,\mathcal G_r(z^{-2},-2m)}\,\frac{dz}{z},
\end{equation}
where $\prod_{j=1}^8t_j=(pq)^2$ and $\sum_{j=1}^8n_j=-4$. It is the lens index of the $SU(2)$ theory with eight fundamental chiral multiplets on $L(r,-1)\times S^1$, see \cite{Spiridonov:2008zr} for $r=1$ and \cite{Kels:2017toi} for $L(r,1)$. As in (\ref{eq:ellbal}), the equality for the discrete labels specifies the lifts used in the integral. For $s^2=pq/\prod_{j\le4}t_j$ and $\sigma=-1-\frac12\sum_{j\le4}n_j$ one has
\begin{equation}\label{eq:E7mult}
I_r(t,n)=\prod_{\substack{1\le i<j\le4\\ \text{or }5\le i<j\le8}}\mathcal G_r(t_it_j,n_i+n_j)\;I_r(\tilde t,\tilde n),\qquad
(\tilde t_j,\tilde n_j)=\begin{cases}(st_j,\,n_j+\sigma),& j\le4,\\ (t_j/s,\,n_j-\sigma),& j\ge5.\end{cases}
\end{equation}
This is the multiplicative form of the transformation (\ref{eq:WE7}) of Section~\ref{sec:tau}. It follows from the classical argument for $r=1$, with labels added. One considers the lens index of the $SU(2)\times SU(2)$ theory with a bifundamental chiral multiplet and four fundamental chiral multiplets at each node, see Figure~\ref{fig:WE7}. Each node has six fundamental chiral multiplets, so either gauge group can be integrated out with (\ref{eq:ellbeta}). The bifundamental carries the fugacity $s$ and the label $\sigma$, and the balancing conditions $s^2\prod_{j\le4}t_j=pq$ and $2\sigma+\sum_{j\le4}n_j=-2$ of the two inner beta integrals fix $s$ and $\sigma$ as in (\ref{eq:E7mult}). Evaluating in the two orders gives the two sides of (\ref{eq:E7mult}), up to the factor $\mathcal G_r(s^2,2\sigma)$, which cancels. The meson factors of one half are moved to the other side with the inversion relation (\ref{eq:Gcalprop}). This works because their fugacities and labels add up to $(pq,-2)$, which is a consequence of the R-symmetry twist. The details are given in Appendix~\ref{app:WE7}. If $\sum_{j\le4}n_j$ is odd, then $\sigma$ is a half-integer and (\ref{eq:E7mult}) relates the two sectors $\nu=0$ and $\nu=\frac12$.

\begin{figure}[t]
\centering
\begin{tikzpicture}[font=\footnotesize,
  gn/.style={circle,draw,very thick,fill=blue!6,minimum size=1.25cm,inner sep=1pt},
  fl/.style={rectangle,draw,thick,fill=black!5,minimum size=0.62cm,inner sep=1pt}]
\node[gn] (G) at (0,0) {$SU(2)$};
\node[fl] (F1) at (-2.4,0.9) {$4$}; \node[fl] (F2) at (-2.4,-0.9) {$4$};
\draw[thick] (F1) -- (G) node[pos=0.45,above=2pt]{$Q_{1,\ldots,4}$};
\draw[thick] (F2) -- (G) node[pos=0.45,below=2pt]{$Q_{5,\ldots,8}$};
\node at (-1.05,-1.75) {$(t_j,n_j)$, \ $\prod_j t_j=(pq)^2$, \ $\sum_j n_j=-4$};
\node at (-1.05,-2.35) {\small electric theory};
\node at (2.15,0) {\Large$\Longleftrightarrow$};
\begin{scope}[xshift=7.0cm]
\node[gn] (H) at (0,0) {$SU(2)$};
\node[fl] (H1) at (-2.4,0.9) {$4$}; \node[fl] (H2) at (-2.4,-0.9) {$4$};
\draw[thick] (H1) -- (H) node[pos=0.45,above=2pt]{$\widetilde Q_{1,\ldots,4}$};
\draw[thick] (H2) -- (H) node[pos=0.45,below=2pt]{$\widetilde Q_{5,\ldots,8}$};
\draw[thick,red!60!black] (H1.north west) to[out=135,in=225,looseness=4] node[left]{$M_{ij}$} (H1.south west);
\draw[thick,red!60!black] (H2.north west) to[out=135,in=225,looseness=4] node[left]{$M_{ij}$} (H2.south west);
\node at (-1.05,-1.75) {$(\tilde t_j,\tilde n_j)$ of (\ref{eq:E7mult}), \ $W=\sum M_{ij}\widetilde Q_k\widetilde Q_l$};
\node at (-1.05,-2.35) {\small dual theory};
\end{scope}
\end{tikzpicture}
\caption{The duality behind the $W(E_7)$ transformation (\ref{eq:E7mult}). The eight chiral multiplets are split into two halves. In the dual theory the fugacities of each half are transformed by $s^{\pm1}$ and the labels by $\pm\sigma$, and the six mesons of each half appear as singlets.}
\label{fig:E7dual}
\end{figure}
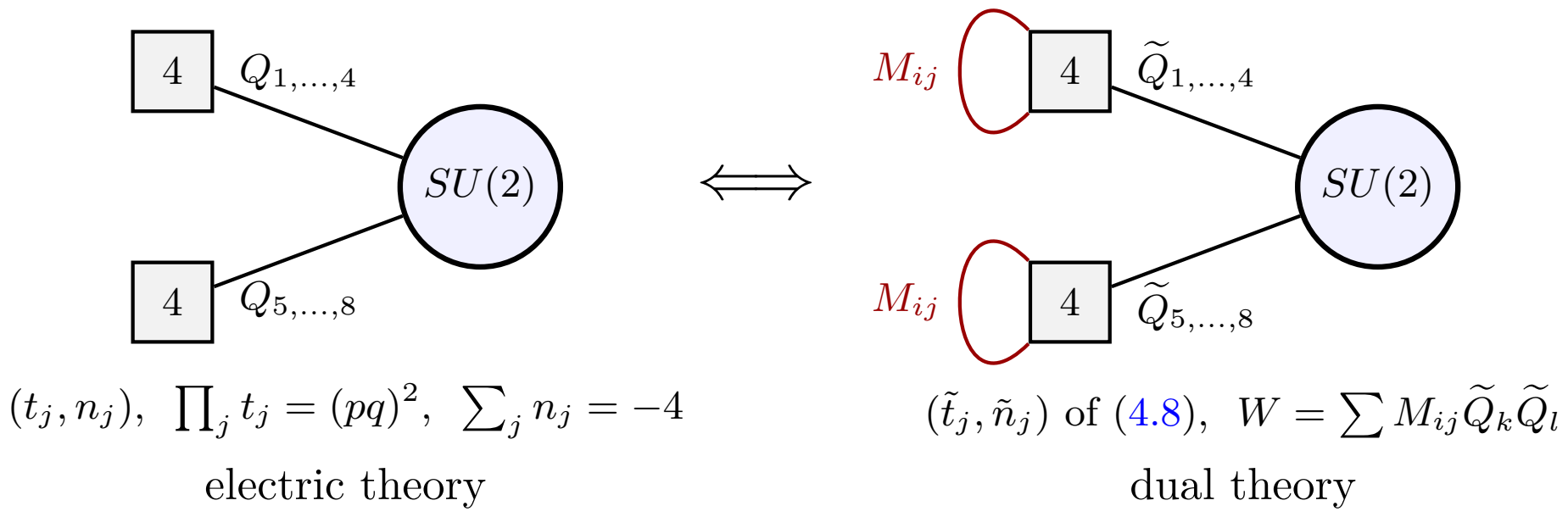

Together with the permutations of the eight parameters, (\ref{eq:E7mult}) generates an action of the Weyl group $W(E_7)$ on $I_r$. Since $|W(E_7)|/|S_8|=72$, one obtains $72$ different expressions for the same lens index. For $r=1$ these are the $72$ dual descriptions of the $SU(2)$ theory with four flavors found by Spiridonov and Vartanov \cite{Spiridonov:2008zr}, who suggested that the theory has a hidden global symmetry $E_7$. Dimofte and Gaiotto showed that the symmetry is indeed enhanced to $E_7$ when the theory is coupled to free five-dimensional hypermultiplets with suitable boundary conditions \cite{Dimofte:2012pd}. On $L(r,-1)\times S^1$ each dual theory carries in addition the discrete labels (\ref{eq:E7mult}), which are fixed by the R-symmetry twist. In gauge theory, (\ref{eq:E7mult}) is a duality between two $SU(2)$ theories \cite{Intriligator:1995ne,Csaki:1997cu}. The first has the chiral multiplets $Q_j$. The second has the chiral multiplets $\widetilde Q_j$ and twelve singlets $M_{ij}$, coupled through the superpotential $W=\sum M_{ij}\widetilde Q_k\widetilde Q_l$, where $\{i,j,k,l\}$ is one of the two halves, see Figure~\ref{fig:E7dual}.

\paragraph{Reduction to six chiral multiplets and $W(E_6)$.} We give a mass to a pair of the eight chiral multiplets by setting
\begin{equation}\label{eq:E6red}
t_7t_8=pq,\qquad n_7+n_8=-2 .
\end{equation}
On $L(r,-1)\times S^1$ the second condition is required in addition to the first one. It states that the mass term $Q_7Q_8$ carries the R-charge-two unit $(pq,-2)$, so it is allowed by the R-symmetry twist. By the inversion relation in (\ref{eq:Gcalprop}) the contributions of $Q_7$ and $Q_8$ cancel, $\mathcal G_r(t_7z^{\pm1},n_7\pm m)\,\mathcal G_r(t_8z^{\mp1},n_8\mp m)=1$, and the remaining six parameters satisfy the balancing conditions (\ref{eq:ellbal}). Thus (\ref{eq:E6red}) reduces the theory with four flavors to the theory with three flavors, whose lens index is given by the beta integral (\ref{eq:ellbeta}). The same reduction can also be applied in each of the $72$ dual descriptions, by imposing (\ref{eq:E6red}) on two of the transformed parameters (\ref{eq:E7mult}). The two parameters may belong to the same half or to different halves, and the reduced dual theories are in general different. For $r=1$ Spiridonov and Vartanov observed that the reduced dual theories have additional global symmetries, $SU(2)$ or $U(1)$ factors, and that the reduced index has the Weyl group symmetry $W(E_6)$ \cite{Spiridonov:2008zr}. Gahramanov and Vartanov explained these symmetries by coupling the theory with three flavors to free five-dimensional hypermultiplets. Then the explicit flavor symmetry $SU(6)$ is enhanced to $E_6$, as one can see from the expansion of the combined index in representations of $E_6$ \cite{Gahramanov:2013xsa}. This is the three-flavor counterpart of the $E_7$ enhancement of \cite{Dimofte:2012pd}.

On $L(r,-1)\times S^1$ the reduction in a dual description requires that the massive pair carries the R-charge-two unit $(pq,-2)$ in that description. If the two parameters belong to different halves, the shifts $+\sigma$ and $-\sigma$ of (\ref{eq:E7mult}) cancel in the sum of their labels, and the condition on the labels is the same in the two descriptions. If they belong to the same half, the condition is shifted by $\pm2\sigma$, which is compensated by the corresponding change of $s^2$ in the fugacities. In both cases the R-symmetry twist is respected. Therefore we expect that the reduced lens indices are related by the lens version of $W(E_6)$, with the label shifts inherited from (\ref{eq:E7mult}).

\subsection{\texorpdfstring{$W(F_4)$}{W(F4)} symmetry and S-duality}\label{sec:F4}

\begin{figure}[t]
\centering
\begin{tikzpicture}[font=\footnotesize,
  bx/.style={draw,rounded corners=3pt,thick,align=flush center,inner sep=4pt,text width=4.6cm,fill=#1},bx/.default=white,
  ar/.style={-{Stealth[length=5pt]},thick}]
\node[bx=white,text width=5.2cm] (B) at (0,0) {elliptic beta integral (\ref{eq:ellbeta})\\ $\sum n=-2$, \ $SU(2)$ with six chirals};
\node[bx=white] (E) at (-4.0,-2.1) {$W(E_7)$ transformation (\ref{eq:E7mult})\\ $\sum n=-4$, \ 72 dual theories};
\node[bx=white] (F) at (4.0,-2.1) {$W(F_4)$ symmetry (\ref{eq:F4})\\ auxiliary labels (\ref{eq:F4aux})};
\node[bx=white] (T) at (-4.0,-4.2) {$\tau$-functions of the elliptic\\ Painlev\'e equation, Section~\ref{sec:tau}};
\node[bx=white] (S) at (4.0,-4.2) {S-duality\\ crossing (\ref{eq:crossing})};
\draw[ar] (B.west) -- node[above,sloped]{twice} (E.north);
\draw[ar] (B.east) -- node[above,sloped]{twice} (F.north);
\draw[ar] (E) -- node[above]{once} (F);
\draw[ar] (E) -- (T);
\draw[ar] (F) -- (S);
\end{tikzpicture}
\caption{The transformations implied by the elliptic beta integral on $L(r,-1)\times S^1$. The $W(F_4)$ symmetry uses the beta integral twice and the $W(E_7)$ transformation once, together with the inversion relation. The $W(E_7)$ transformation is also the input for the $\tau$-functions of Section~\ref{sec:tau}.}
\label{fig:F4logic}
\end{figure}
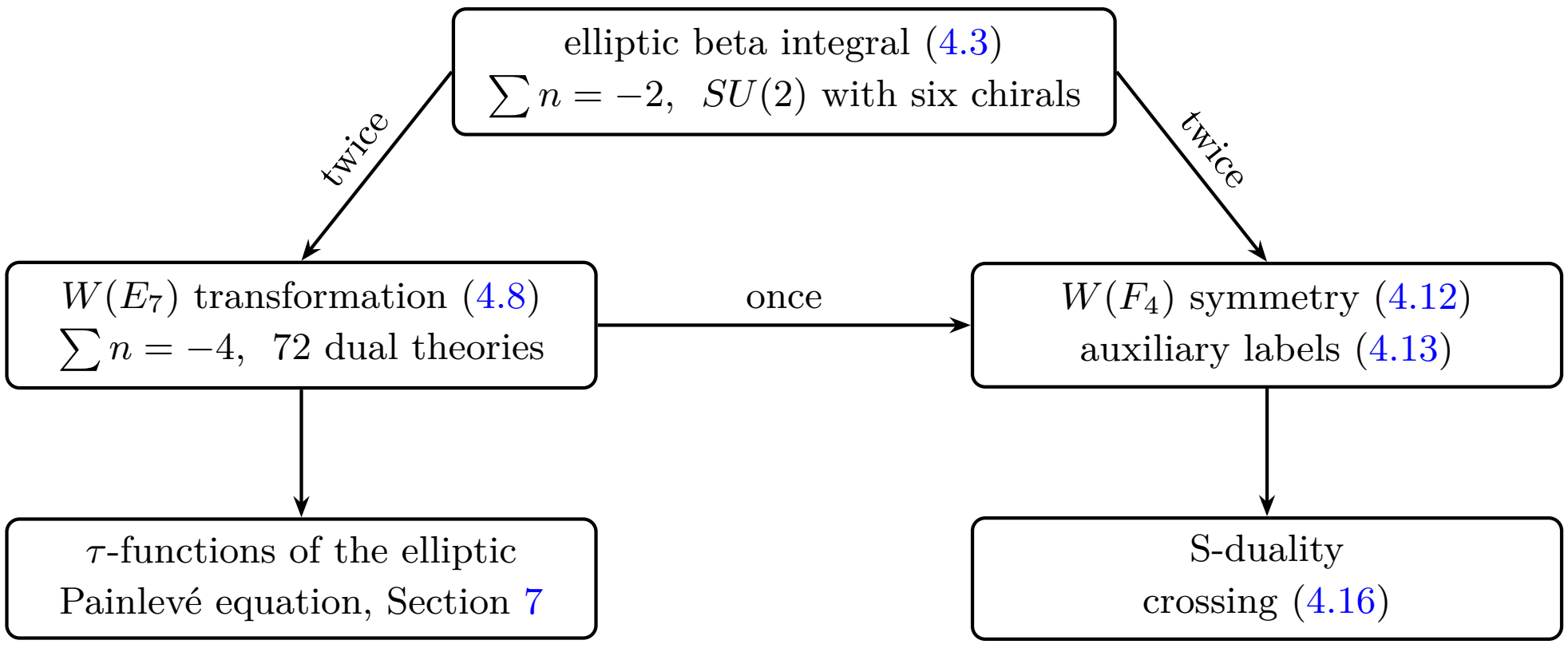

In this subsection we extend the $W(F_4)$ symmetry found by van de Bult \cite{vandeBult:2009F4} to $L(r,-1)\times S^1$. Gadde, Pomoni, Rastelli and Razamat showed that this symmetry is the statement of S-duality \cite{Seiberg:1994aj} for the superconformal index of the four-dimensional $\mathcal N=2$ $SU(2)$ theory with four flavors \cite{Gadde:2009kb}. We apply their interpretation to the $\mathcal N=1$ lens index on $L(r,-1)\times S^1$. The logic of the subsection is shown in Figure~\ref{fig:F4logic}.

Van de Bult studied a special case of the elliptic hypergeometric integral with sixteen parameters, of which five are independent, and showed that it is invariant under the Weyl group $W(F_4)$ \cite{vandeBult:2009F4}. In gauge theory it is the index of the following $\mathcal N=1$ theory \cite{Gadde:2009kb}:
\begin{itemize}
\item an $SU(2)$ vector multiplet and an adjoint chiral multiplet $X$;
\item four fundamental chiral multiplets $Q_k$ and four fundamental chiral multiplets $\widetilde Q_k$, $k=1,\ldots,4$;
\item the superpotential $W=\sum_{k=1}^4Q_kX\widetilde Q_k$.
\end{itemize}
For a suitable choice of the fugacities this is the four-dimensional $\mathcal N=2$ $SU(2)$ theory with four flavors, where $X$ is the adjoint chiral multiplet of the $\mathcal N=2$ vector multiplet. On $L(r,-1)\times S^1$ we assign the following fugacities and labels:
\begin{equation}\label{eq:F4fields}
X:\ (w,\beta),\qquad Q_k:\ (t_k,n_k),\qquad \widetilde Q_k:\ \Big(\frac{pq}{wt_k},\,-2-\beta-n_k\Big).
\end{equation}
Then each term of the superpotential carries exactly the R-charge-two unit $(pq,-2)$. By the inversion relation in (\ref{eq:Gcalprop}), the contribution of $\widetilde Q_k$ is $1/\mathcal G_r(wt_kz^{\pm1},\beta+n_k\pm m)$. Therefore the lens index takes the form
\begin{equation}\label{eq:F4int}
J_r(w,\beta;t,n)=\frac{(p^r;p^r)_\infty(q^r;q^r)_\infty}{4\pi i}\sum_{m}\oint_{|z|=1}\frac{\mathcal G_r(wz^{\pm2},\beta\pm2m)}{\mathcal G_r(z^{\pm2},\pm2m)}\prod_{k=1}^4\frac{\mathcal G_r(t_kz^{\pm1},n_k\pm m)}{\mathcal G_r(wt_kz^{\pm1},\beta+n_k\pm m)}\,\frac{dz}{z} .
\end{equation}
Here the signs in the arguments are correlated as before, and the sum runs over $m\in\Z_r$, or over $m\in\frac12+\Z_r$ when the labels $n_k$ are half-integers. We have omitted the $z$-independent factor $\mathcal G_r(w,\beta)$, which is the contribution of the Cartan component of $X$. For $r=1$ the labels drop out up to monomials, and (\ref{eq:F4int}) is the integral of van de Bult. In contrast to (\ref{eq:I8mult}), there is no balancing condition. The integral depends on the five continuous parameters $(w,t_1,\ldots,t_4)$ and on the five labels $(\beta,n_1,\ldots,n_4)$.

The integral (\ref{eq:F4int}) has the following manifest symmetries:
\begin{itemize}
\item the permutations of the four flavors $(t_k,n_k)$;
\item the exchange $Q_k\leftrightarrow\widetilde Q_k$ for each $k$, i.e.\ $(t_k,n_k)\mapsto(pq/wt_k,-2-\beta-n_k)$, which follows from the inversion relation.
\end{itemize}
Together they generate the Weyl group $W(B_4)$ of order $2^4\cdot4!=384$. The non-trivial statement is the following transformation:
\begin{equation}\label{eq:F4}
J_r(w,\beta;t,n)=J_r\Big(w,\beta;\ \frac{\sqrt{t_1t_2t_3t_4}}{t_k},\ \frac12\sum_{l=1}^4n_l-n_k\Big).
\end{equation}
Together with $W(B_4)$ it generates an action of $W(F_4)$, of order $1152$, which leaves $J_r$ invariant. Writing $\nu=n_k\bmod 1$, the transformed sector is $\nu'\equiv\tfrac12\sum_k n_k-\nu\pmod 1$. An odd sum interchanges the integral and half-integral sectors. The structure of the symmetry group is the following. The Weyl group $W(B_4)$ contains the Weyl group $W(D_4)$ of the flavor group $SO(8)$ as a subgroup of index two, and $W(F_4)=W(D_4)\rtimes S_3$, where $S_3$ is the group of outer automorphisms of $D_4$, i.e.\ the triality of $SO(8)$. Since $|W(F_4)|/|W(B_4)|=3$, the transformation (\ref{eq:F4}) relates three different forms of the integral. Below we show that they are the three channels of S-duality.

The proof of van de Bult uses only three ingredients: the elliptic beta integral, applied twice, the $W(E_7)$ transformation, applied once, and the inversion relation of the elliptic gamma function. On $L(r,-1)\times S^1$ these ingredients are (\ref{eq:ellbeta}), (\ref{eq:E7mult}) and the inversion relation in (\ref{eq:Gcalprop}). We adapt the proof by giving the auxiliary parameters discrete labels. These labels satisfy the same linear relations as the fugacities. The auxiliary parameters $s_1,s_2,u_1,u_2$ of the proof satisfy $s_1s_2=w$, $s_1u_1=t_3$ and $s_1u_2=t_4$. We assign to them the labels
\begin{equation}\label{eq:F4aux}
\sigma_1=\beta+1+\tfrac12(n_3+n_4),\qquad \sigma_2=-1-\tfrac12(n_3+n_4),\qquad \mu_{1,2}=-1-\beta\pm\tfrac12(n_3-n_4),
\end{equation}
which satisfy $\sigma_1+\sigma_2=\beta$, $\sigma_1+\mu_1=n_3$ and $\sigma_1+\mu_2=n_4$. For a fixed gauge label $m$, the first auxiliary beta evaluation has labels $\sigma_1\pm m,\sigma_2\pm m,\mu_1,\mu_2$. Their sum is $2\beta+\mu_1+\mu_2=-2$. In the intermediate eight-parameter integral the four auxiliary labels sum to $2\beta$, and the two flavor pairs $(n_i,-2-\beta-n_i)$, $i=1,2$, contribute $-4-2\beta$. The reflection shifts $\sigma_1$ and $\sigma_2$ in opposite directions, preserving the balance of the final beta evaluation. The remaining pairings follow from $\sigma_2+\mu_1=-2-\beta-n_4$ and $\sigma_2+\mu_2=-2-\beta-n_3$. This is the same mechanism as in the proof of (\ref{eq:E7mult}). The labels (\ref{eq:F4aux}) contain the shift $-1$, which is half of the twist $-2$. The half-integer labels in (\ref{eq:F4}) come instead from $\frac12\sum_ln_l$ when $\sum_ln_l$ is odd.

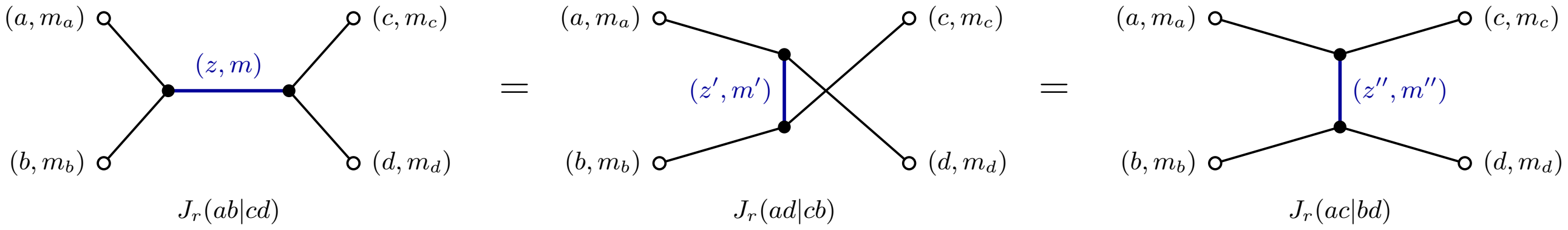
\begin{figure}[t]
\centering
\resizebox{\textwidth}{!}{\begin{tikzpicture}[font=\footnotesize,
  ext/.style={circle,draw,thick,fill=white,inner sep=1.5pt},
  vx/.style={circle,fill=black,inner sep=1.6pt}]
\begin{scope}
\coordinate (A) at (-1.2,0.9); \coordinate (B) at (-1.2,-0.9); \coordinate (C) at (1.9,0.9); \coordinate (D) at (1.9,-0.9);
\coordinate (V1) at (-0.4,0); \coordinate (V2) at (1.1,0);
\draw[thick] (A) -- (V1) -- (B); \draw[thick] (C) -- (V2) -- (D);
\draw[very thick,blue!60!black] (V1) -- node[above]{$(z,m)$} (V2);
\node[vx] at (V1) {}; \node[vx] at (V2) {};
\node[ext,label=left:{$(a,m_a)$}] at (A) {}; \node[ext,label=left:{$(b,m_b)$}] at (B) {};
\node[ext,label=right:{$(c,m_c)$}] at (C) {}; \node[ext,label=right:{$(d,m_d)$}] at (D) {};
\node at (0.35,-1.5) {$J_r(ab|cd)$};
\end{scope}
\node at (3.9,0) {\Large$=$};
\begin{scope}[xshift=6.9cm]
\coordinate (A) at (-1.2,0.9); \coordinate (B) at (-1.2,-0.9); \coordinate (C) at (1.9,0.9); \coordinate (D) at (1.9,-0.9);
\coordinate (V1) at (0.35,0.45); \coordinate (V2) at (0.35,-0.45);
\draw[thick] (A) -- (V1) -- (D); \draw[thick] (B) -- (V2) -- (C);
\draw[very thick,blue!60!black] (V1) -- node[left]{$(z',m')$} (V2);
\node[vx] at (V1) {}; \node[vx] at (V2) {};
\node[ext,label=left:{$(a,m_a)$}] at (A) {}; \node[ext,label=left:{$(b,m_b)$}] at (B) {};
\node[ext,label=right:{$(c,m_c)$}] at (C) {}; \node[ext,label=right:{$(d,m_d)$}] at (D) {};
\node at (0.35,-1.5) {$J_r(ad|cb)$};
\end{scope}
\node at (10.6,0) {\Large$=$};
\begin{scope}[xshift=13.8cm]
\coordinate (A) at (-1.2,0.9); \coordinate (B) at (-1.2,-0.9); \coordinate (C) at (1.9,0.9); \coordinate (D) at (1.9,-0.9);
\coordinate (V1) at (0.35,0.45); \coordinate (V2) at (0.35,-0.45);
\draw[thick] (A) -- (V1) -- (C); \draw[thick] (B) -- (V2) -- (D);
\draw[very thick,blue!60!black] (V1) -- node[right]{$(z'',m'')$} (V2);
\node[vx] at (V1) {}; \node[vx] at (V2) {};
\node[ext,label=left:{$(a,m_a)$}] at (A) {}; \node[ext,label=left:{$(b,m_b)$}] at (B) {};
\node[ext,label=right:{$(c,m_c)$}] at (C) {}; \node[ext,label=right:{$(d,m_d)$}] at (D) {};
\node at (0.35,-1.5) {$J_r(ac|bd)$};
\end{scope}
\end{tikzpicture}}
\caption{S-duality of the $SU(2)$ theory with four flavors on $L(r,-1)\times S^1$ as crossing symmetry of the $\mathcal N=1$ lens index \cite{Gadde:2009kb}. External edges carry the fugacities and holonomy labels of the four flavor groups, vertices are trinions (\ref{eq:trinion}), and the internal edge carries the gauge variables. The three channels are related by the $W(F_4)$ transformation (\ref{eq:F4}) and correspond to the three cosets $W(F_4)/W(B_4)$, i.e.\ to the triality of $SO(8)$.}
\label{fig:crossing}
\end{figure}

\paragraph{S-duality.} Following the work \cite{Gadde:2009kb}, we interpret (\ref{eq:F4}) as S-duality. The $SU(2)$ theory with four flavors is obtained by gluing two trinions with a tube \cite{Gaiotto:2009we}. The trinions are trifundamental half-hypermultiplets of $SU(2)^3$, and the tube is an $\mathcal N=2$ vector multiplet. On $L(r,-1)\times S^1$ the fields of the trinion have the fugacities and labels
\begin{equation}\label{eq:trinion}
\Big(s\,a^{\pm1}b^{\pm1}c^{\pm1},\ n_0\pm m_a\pm m_b\pm m_c\Big),\qquad s=\sqrt{\frac{pq}{w}},\qquad n_0=-1-\frac{\beta}{2},
\end{equation}
where $(w,\beta)$ are the fugacity and the label of $X$, and the signs in the fugacity and in the label are correlated. The values of $s$ and $n_0$ follow from the pairing of $Q_k$ and $\widetilde Q_k$ of (\ref{eq:F4fields}). The index in the channel in which $(a,b)$ and $(c,d)$ couple to the same trinion is (\ref{eq:F4int}) with
\begin{equation}\label{eq:schannel}
t=\big(s\,ab,\ s\,ab^{-1},\ s\,cd,\ s\,cd^{-1}\big),\qquad n=\big(n_0+m_a+m_b,\ n_0+m_a-m_b,\ n_0+m_c+m_d,\ n_0+m_c-m_d\big).
\end{equation}
We denote it by $J_r(ab|cd)$. The transformation (\ref{eq:F4}) maps (\ref{eq:schannel}) to the channel $(ad|cb)$, up to Weyl reflections and a permutation, and together with the manifest symmetries one obtains
\begin{equation}\label{eq:crossing}
J_r(ab|cd)=J_r(ad|cb)=J_r(ac|bd) ,
\end{equation}
see Figure~\ref{fig:crossing}.

As in \cite{Gadde:2009kb}, this suggests a two-dimensional topological field theory. Its states are labeled by pairs $(a,m_a)$ of an $SU(2)$ fugacity and a holonomy label. With the structure constants and the measure
\begin{equation}\label{eq:TQFTdata}
\begin{aligned}
C\big((a,m_a),(b,m_b),(c,m_c)\big)&=\prod_{\pm,\pm,\pm}\mathcal G_r\big(s\,a^{\pm1}b^{\pm1}c^{\pm1},\ n_0\pm m_a\pm m_b\pm m_c\big),\\
d\mu(z,m)&=\frac{(p^r;p^r)_\infty(q^r;q^r)_\infty}{4\pi i}\,\mathcal G_r(w,\beta)\,\frac{\mathcal G_r(wz^{\pm2},\beta\pm2m)}{\mathcal G_r(z^{\pm2},\pm2m)}\,\frac{dz}{z},
\end{aligned}
\end{equation}
where the product in $C$ runs over the eight correlated choices of signs, one has
\[
\mathcal G_r(w,\beta)\,J_r(ab|cd)=\sum_{m}\oint d\mu(z,m)\ C\big((a,m_a),(b,m_b),(z,m)\big)\,C\big((z,m),(c,m_c),(d,m_d)\big),
\]
and (\ref{eq:crossing}) is the associativity of the product defined by $C$ and $d\mu$.

\paragraph{Hyperbolic limit.} In the hyperbolic limit (\ref{eq:ehlim}) the integral (\ref{eq:F4int}) becomes the partition function on $L(r,-1)_b$ of the three-dimensional $\mathcal N=2$ $SU(2)$ theory with an adjoint chiral multiplet and four flavors. With the signed block (\ref{eq:ghat}) and additive parameters $(\mu_k,u_k)$ for the flavors and $(\mu_X,\beta)$ for $X$, it reads
\[
\sum_{y}\int\frac{\widehat\gamma_r(\mu_X\pm2z,\beta\pm2y)}{\widehat\gamma_r(\pm2z,\pm2y)}\prod_{k=1}^4\frac{\widehat\gamma_r(\mu_k\pm z,u_k\pm y)}{\widehat\gamma_r(\mu_X+\mu_k\pm z,\beta+u_k\pm y)}\,\frac{dz}{i\sw},
\]
and (\ref{eq:F4}) becomes its invariance under $\mu_k\to\frac12\sum_l\mu_l-\mu_k$, $u_k\to\frac12\sum_lu_l-u_k$.\footnote{For $r=1$ it is the hyperbolic $W(F_4)$ symmetry of van de Bult. The signs $\epsilon_r$ are needed, since for the block $\gtr$ the identity fails. The signed block also appears in (\ref{eq:hypbeta}).}

\paragraph{Common origin with the \texorpdfstring{$\tau$}{tau}-functions.} The elliptic beta integral (\ref{eq:ellbeta}) implies the $W(E_7)$ transformation (\ref{eq:E7mult}). Together they imply the $W(F_4)$ symmetry (\ref{eq:F4}). The $W(E_7)$ transformation also underlies the $\tau$-functions of the elliptic Painlev\'e equation of Section~\ref{sec:tau}. Thus the crossing symmetry (\ref{eq:crossing}) and the elliptic Painlev\'e equation on $L(r,-1)$ have a common origin in the same two identities, see Figure~\ref{fig:F4logic}. The integral (\ref{eq:F4int}) differs from the integral (\ref{eq:I8mult}) which enters the $\tau$-function, but in both cases the R-symmetry twist enters only through the labels of the auxiliary parameters, i.e.\ through the shift $-1$ in (\ref{eq:F4aux}) and in (\ref{eq:tildex}).

\section{Limits of the elliptic beta integral}\label{sec:limits}

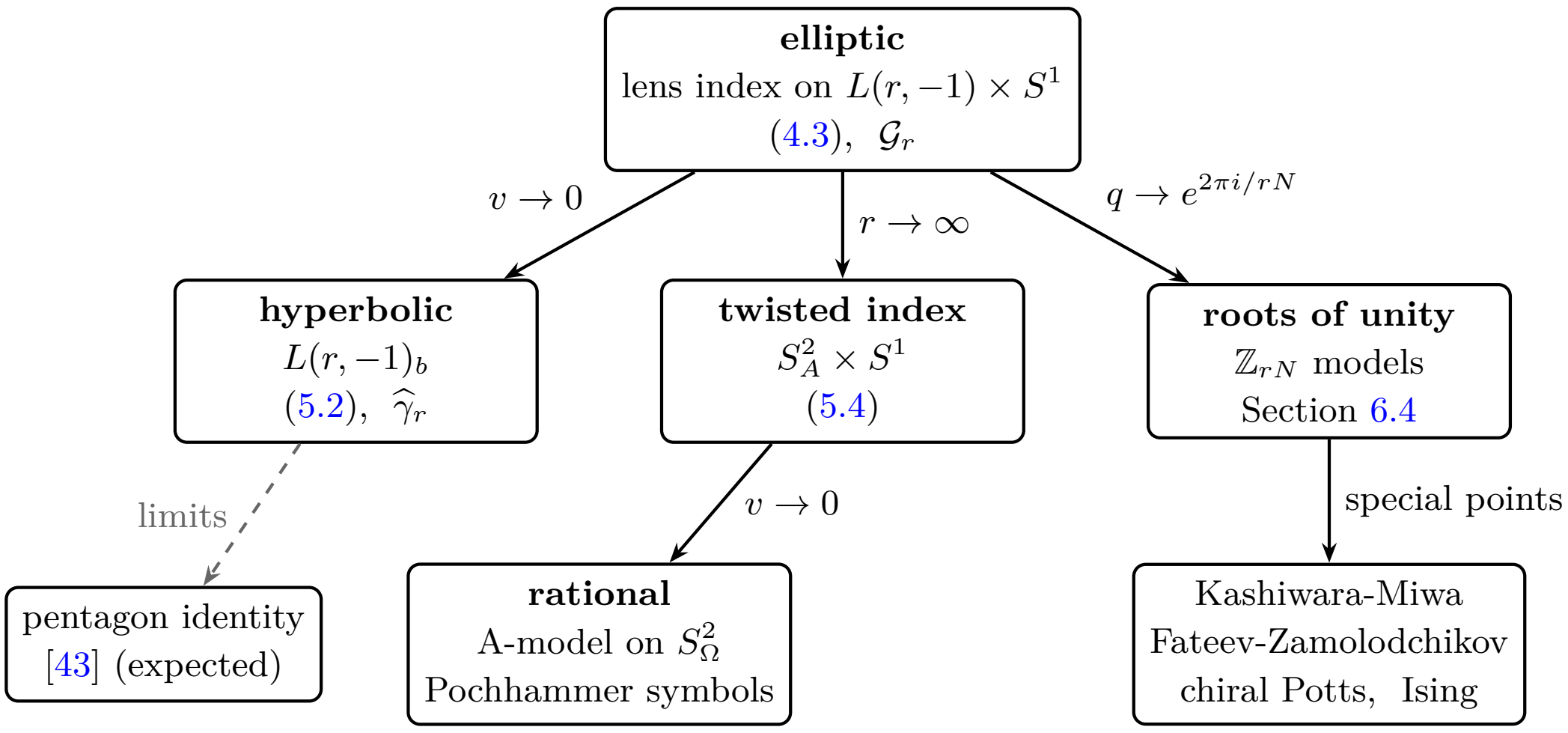
\begin{figure}[t]
\centering
\begin{tikzpicture}[font=\footnotesize,
  bx/.style={draw,rounded corners=3pt,thick,align=flush center,inner sep=4pt,minimum width=3.2cm,fill=#1},bx/.default=white,
  ar/.style={-{Stealth[length=5pt]},thick}]
\node[bx=white] (E) at (0,0) {\textbf{elliptic}\\ lens index on $L(r,-1)\times S^1$\\ (\ref{eq:ellbeta}), \ $\mathcal G_r$};
\node[bx=white] (H) at (-4.3,-2.4) {\textbf{hyperbolic}\\ $L(r,-1)_b$\\ (\ref{eq:hypbeta}), \ $\widehat\gamma_r$};
\node[bx=white] (T) at (0,-2.4) {\textbf{twisted index}\\ $S^2_A\times S^1$\\ (\ref{eq:twbeta})};
\node[bx=white] (R) at (4.3,-2.4) {\textbf{roots of unity}\\ $\Z_{rN}$ models\\ Section~\ref{sec:roots}};
\node[bx=white] (A) at (-2.15,-4.9) {\textbf{rational}\\ A-model on $S^2_\Omega$\\ Pochhammer symbols};
\node[bx=white] (K) at (4.3,-4.9) {Kashiwara-Miwa\\ Fateev-Zamolodchikov\\ chiral Potts, \ Ising};
\node[bx=white,minimum width=2.3cm] (P) at (-6.0,-4.9) {pentagon identity\\ \cite{Cetin:2026ctu} (expected)};
\draw[ar] (E) -- node[above left]{$v\to0$} (H);
\draw[ar] (E) -- node[right]{$r\to\infty$} (T);
\draw[ar] (E) -- node[above right]{$q\to e^{2\pi i/rN}$} (R);
\draw[ar] (T) -- node[right=2pt,pos=0.5]{$v\to0$} (A);
\draw[ar] (R) -- node[right]{special points} (K);
\draw[ar,dashed,black!60] (H) -- node[left=2pt,pos=0.5]{limits} (P);
\end{tikzpicture}
\caption{Limits of the elliptic beta integral (\ref{eq:ellbeta}) and of the mirror lens master solution. The vertical limit $r\to\infty$ of the full index requires control of the flux tail. For the standard family the same diagram holds with $L(r,1)$, the superconformal index on $S^2\times S^1$ and the two-dimensional theory on $S^2$ without the twist.}
\label{fig:limits}
\end{figure}

In this section we study limits of the elliptic beta integral (\ref{eq:ellbeta}). The hyperbolic limit gives the lens hyperbolic beta integral on $L(r,-1)_b$. At fixed flux the large $r$ limit reproduces the blocks of the topologically twisted index on $S^2\times S^1$. Finally, the limit $p\to0$ gives a lens version of the Nassrallah-Rahman integral and formal lens versions of the residue limits of van de Bult and Rains. The limits are summarized in Figure~\ref{fig:limits}.

\subsection{Reduction to \texorpdfstring{$L(r,-1)_b$}{L(r,-1)b}}

In the limit (\ref{eq:ehlim}) the identity (\ref{eq:ellbeta}) becomes the $L(r,-1)$ lens hyperbolic beta integral. The limit can be taken as in the work of Gahramanov and Kels \cite{Gahramanov:2016ilb}, see also \cite{Dolan:2011rp,Gahramanov:2013gpo} for the reduction of superconformal indices to partition functions on $S_b^3$. Since the monomials of (\ref{eq:Gext}) tend to signs, the result is written in terms of the signed block (\ref{eq:ghat}). For $\Re g_j>0$ and
\begin{equation}
\sum_{j=1}^6g_j=\omega,\qquad \sum_{j=1}^6n_j=-2,
\end{equation}
one obtains
\begin{equation}\label{eq:hypbeta}
\sum_{m\in\Z_r+\nu}\int_{-i\infty}^{i\infty}\frac{\prod_{j=1}^6\widehat\gamma_r(g_j\pm z,n_j\pm m)}{\widehat\gamma_r(\pm2z,\pm2m)}\,\frac{dz}{i\sw}=(-1)^{2\nu+1}\,2r\prod_{1\le j<k\le6}\widehat\gamma_r(g_j+g_k,n_j+n_k),
\end{equation}
where $\pm$ denotes the product over both signs. This is the $L(r,-1)$ counterpart of their $L(r,1)$ lens hyperbolic beta integral. It is the equality of the partition functions on $L(r,-1)_b$ of the three-dimensional theories obtained by reducing the theories of Figure~\ref{fig:su2}. The signs $\epsilon_r$ are needed here, and the two sectors differ by the overall sign $(-1)^{2\nu}$. The overall sign comes from the monomials $(-pq/x)^{y(y+1)/2}$ of (\ref{eq:Gcal}), which tend to $(-1)^{y(y+1)/2}$. Their total exponents on the two sides of (\ref{eq:ellbeta}) differ by $\sum_an_a^2-1-2m^2$, which is odd for $\nu=0$ and even for $\nu=\frac12$.

\subsection{Large \texorpdfstring{$r$}{r} limit and the topologically twisted index}\label{sec:twisted}

We now take $r\to\infty$ at fixed $p$, $q$ and fixed labels. The nomes $p^r$ and $q^r$ tend to zero, and only the letters near the corner of the lattice in Figure~\ref{fig:shifts} survive. For $y\ge0$ only the bosonic letters with $A+K=y$ remain, and no fermionic letters remain. At fixed label one finds
\begin{equation}\label{eq:Ginf}
\lim_{r\to\infty}\mathcal G_r(x,y)=
\begin{cases}
\displaystyle\Big(-\frac{pq}{x}\Big)^{\frac{y(y+1)}{2}}\prod_{a=0}^{y}\frac{1}{1-xp^aq^{y-a}}, & y\ge0,\\[4mm]
\displaystyle(-x)^{-\frac{(y+1)(y+2)}{2}}\prod_{a=0}^{-y-2}\Big(1-\frac{p^{a+1}q^{-y-1-a}}{x}\Big), & y\le-1 .
\end{cases}
\end{equation}
The product for $y=-1$ is empty. Write $p=ts$ and $q=ts^{-1}$. Then the product for $y\ge0$ becomes
\[
\prod_{a=0}^{y}\frac{1}{1-xp^aq^{y-a}}=\prod_{j=-y/2}^{y/2}\frac{1}{1-xt^ys^{2j}} .
\]
This is the one-loop determinant of a chiral multiplet in the refined topologically twisted index on $S^2\times S^1$ \cite{Benini:2015noa}. Here $s$ is the fugacity of the rotation of $S^2$, $y=\mathfrak m-\Delta$, where $\mathfrak m$ is the magnetic flux and $\Delta$ is the R-charge, and $y+1$ is the number of zero modes on $S^2$. For $y\le-2$ the fermionic zero modes give the numerator. The inversion relation of (\ref{eq:Gcalprop}) holds in the limit, and the twist is still visible as the shift $-2$. Taking the limit of each fixed-flux integrand in (\ref{eq:ellbeta}) suggests the following identity. For $|t_a|<1$ and (\ref{eq:ellbal}) we conjecture
\begin{equation}\label{eq:twbeta}
\frac{1}{4\pi i}\sum_{m\in\Z+\nu}\ \oint_{|z|=1}\lim_{r\to\infty}\Delta_r(z,m)\,\frac{dz}{z}=\prod_{1\le a<b\le6}\lim_{r\to\infty}\mathcal G_r(t_at_b,n_a+n_b),
\end{equation}
where every block is replaced by the right-hand side of (\ref{eq:Ginf}). The sum now runs over all fluxes $m\in\Z+\nu$, and the products are finite. To pass to the full flux sum, choose representatives $m\in(\Z+\nu)\cap[-r/2,r/2)$. A sufficient estimate is that the sum of the absolute contour integrals over $|m|>M$ tends to zero uniformly in $r$ as $M\to\infty$. The fixed-flux calculation leaves this tail estimate open. The proposed identity (\ref{eq:twbeta}) expresses the equality of the topologically twisted indices of the theories of Figure~\ref{fig:su2} on $S^2\times S^1$.

This suggests a geometric picture. The lens space $L(r,\pm1)$ is a circle bundle of degree $\pm r$ over $S^2$. For $r\to\infty$ the fiber shrinks, and the fixed-flux determinants tend to those of an index on $S^2\times S^1$. For the standard family the R-symmetry bundle is trivial, and one obtains the superconformal index on $S^2\times S^1$ \cite{Kim:2009wb,Imamura:2011su,Benini:2011nc}. The corresponding star-triangle relation was obtained in \cite{Gahramanov:2015cva}. The basic hypergeometric identities behind the superconformal index on $S^2\times S^1$, with a sum over fluxes and an integral over holonomies, were studied in \cite{Gahramanov:2016wxi,Rosengren:2018plo}. For $L(r,-1)$ the R-symmetry twist of Section~\ref{sec:loc} survives on the base. This matches the determinants (\ref{eq:Ginf}) of the topologically twisted index. Shrinking the remaining circle, $x=e^{2\pi ivz}$ with $v\to0$, turns the products (\ref{eq:Ginf}) into Pochhammer symbols. These are the one-loop determinants of the $\Omega$-deformed A-model on $S^2$ \cite{Closset:2015rna}, and the corresponding rational identities belong to the class of \cite{Sarkissian:2020pwa}.

\subsection{Basic hypergeometric limits}\label{sec:basic}

The limit $p\to0$ at fixed $q$ reduces elliptic hypergeometric integrals to basic hypergeometric integrals. For $r=1$ the simplest example is the Nassrallah-Rahman integral \cite{Nassrallah:1985,Gasper:2004}. Van de Bult and Rains systematically studied the limits of the elliptic beta integral in which the parameters scale as powers of $p$, and obtained a hierarchy of basic hypergeometric integrals and summation formulas \cite{vandeBult:2009br}. Van de Bult extended this list by limits in which the residues of poles crossing the contour give unilateral and bilateral series \cite{vandeBult:2013more}. In this subsection we consider the lens versions of these two types of limits.

For these limits we need the monomial part of the extended block (\ref{eq:Gcal}) explicitly. Iterating (\ref{eq:Gext}) one finds
\begin{equation}\label{eq:Gmono}
\mathcal G_r(x,y)=(-1)^{f_y}\,(pq)^{e_y}\,x^{f_y}\,G_r\big(x,\red y\big),
\end{equation}
where, for $y=Y+kr$ with $0\le Y\le r-1$,
\[
e_y=\frac{y(y+1)}{2}+\sum_{j=0}^{k-1}\frac{(Y+jr)(Y+jr+1)}{2},\qquad f_y=\sum_{j=0}^{k-1}(Y+jr+1)-\frac{y(y+1)}{2},
\]
and $\sum_{j=0}^{k-1}=-\sum_{j=k}^{-1}$ for $k<0$. For $0\le y\le r-1$ one has $e_y=-f_y=\frac{y(y+1)}2$. As $p\to0$ at fixed $x$, only the factor with $a=0$ of the product (\ref{eq:Gell}) survives, and
\begin{equation}\label{eq:Gp0}
G_r(x,y)\ \xrightarrow{\ p\to0\ }\ \frac{1}{\big(xq^{\red y};q^r\big)_\infty}=\prod_{\substack{n\ge0\\ n\equiv y\ (\mathrm{mod}\ r)}}\frac{1}{1-xq^n} .
\end{equation}
Therefore
\begin{equation}\label{eq:gq}
p^{-e_y}\,\mathcal G_r(x,y)\ \xrightarrow{\ p\to0\ }\ \frac{(-x)^{f_y}\,q^{e_y}}{\big(xq^{\red y};q^r\big)_\infty} .
\end{equation}

\paragraph{Nassrallah-Rahman limit.} For $r=1$ one keeps $t_1,\ldots,t_5$ fixed and sets $t_6=pq/A$ with $A=\prod_{a=1}^5t_a$. By the inversion relation every elliptic gamma function then has a $p$-independent argument, and $p\to0$ gives \cite{Nassrallah:1985}
\begin{equation}\label{eq:NR}
\frac{(q;q)_\infty}{2}\oint_{|z|=1}\frac{(Az^{\pm1},z^{\pm2};q)_\infty}{\prod_{a=1}^5(t_az^{\pm1};q)_\infty}\,\frac{dz}{2\pi iz}=\frac{\prod_{a=1}^5(A/t_a;q)_\infty}{\prod_{1\le a<b\le5}(t_at_b;q)_\infty},\qquad |t_a|<1 .
\end{equation}
On $L(r,-1)\times S^1$ we keep in addition the labels $n_1,\ldots,n_5$ fixed and set $N=\sum_{a=1}^5n_a$. The balancing conditions (\ref{eq:ellbal}) give $n_6=-2-N$. By the inversion relation in (\ref{eq:Gcalprop}),
\[
\mathcal G_r\big(t_6z^{\pm1},n_6\pm m\big)=\frac{1}{\mathcal G_r(Az^{\mp1},N\mp m)},\qquad \mathcal G_r(t_at_6,n_a+n_6)=\frac{1}{\mathcal G_r(A/t_a,N-n_a)} ,
\]
so that again all arguments are independent of $p$. The R-symmetry twist enters only through the label $-2-N$ of the sixth chiral multiplet. By (\ref{eq:gq}) the sector $m$ of the left-hand side of (\ref{eq:ellbeta}) behaves as $p^{E(m)}$ and the right-hand side as $p^{E_0}$, with
\[
E(m)=\sum_{a=1}^5\big(e_{n_a+m}+e_{n_a-m}\big)-e_{N+m}-e_{N-m}-e_{2m}-e_{-2m},\qquad E_0=\sum_{1\le a<b\le5}e_{n_a+n_b}-\sum_{a=1}^5e_{N-n_a} .
\]
Let $S=\{m\in\Z_r+\nu:E(m)=E_0\}$ and assume that $E(m)\ge E_0$ for all $m$. Then the limit $p\to0$ of (\ref{eq:ellbeta}) gives
\begin{multline}\label{eq:lensNR}
\frac{(q^r;q^r)_\infty}{2}\sum_{m\in S}\oint_{|z|=1}\frac{\prod_{a=1}^5(-t_az)^{f_{n_a+m}}\,(-t_az^{-1})^{f_{n_a-m}}}{(-Az)^{f_{N+m}}\,(-Az^{-1})^{f_{N-m}}\,(-z^2)^{f_{2m}}\,(-z^{-2})^{f_{-2m}}}\\
\times\frac{\big(Aq^{\red{N+m}}z,\,Aq^{\red{N-m}}z^{-1},\,q^{\red{2m}}z^2,\,q^{\red{-2m}}z^{-2};q^r\big)_\infty}{\prod_{a=1}^5\big(t_aq^{\red{n_a+m}}z,\,t_aq^{\red{n_a-m}}z^{-1};q^r\big)_\infty}\,\frac{dz}{2\pi iz}\\
=\frac{\prod_{1\le a<b\le5}(-t_at_b)^{f_{n_a+n_b}}}{\prod_{a=1}^5(-A/t_a)^{f_{N-n_a}}}\;\frac{\prod_{a=1}^5\big(Aq^{\red{N-n_a}}/t_a;q^r\big)_\infty}{\prod_{1\le a<b\le5}\big(t_at_bq^{\red{n_a+n_b}};q^r\big)_\infty} ,
\end{multline}
where $|t_a|<1$. The powers $q^{E(m)}$ on the left-hand side and $q^{E_0}$ on the right-hand side cancel, since $E(m)=E_0$ for $m\in S$. As in (\ref{eq:ellbeta}), the labels $n_a$ and $m$ are either integers ($\nu=0$) or half-integers ($\nu=\frac12$).\footnote{For integer labels and $r\le8$ the assumption holds whenever $\sum_a\red{n_a}\le r$, but it fails for many labels with $\sum_a\red{n_a}>r$. Then the leading terms of the sectors with minimal $E(m)$ cancel, either separately or through a homogeneous identity. For example, for $r=3$ and $n=(0,1,1,1,1)$ the three sector integrals are nonzero, and the one with $m=0$ equals $-2$ times each of the other two. The limit then has to be taken at the next order.}

The exponents $E(m)$ are Casimir energies. Let
\[
\mathcal E_r(y)=\frac{Y(r-Y)(2Y-r+3)}{12r},\qquad Y=\red y,
\]
be the exponent of $pq$ in the Casimir normalization (\ref{eq:GCas}). Then $e_y-\mathcal E_r(y)=\frac{y^3}{6r}+\frac{(r+1)y^2}{4r}+\frac{(r+3)y}{12}$ is a cubic polynomial, and its contributions to $E(m)-E_0$ cancel by $\sum_an_a=N$. Hence
\begin{equation}\label{eq:ECas}
E(m)-E_0=\sum_{a=1}^5\big(\mathcal E_r(n_a+m)+\mathcal E_r(n_a-m)\big)-\mathcal E_r(N\pm m)-\mathcal E_r(\pm2m)-\sum_{1\le a<b\le5}\mathcal E_r(n_a+n_b)+\sum_{a=1}^5\mathcal E_r(N-n_a),
\end{equation}
where $\mathcal E_r(N\pm m)=\mathcal E_r(N+m)+\mathcal E_r(N-m)$, and similarly for $\pm2m$. Thus $S$ is the set of holonomy sectors of lowest Casimir energy, and it depends only on the residues of the labels. For $r=1$ there is only one sector, which is why (\ref{eq:NR}) contains no sum. The integrand is invariant under $(z,m)\to(z^{-1},-m)$, so $S=-S$, and the sectors $m$ and $-m$ give equal integrals. In general the monomial prefactor in (\ref{eq:lensNR}) differs from sector to sector and contains a power of $z$.

If $S=\{m_0\}$ consists of a single sector, then $2m_0\equiv0\pmod r$, the shifts are symmetric under $z\to z^{-1}$, and the monomial prefactors on the two sides of (\ref{eq:lensNR}) cancel. For integer labels and $r\le8$ we found that in all such cases (\ref{eq:lensNR}) is the Nassrallah-Rahman integral (\ref{eq:NR}) with base $q^r$ and parameters $t_aq^{\red{n_a+m_0}}$, i.e.\ a reparametrization of (\ref{eq:NR}), and that $S=\{0\}$ if and only if $\sum_a\red{n_a}\le r-1$. This agrees with (\ref{eq:Gp0}), in which the holonomy only shifts the fugacities. For $n_a=0$ it is the $\epsilon=0$ limit of the rarefied elliptic beta integral in \cite[Section~6]{Spiridonov:2016uae}.

If $S=\{m_0,-m_0\}$ is a mirror pair with $2m_0\not\equiv0\pmod r$, the two sectors give equal integrals and cancel the factor $\frac12$. Then (\ref{eq:lensNR}) is a single integral with asymmetric shifts. For $n=(-\frac12,-\frac12,-\frac12,\frac12,\frac12)$ one finds $S=\{\pm\frac12\}$ for every $r\ge2$, and (\ref{eq:lensNR}) is the $\epsilon=1$ identity of \cite[Theorem~4]{Spiridonov:2016uae}, with the shifts $q^{r-1}$ and $q$. For other labels the integrand can contain an additional power of $z$, which does not occur there.

If $S$ contains sectors which are not related by $m\to-m$, several different integrals contribute. The simplest example is $r=3$, $n=(0,0,0,1,2)$, where $S=\Z_3$. After division by the monomials of the right-hand side, (\ref{eq:lensNR}) becomes
\begin{multline}\label{eq:lensNRex}
\frac{(q^3;q^3)_\infty}{2}\oint_{|z|=1}\frac{(Az^{\pm1},z^{\pm2};q^3)_\infty}{\prod_{a=1}^3(t_az^{\pm1};q^3)_\infty\,(qt_4z^{\pm1},q^2t_5z^{\pm1};q^3)_\infty}\,\frac{dz}{2\pi iz}\\
+t_5\,(q^3;q^3)_\infty\oint_{|z|=1}\frac{z\,(qAz,q^2Az^{-1},q^2z^2,qz^{-2};q^3)_\infty}{\prod_{a=1}^3(qt_az,q^2t_az^{-1};q^3)_\infty\,(q^2t_4z,t_4z^{-1},t_5z,qt_5z^{-1};q^3)_\infty}\,\frac{dz}{2\pi iz}\\
=\frac{(A/t_1,A/t_2,A/t_3,q^2A/t_4,qA/t_5;q^3)_\infty}{(t_1t_2,t_1t_3,t_2t_3,t_4t_5;q^3)_\infty\prod_{a=1}^3(qt_at_4,q^2t_at_5;q^3)_\infty} .
\end{multline}
The second term collects the sectors $m=1,2$. The first term has the form of the left-hand side of (\ref{eq:NR}) with base $q^3$ and parameters $s=(t_1,t_2,t_3,qt_4,q^2t_5)$. However, its numerator parameter is $A=q^{-3}\prod_as_a$ instead of $\prod_as_a$, i.e.\ it lies one step below the balancing condition of (\ref{eq:NR}).

These identities are related to those of Spiridonov as follows. For the lens elliptic gamma function the limit $p\to0$ gives the product (\ref{eq:Gp0}) with $y$ replaced by $-y$. Hence the blocks of $L(r,1)$ and $L(r,-1)$ coincide in this limit up to $y\to-y$. Spiridonov took the limit of the rarefied elliptic beta integral only for the labels $n_{1,2,3}=0$, $n_{4,5,6}=-\epsilon$, which give the one-sector and mirror-pair cases above, and did not consider other labels. For $r\le5$ and all labels we checked that his integral selects the same sectors as (\ref{eq:ellbeta}) under $n_a\to-n_a-\frac\epsilon2$, $m\to-m-\frac\epsilon2$. Hence (\ref{eq:lensNR}) extends the limit of \cite{Spiridonov:2016uae} to arbitrary discrete labels.

\paragraph{Half-indices.} Do\u{g}an and Gahramanov interpreted the limit $p\to0$ of four-dimensional superconformal indices as half-indices of three-dimensional $\mathcal N=2$ theories with boundary \cite{Dogan:2026alu}. A chiral multiplet with fugacity $p^\alpha c$ contributes $1/(c;q)_\infty$ for $\alpha=0$, which is a Neumann boundary condition, decouples for $0<\alpha<1$, and contributes $(q/c;q)_\infty$ for $\alpha=1$, which is a Dirichlet boundary condition. The vector multiplet has Neumann boundary conditions \cite{Dimofte:2017tpi}. In this language (\ref{eq:NR}) is the half-index identity of a boundary confining duality, in which five doublets have Neumann and the sixth has Dirichlet boundary conditions. The same assignment applies to (\ref{eq:lensNR}). By (\ref{eq:Gp0}) only the modes $n\equiv y\pmod r$ on $\C$ survive. This suggests that (\ref{eq:lensNR}) is an identity of half-indices on $\R_+\times\C/\Z_r$ with a sum over the holonomy sectors of lowest Casimir energy, in which the R-symmetry twist fixes the label $-2-N$ of the Dirichlet multiplet.

\paragraph{Residue limits.} In the limits of \cite{vandeBult:2009br,vandeBult:2013more} some parameters grow as $p\to0$. We write
\[
t_a=u_a\,p^{\alpha_a},\qquad \sum_{a=1}^6\alpha_a=1,\qquad \prod_{a=1}^6u_a=q,
\]
with some $\alpha_a<0$. The poles $z=t_iq^K$, $K=\red{n_i-m}+rJ$, $J\ge0$, of $\mathcal G_r(t_i/z,n_i-m)$ then leave the unit disc. We deform the contour back to the unit circle and pick up their residues, together with the reciprocal poles. On $L(r,-1)$ the theta functions produced by (\ref{eq:Gshift}) have no limit for continuous $p$, so we take $p\to0$ along the sequence $p=x_0q^{rsV}$, $V\to\infty$, with fixed $x_0$ and a step $s$ such that $s\alpha_a\in\Z$. Along this sequence each block behaves as $q^{r\mathcal AV^2}\mathfrak b^V$ times a finite limit, by the quasi-periodicity of the theta functions. The residues near $J=\mu V$, $\mu=0,1,\ldots$, form families labeled by $(i,\mu,m)$. Only the families with $\mathcal A=0$ and $\mathfrak b=1$ survive, and the remaining integral over the unit circle vanishes. Formally, the result has the form
\begin{equation}\label{eq:reslim}
\sum_{(i,\mu,m)\in S'}R_{i,\mu,m}\sum_{j}t_{i,\mu,m}(j)=1 ,
\end{equation}
where the inner sum runs over $j\ge0$ for $\mu=0$ and over $j\in\Z$ for $\mu\ge1$, and $S'$ is the set of surviving families. Thus the limit is a finite sum over holonomy sectors of unilateral or bilateral basic hypergeometric series in base $q^r$. The prefactors $R_{i,\mu,m}$ are products of limits of the blocks at the residue points. The terms $t_{i,\mu,m}(j)$ are explicit $q^r$-hypergeometric terms, whose parameters are shifted by the powers $q^{\red{n_a\pm m}}$. Table~\ref{tab:bult} lists the cases we considered. Case A is worked out below. For the other cases we give only the type of series.

\begin{table}[t]
\centering\small
\renewcommand{\arraystretch}{1.2}
\begin{tabular}{@{}lllll@{}}
\toprule
& $(\alpha_a)$ & series for $r\ge2$ & $r=1$ \cite{Gasper:2004} & source\\
\midrule
A & $(-\frac12,0,0,\frac12,\frac12,\frac12)$ & one ${}_6W_5$-type series per sector & ${}_6W_5$ sum (II.20) & \cite{vandeBult:2009br,vandeBult:2013more}\\
B & $(-\frac12,\frac14,\frac14,\frac14,\frac14,\frac12)$ & one $W^{(2)}$-type series & limit of (II.20) & \cite{vandeBult:2009br}\\
C & $(-\frac12,-\frac12,\frac12,\frac12,\frac12,\frac12)$ & two ${}_8W_7$-type series & two ${}_8W_7$ (II.25) & \cite{vandeBult:2009br,vandeBult:2013more}\\
D & $(-\frac14,-\frac14,\frac14,\frac14,\frac12,\frac12)$ & two ${}_2\phi_1$-type series & $q$-Chu-Vandermonde (II.23) & \cite{vandeBult:2009br}\\
E & $(-\frac14,-\frac14,\frac14,\frac14,\frac14,\frac34)$ & two ${}_3\phi_2$-type series & two ${}_3\phi_2$ (II.24) & \cite{vandeBult:2009br,vandeBult:2013more}\\
F & $(-\frac14,0,0,\frac14,\frac12,\frac12)$ & $q$-binomial sums & $q$-binomial theorem (II.3) & \cite{vandeBult:2009br}\\
G & $(-1,0,\frac12,\frac12,\frac12,\frac12)$ & one ${}_6\psi_6$-type bilateral series & Bailey's ${}_6\psi_6$ (II.33) & \cite{vandeBult:2013more}\\
\bottomrule
\end{tabular}
\caption{Formal residue limits of the elliptic beta integral (\ref{eq:ellbeta}) on $L(r,-1)\times S^1$. Only case A is written out in the text. For $r\ge2$ the limit (\ref{eq:reslim}) is a sum of the listed series over the surviving holonomy sectors. The last column but one refers to appendix II of \cite{Gasper:2004}.}
\label{tab:bult}
\end{table}

As an example, consider case A. The residues are taken at $z=t_1q^K$ with $\mu=0$. We introduce the parameters
\begin{equation}\label{eq:caseApar}
v=u_1q^{\red{n_1-m}},\qquad b_k=u_kvq^{\red{n_k+m}},\qquad c_k=\frac{v\,q^{\,r-\red{n_k-m+1}}}{u_k},\qquad a=u_1vq^{\red{n_1+m-1}} .
\end{equation}
Then the terms of the series are
\begin{equation}\label{eq:caseAterm}
t_{1,0,m}(j)=\omega_m(j)\,\frac{(a,b_4,b_5,b_6;q^r)_j}{(q^r,c_4,c_5,c_6;q^r)_j}\,z_m^j,
\end{equation}
with the argument
\begin{equation}\label{eq:caseAz}
\begin{aligned}
z_m&=u_2u_3\,q^{\red{n_1+m}+\red{n_2+m}+\red{n_3+m}-\red{n_1-m}-2\red{2m}+r\Phi(m)},\\
\Phi(m)&=\sum_{a=1}^6\big(f_{n_a+m}-f_{n_a-m}\big)-2\big(f_{2m}-f_{-2m}\big),
\end{aligned}
\end{equation}
where $\Phi(m)$ is the total power of $z$ in the monomials (\ref{eq:gq}) of the six chiral multiplets and of the vector multiplet, and the weight
\begin{equation}\label{eq:caseAw}
\omega_m(j)=\begin{cases}\dfrac{1-v^2q^{2rj}}{1-v^2}, & 2m\equiv1\pmod r,\\[3mm] 1, & \text{otherwise}.\end{cases}
\end{equation}
In the sector $2m\equiv1\pmod r$ one has
\begin{equation}\label{eq:caseAvwp}
a=v^2,\qquad c_k=\frac{v^2q^r}{b_k},
\end{equation}
and the series is the very-well-poised ${}_6W_5(v^2;b_4,b_5,b_6;q^r,z_m)$. In the other sectors the well-poised structure is broken by the holonomy. Case G is similar. There the residues come from the family $\mu=1$, the sum runs over $j\in\Z$, and in the sector $2m\equiv1\pmod r$ the series is a very-well-poised ${}_6\psi_6$.\footnote{The interchange of the limit with the residue sums requires dominated convergence bounds as in \cite{vandeBult:2009br,vandeBult:2013more}. We have not proved these bounds for $r\ge2$. Thus (\ref{eq:reslim}) is a formal limit. The set $S'$ depends on the labels. Two further limits of van de Bult, whose $r=1$ versions contain a ${}_8\psi_8$ and a ${}_3\psi_3$ series, are not covered. In the second one, for $r\ge2$ a bilateral family with $t(j)=z^j$, where $z$ is a power of $q$, can survive. Its sum diverges, so the limit does not exist in the form (\ref{eq:reslim}).}

\section{Mirror lens master solution of the star-triangle relation}\label{sec:master}

In the gauge/YBE correspondence \cite{Spiridonov:2010em,Yamazaki:2012cp,Terashima:2012cx,Yamazaki:2013nra,Gahramanov:2015cva,Gahramanov:2022qge,Mullahasanoglu:2023nes,Catak:2024ygo,Mullahasanoglu:2025ont}, see \cite{Yamazaki:2018xbx} for a review and \cite{Yamazaki:2015voa} for the two-dimensional case, an integral identity for a pair of dual theories with $SU(2)$ gauge group becomes a star-triangle relation. The gauge variable becomes the spin of the central vertex of the star, which is integrated over. The flavor fugacities give the external spins and the spectral parameters. For the elliptic beta integral one obtains the master solution of Bazhanov and Sergeev \cite{Bazhanov:2010kz}. The rarefied integral gives the lens master solution \cite{Kels:2015bda}. At roots of unity it contains the $\Z_{rN}$ models of Bazhanov-Sergeev type, and as special cases the Kashiwara-Miwa, Fateev-Zamolodchikov and chiral Potts models \cite{Bazhanov:2011mz,Kels:2017vbc}. In this section we apply the same steps to (\ref{eq:ellbeta}). We call the result the mirror lens master solution, since at roots of unity the comparison of edge weights relates it to the mirror images of the known $\Z_{rN}$ models.

\subsection{Boltzmann weights and R-twist charges}

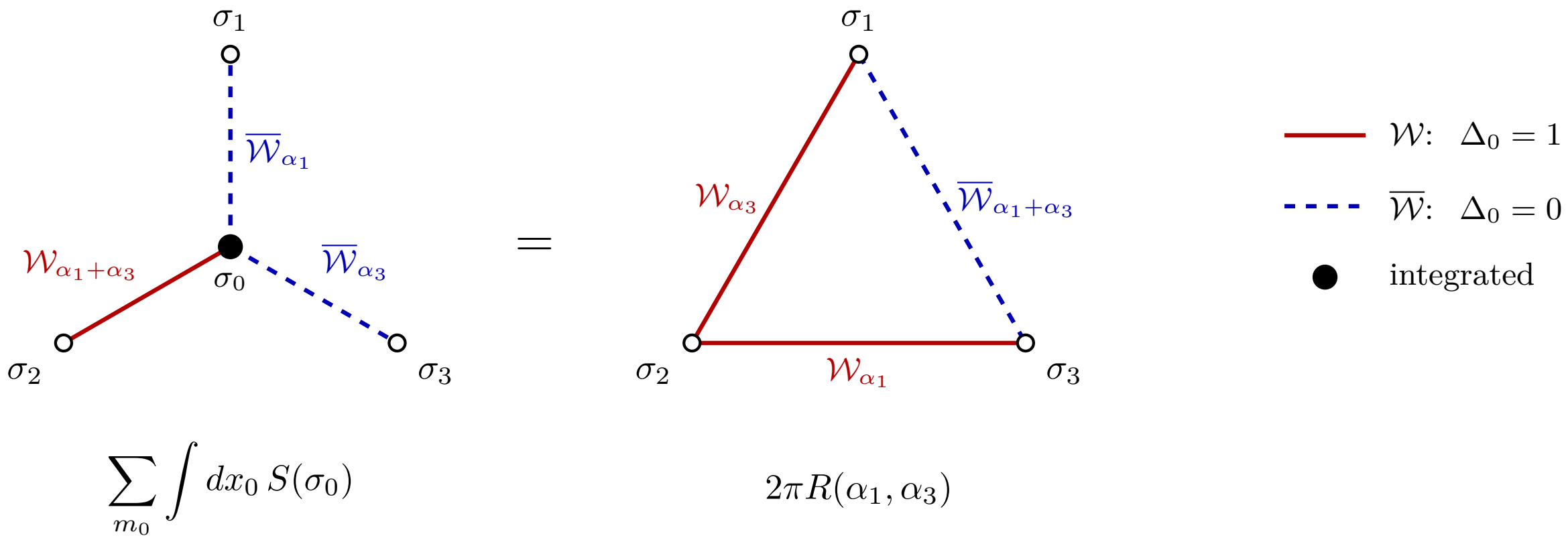
\begin{figure}[t]
\centering
\begin{tikzpicture}[font=\small,
  ext/.style={circle,draw,thick,fill=white,inner sep=1.6pt},
  int/.style={circle,draw,thick,fill=black,inner sep=2.2pt},
  WW/.style={very thick,red!70!black},
  WB/.style={very thick,blue!70!black,dashed}]
\coordinate (s1) at (90:1.9); \coordinate (s2) at (210:1.9); \coordinate (s3) at (330:1.9); \coordinate (s0) at (0,0);
\draw[WB] (s0) -- node[right,font=\footnotesize]{$\overline{\mathcal W}_{\alpha_1}$} (s1);
\draw[WW] (s0) -- node[above left,font=\footnotesize,xshift=2pt]{$\mathcal W_{\alpha_1+\alpha_3}$} (s2);
\draw[WB] (s0) -- node[above right,font=\footnotesize,xshift=-2pt]{$\overline{\mathcal W}_{\alpha_3}$} (s3);
\node[ext,label=above:{$\sigma_1$}] at (s1) {}; \node[ext,label=below left:{$\sigma_2$}] at (s2) {}; \node[ext,label=below right:{$\sigma_3$}] at (s3) {};
\node[int,label={[font=\footnotesize]below:{$\sigma_0$}}] at (s0) {};
\node at (0,-2.4) {$\displaystyle\sum_{m_0}\int dx_0\,S(\sigma_0)$};
\node at (3.0,0) {\Large$=$};
\begin{scope}[xshift=6.2cm]
\coordinate (t1) at (90:1.9); \coordinate (t2) at (210:1.9); \coordinate (t3) at (330:1.9);
\draw[WW] (t2) -- node[below,font=\footnotesize]{$\mathcal W_{\alpha_1}$} (t3);
\draw[WB] (t1) -- node[right,font=\footnotesize]{$\overline{\mathcal W}_{\alpha_1+\alpha_3}$} (t3);
\draw[WW] (t1) -- node[left,font=\footnotesize]{$\mathcal W_{\alpha_3}$} (t2);
\node[ext,label=above:{$\sigma_1$}] at (t1) {}; \node[ext,label=below left:{$\sigma_2$}] at (t2) {}; \node[ext,label=below right:{$\sigma_3$}] at (t3) {};
\node at (0,-2.4) {$2\pi R(\alpha_1,\alpha_3)$};
\end{scope}
\begin{scope}[xshift=10.4cm,yshift=0.6cm,font=\footnotesize]
\draw[WW] (0,0.5) -- (0.8,0.5); \node[anchor=west] at (0.9,0.5) {$\mathcal W$: \ $\Delta_0=1$};
\draw[WB] (0,-0.2) -- (0.8,-0.2); \node[anchor=west] at (0.9,-0.2) {$\overline{\mathcal W}$: \ $\Delta_0=0$};
\node[int] at (0.4,-0.9) {}; \node[anchor=west] at (0.9,-0.9) {integrated};
\end{scope}
\end{tikzpicture}
\caption{The star-triangle relation (\ref{eq:STRmaster}). Solid edges carry the R-twist charge $\Delta_0=1$ and dashed edges carry $\Delta_0=0$. The labels at the star add up to $-2$, and the edges of the triangle inherit the charges $1+0$, $0+0$ and $0+1$ from the two adjacent edges of the star.}
\label{fig:str}
\end{figure}

The spins are $\sigma=(x,m)$ with $x\in[0,\pi]$ and $m\in\Z_r$. We define the Boltzmann weights
\begin{equation}\label{eq:Wmaster}
\begin{aligned}
\mathcal W(\alpha\,|\,\sigma_i,\sigma_j)&=\prod_{\epsilon_1,\epsilon_2=\pm1}\mathcal G_r\big(e^{-2i(\epsilon_1x_i+\epsilon_2x_j)+2\alpha}(pq)^{\frac12},\ \epsilon_1m_i+\epsilon_2m_j-1\big),\\
\overline{\mathcal W}(\alpha\,|\,\sigma_i,\sigma_j)&=\prod_{\epsilon_1,\epsilon_2=\pm1}\mathcal G_r\big(e^{-2i(\epsilon_1x_i+\epsilon_2x_j)-2\alpha},\ \epsilon_1m_i+\epsilon_2m_j\big),
\end{aligned}
\end{equation}
and
\[
S(\sigma)=\frac{(p^r;p^r)_\infty(q^r;q^r)_\infty}{\mathcal G_r(e^{-4ix},2m)\,\mathcal G_r(e^{4ix},-2m)},\qquad
R(\alpha_1,\alpha_3)=\frac{\mathcal G_r(e^{-4\alpha_1},0)\,\mathcal G_r(e^{-4\alpha_3},0)}{\mathcal G_r(e^{-4(\alpha_1+\alpha_3)},0)} .
\]
We choose in (\ref{eq:ellbeta}) $\nu=0$, $z=e^{-2ix_0}$, $m=m_0$, and the six parameters
\[
(t,n)=\big(e^{\mp2ix_1-2\alpha_1},\,\pm m_1\big),\qquad \big(e^{\mp2ix_2+2(\alpha_1+\alpha_3)}(pq)^{\frac12},\,\pm m_2-1\big),\qquad \big(e^{\mp2ix_3-2\alpha_3},\,\pm m_3\big).
\]
Then $\prod t=pq$ and $\sum n=-2$, and $|t|<1$ for $\alpha_1,\alpha_3>0$ and $e^{2(\alpha_1+\alpha_3)}|pq|^{\frac12}<1$. The products $t_{1\pm}z=e^{-2i(x_0\pm x_1)-2\alpha_1}$ carry the labels $m_0\pm m_1$, as in $\overline{\mathcal W}(\alpha_1|\sigma_0,\sigma_1)$, and similarly for the other edges. Since $\oint_{|z|=1}dz/z=2i\int_0^\pi dx_0$, one obtains
\begin{multline}\label{eq:STRmaster}
\sum_{m_0=0}^{r-1}\int_0^\pi dx_0\,S(\sigma_0)\,\overline{\mathcal W}(\alpha_1|\sigma_0,\sigma_1)\,\mathcal W(\alpha_1+\alpha_3|\sigma_0,\sigma_2)\,\overline{\mathcal W}(\alpha_3|\sigma_0,\sigma_3)\\
=2\pi R(\alpha_1,\alpha_3)\,\mathcal W(\alpha_1|\sigma_2,\sigma_3)\,\overline{\mathcal W}(\alpha_1+\alpha_3|\sigma_1,\sigma_3)\,\mathcal W(\alpha_3|\sigma_1,\sigma_2).
\end{multline}
Of the fifteen mesons, the three formed within one edge give $R$, and the twelve others give the weights on the right-hand side. The relation is shown in Figure~\ref{fig:str}. It holds for any integer representatives $m_i$. Under $m_i\to m_i+r$ the weights (\ref{eq:Wmaster}) change by factors which do not depend on the other spin, and in the Casimir normalization below they are periodic in $m_i$.

The relation (\ref{eq:STRmaster}) differs from the $L(r,1)$ master solution \cite{Kels:2015bda,Kels:2017vbc} in one structural point. In the standard case all six chiral multiplets carry the same R-symmetry twist, and the two weights are related by crossing, $\overline{\mathcal W}(\alpha)=\mathcal W(\eta-\alpha)$ with the crossing parameter $\eta$. On $L(r,-1)$ the twist requires integer R-charges $\Delta_0$ with $\sum\Delta_0=2$. Equal integer charges would give $6\Delta_0=2$, which is impossible.\footnote{Read only modulo $r$, the condition $6\Delta_0\equiv2$ is solvable for $3\nmid r$. We found no star-triangle relation with equal charges in the normalizations of Section~\ref{sec:ellblock}.} We use the assignment $\Delta_0=1$ for the $\mathcal W$-edges and $\Delta_0=0$ for the $\overline{\mathcal W}$-edges. Then the labels at the star add up to $(m_1-m_1)+(m_2-1-m_2-1)+(m_3-m_3)=-2$, and the mesons inherit the charges $1+0$, $0+0$ and $0+1$ of the triangle, see Figure~\ref{fig:str}. Thus crossing shifts the R-twist charge. The weight $\mathcal W$ still satisfies the inversion relation $\mathcal W(\alpha)\mathcal W(-\alpha)=\mathrm{const}$.

For $r=1$ the labels drop out and (\ref{eq:STRmaster}) is the master solution of \cite{Bazhanov:2010kz}. For $r=2$ the blocks coincide with those of \cite{Kels:2015bda}, since $a+c\equiv a-c\pmod2$, but the labels of the $\mathcal W$-edges are shifted by the R-twist. For $r\ge3$ the solution is, to our knowledge, new.

At roots of unity it is convenient to use the Casimir normalization (\ref{eq:GCas}). Let $\mathcal W$, $\overline{\mathcal W}$, $S$ and $R$ be defined by (\ref{eq:Wmaster}) with $\mathcal G_r$ replaced by $\widehat\Gamma_r$. The two normalizations differ by monomials, and the product of these monomials over the star divided by that over the triangle is a finite expression in the residues of $m_0,\ldots,m_3$. It does not depend on the spins and spectral parameters. For $r\le9$, exact rational arithmetic gives $(pq)^{-(r-1)(r-2)/3r}$. We expect this for all $r$.\footnote{Both the zero-point factors and the signs are needed. Without the zero-point factors the ratio of the two sides depends on the continuous spins, and without the signs $\epsilon_r$ single configurations fail.} Hence, for $r\le9$, in the Casimir normalization the constant $2\pi$ of (\ref{eq:STRmaster}) is replaced by
\begin{equation}\label{eq:STRCas}
2\pi\,(pq)^{-\frac{(r-1)(r-2)}{3r}} .
\end{equation}

\subsection{Faddeev-Volkov type and twisted-index solutions}

The limits of Section~\ref{sec:limits} give a hyperbolic solution and suggest a twisted-index solution. In the hyperbolic limit (\ref{eq:ehlim}) the weights become products of the signed blocks (\ref{eq:ghat}), and (\ref{eq:hypbeta}) becomes a star-triangle relation for spins $(x,m)\in\R\times\Z_r$. This is a Faddeev-Volkov type model \cite{Bazhanov:2007mh} with additional $\Z_r$ spins \cite{Dede:2022ofo}. It is the $L(r,-1)$ counterpart of the solutions of \cite{Gahramanov:2016ilb,Sarkissian:2018ppc,Bozkurt:2020gyy,Mullahasanoglu:2021xyf}. As in the elliptic case, the $\mathcal W$-edges carry the label shift $-1$, and the constant is fixed by the sign $(-1)^{2\nu+1}$ of (\ref{eq:hypbeta}) with $\nu=0$.

Assuming (\ref{eq:twbeta}), the same substitution gives a star-triangle relation of the form (\ref{eq:STRmaster}). Here every block is replaced by the right-hand side of (\ref{eq:Ginf}), the factor $(p^r;p^r)_\infty(q^r;q^r)_\infty$ in $S$ is replaced by one, and the sum runs over $m_0\in\Z$. The constant is again $2\pi$. The spins are now $(x,m)\in[0,\pi]\times\Z$, and the Boltzmann weights are finite products, hence rational functions of $e^{2ix}$. This model is the twisted counterpart of the solution of \cite{Gahramanov:2015cva}, which is built from the superconformal index on $S^2\times S^1$. Shrinking the remaining circle then suggests a rational star-triangle relation whose weights are Pochhammer symbols. In the standard family the corresponding solutions are built from ratios of gamma functions \cite{Eren:2019ibl}, and such limits of hyperbolic identities were studied systematically in \cite{Mullahasanoglu:2024stv}.

\subsection{Quasi-classical expansion}\label{sec:qc}

In the quasi-classical (low-temperature) limit the master solution of Bazhanov and Sergeev reproduces the classical integrable equation Q4 of the Adler-Bobenko-Suris list \cite{Bazhanov:2010kz,Bazhanov:2016ajm,Adler:2003abs}. We carry out the same expansion for (\ref{eq:STRmaster}), taking $p\to1$ with $q$ fixed and $p=e^{-2\hbar}$. For every $c$ the product (\ref{eq:Gell}) contains exactly one factor with $a+c\equiv y$, namely $a=\red{y-c}$. The sum over the powers of $p^r=e^{-2r\hbar}$ in each factor is evaluated by the Euler-Maclaurin formula, and the leading terms of the $r$ factors combine into a single function:
\begin{equation}\label{eq:qcG}
\log\mathcal G_r(x,y)=\frac{1}{2r\hbar}\,\Lambda(x;q)+B_r(x,y)+O(\hbar),\qquad \Lambda(x;q)=\sum_{k\ge0}\Big[\mathrm{Li}_2(xq^k)-\mathrm{Li}_2\Big(\frac{q^{k+1}}{x}\Big)\Big],
\end{equation}
where
\begin{equation}\label{eq:qcB}
e^{B_r(x,y)}=\mu_r(x,y)\,\theta(x;q)^{-\frac12}\prod_{c=0}^{r-1}\theta\big(xq^c;q^r\big)^{\frac{\red{y-c}}{r}} .
\end{equation}
Here $\mu_r(x,y)$ is the monomial $\mathcal G_r(x,y)/G_r(x,\red y)$ at $p=1$, see (\ref{eq:Gext}) and (\ref{eq:Gcal}), the fractional powers are defined by the principal branch of each factor $1-xq^{c+rk}$ and $1-q^{r(k+1)-c}/x$ of the theta functions, and $x\partial_x\Lambda(x;q)=-\log\theta(x;q)$.

The leading term of (\ref{eq:qcG}) does not depend on the label, and it is $1/r$ times the leading term for $r=1$. Hence at leading order all weights (\ref{eq:Wmaster}) reduce to the weights of the master solution of \cite{Bazhanov:2010kz} with $\hbar$ replaced by $r\hbar$. The factor $(pq)^{\frac12}$ of the $\mathcal W$-edges becomes $q^{\frac12}$, and the two R-twist charges become the usual crossing pair $\alpha\leftrightarrow\eta_0-\alpha$. The classical star-triangle relation is therefore that of \cite{Bazhanov:2016ajm}, and the stationary point $x_0^{\rm cl}$ of the action satisfies the three-leg form of Q4. At this order neither the lens space, nor its orientation, nor the R-symmetry twist is visible. The standard lens master solution \cite{Kels:2015bda} has the same leading term, since there is again one $a$ for every $c$. This agrees with the hyperbolic case \cite{Cetin:2026ctu}, where the leading term of the quasi-classical expansion of the five-term relation is the Rogers dilogarithm divided by $r$.

\begin{figure}[t]
\centering
\begin{tikzpicture}[font=\footnotesize,
  cs/.style={circle,draw,thick,fill=white,inner sep=1.3pt},
  cc/.style={circle,draw,thick,fill=blue!60!black,inner sep=1.8pt},
  ds/.style={rectangle,draw,thick,fill=white,inner sep=2pt},
  dc/.style={rectangle,draw,thick,fill=red!60!black,inner sep=2.3pt},
  ar/.style={-{Stealth[length=5pt]},thick}]
\node[draw,rounded corners=3pt,thick,fill=white,align=flush center,inner sep=4pt] (M) at (0,2.3) {mirror lens master solution (\ref{eq:STRmaster}), \ spins $\sigma=(x,m)\in[0,\pi]\times\Z_r$\\ $p=e^{-2\hbar}\to1$, \ $\log\mathcal G_r=\frac{1}{2r\hbar}\Lambda+B_r+O(\hbar)$};
\begin{scope}[xshift=-3.6cm,yshift=-0.6cm]
 \draw[rounded corners=4pt,fill=white,draw=blue!40] (-2.3,-1.75) rectangle (2.3,1.55);
 \node[blue!50!black] at (0,1.25) {order $\hbar^{-1}$: \ labels drop out};
 \coordinate (a) at (90:1.0); \coordinate (b) at (210:1.0); \coordinate (c) at (330:1.0);
 \draw[thick,blue!60!black] (0,-0.1) -- ($(a)+(0,-0.1)$) (0,-0.1) -- ($(b)+(0,-0.1)$) (0,-0.1) -- ($(c)+(0,-0.1)$);
 \node[cs,label={[font=\scriptsize]right:$x_1$}] at ($(a)+(0,-0.1)$) {}; \node[cs,label={[font=\scriptsize]left:$x_2$}] at ($(b)+(0,-0.1)$) {}; \node[cs,label={[font=\scriptsize]right:$x_3$}] at ($(c)+(0,-0.1)$) {};
 \node[cc,label={[font=\scriptsize]below=1pt:$x_0^{\rm cl}$}] at (0,-0.1) {};
 \node[align=flush center] at (0,-1.35) {Q4 with $\hbar\to r\hbar$, \ $\partial_{x_0}A=0$};
\end{scope}
\begin{scope}[xshift=3.6cm,yshift=-0.6cm]
 \draw[rounded corners=4pt,fill=white,draw=red!40] (-2.3,-1.75) rectangle (2.3,1.55);
 \node[red!50!black] at (0,1.25) {order $\hbar^{0}$: \ $\Z_r$ spins};
 \coordinate (a) at (90:1.0); \coordinate (b) at (210:1.0); \coordinate (c) at (330:1.0);
 \draw[thick,red!60!black] (0,-0.1) -- ($(a)+(0,-0.1)$) (0,-0.1) -- ($(b)+(0,-0.1)$) (0,-0.1) -- ($(c)+(0,-0.1)$);
 \node[ds,label={[font=\scriptsize]right:$m_1$}] at ($(a)+(0,-0.1)$) {}; \node[ds,label={[font=\scriptsize]left:$m_2$}] at ($(b)+(0,-0.1)$) {}; \node[ds,label={[font=\scriptsize]right:$m_3$}] at ($(c)+(0,-0.1)$) {};
 \node[dc,label={[font=\scriptsize]below=1pt:$\sum_{m_0}$}] at (0,-0.1) {};
 \node[align=flush center] at (0,-1.35) {weights $e^{B_r}$ at $x_0=x_0^{\rm cl}$, \ (\ref{eq:STRZr})};
\end{scope}
\draw[ar] (M.south) ++(-1.2,0) -- (-3.6,1.0);
\draw[ar] (M.south) ++(1.2,0) -- (3.6,1.0);
\draw[ar,dashed] (-1.25,-0.6) -- node[above]{background} node[below]{$x_0^{\rm cl}(x_1,x_2,x_3)$} (1.25,-0.6);
\end{tikzpicture}
\caption{The quasi-classical expansion of the mirror lens master solution. At leading order the labels drop out, and the stationary point $x_0^{\rm cl}$ of the classical action satisfies the three-leg form of Q4. At the next order the holonomies $m_i\in\Z_r$ form a spin model on this classical background. Its weights are theta functions with nome $q^r$, and the sum over the internal spin $m_0$ gives the star-triangle relation (\ref{eq:STRZr}).}
\label{fig:qc}
\end{figure}
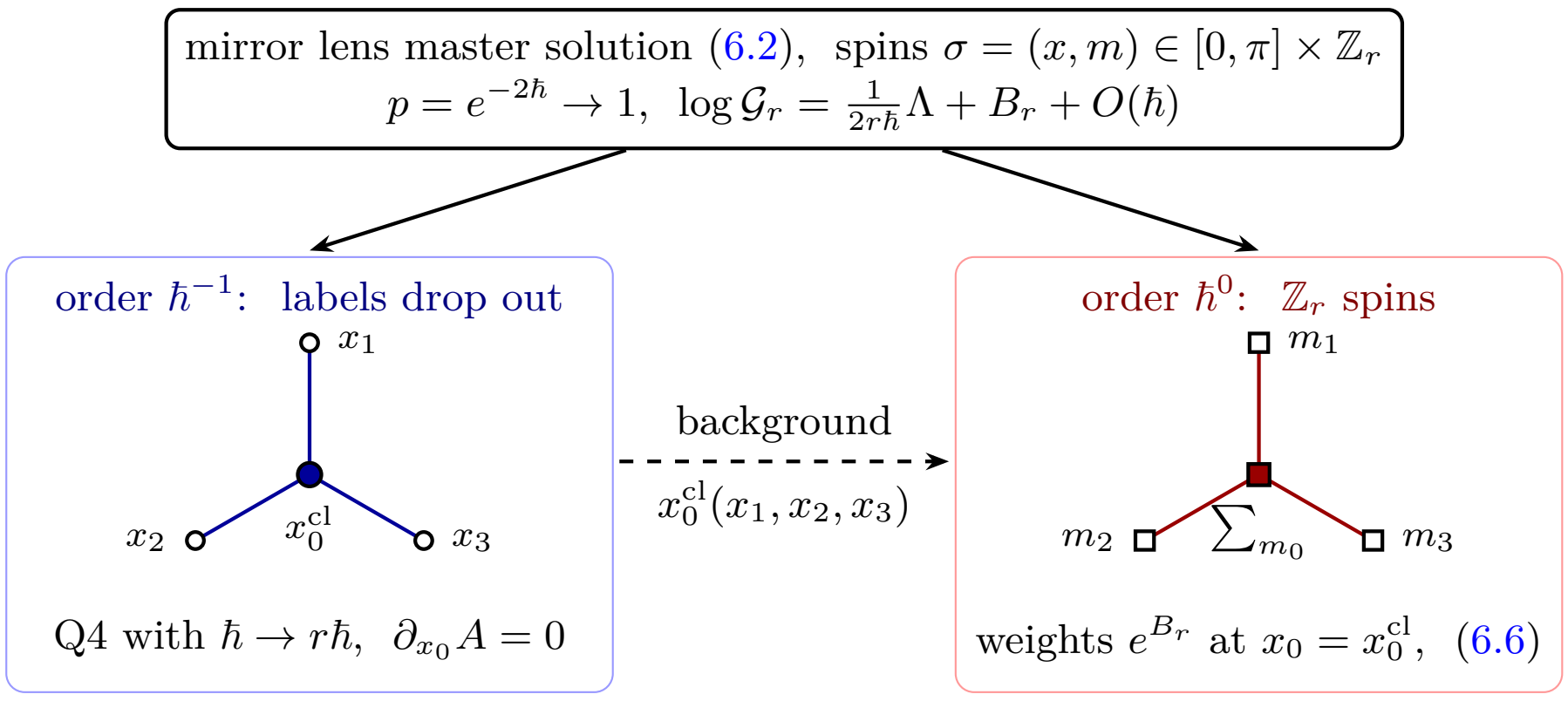

The labels first appear in $B_r$, at order $\hbar^0$. Since $x_0^{\rm cl}$ does not depend on them, the sum over $m_0$ survives the saddle point evaluation. Let $w(\alpha|\sigma_i,\sigma_j)$ and $\bar w(\alpha|\sigma_i,\sigma_j)$ be the products of $e^{B_r}$ over the four factors of $\mathcal W$ and $\overline{\mathcal W}$ in (\ref{eq:Wmaster}), and let $s(\sigma)$ be the corresponding factor of $S(\sigma)$. At order $\hbar^0$ the two sides of (\ref{eq:STRmaster}) give
\begin{multline}\label{eq:STRZr}
\sum_{m_0\in\Z_r}s(\sigma_0)\,\bar w(\alpha_1|\sigma_0,\sigma_1)\,w(\alpha_1+\alpha_3|\sigma_0,\sigma_2)\,\bar w(\alpha_3|\sigma_0,\sigma_3)\Big|_{x_0=x_0^{\rm cl}}\\
=\kappa_{\rm cl}\,w(\alpha_1|\sigma_2,\sigma_3)\,\bar w(\alpha_1+\alpha_3|\sigma_1,\sigma_3)\,w(\alpha_3|\sigma_1,\sigma_2),
\end{multline}
where $\kappa_{\rm cl}$ depends on the continuous spins and the spectral parameters, but not on $m_1,m_2,m_3$. As in \cite{Bazhanov:2016ajm}, it contains the Hessian of the classical action. This is a star-triangle relation for a model with $\Z_r$ spins, whose Boltzmann weights are theta functions with nome $q^r$ evaluated on a solution of the classical equations of motion, see Figure~\ref{fig:qc}. It is derived at the true stationary point, not at the other solutions of the exponentiated equation $\partial_{x_0}A=0\ (\mathrm{mod}\ 2\pi i)$. The structure is the same as in the limit $p\to e^{i\pi/N}$ of the master solution, which gives a hybrid model coupling the classical Q4 system to an Ising-type model with $\Z_N$ spins on a classical background \cite{Bazhanov:2010kz,Bazhanov:2011mz}. On the lens space the hybrid model appears already in the limit $p\to1$, and the discrete spins are the holonomies of the gauge field. The $\Z_r$ models of $L(r,1)$ and $L(r,-1)$ differ already in the exponents of (\ref{eq:qcB}), $\red{y+c}$ instead of $\red{y-c}$.

\subsection{Roots of unity and \texorpdfstring{$\Z_{rN}$}{ZrN} models}\label{sec:roots}

Let us now consider the limit of \cite{Kels:2017vbc}, in which $q$ approaches a root of unity,
\begin{equation}\label{eq:qroot}
q=\varrho\,e^{-\varepsilon},\qquad \varrho=e^{\frac{2\pi i}{rN}},\qquad \varepsilon\to0^+,
\end{equation}
at fixed $p$, spins and spectral parameters. Here $N$ is a positive integer. We use the Casimir normalization (\ref{eq:GCas}) and the star-triangle relation with the constant (\ref{eq:STRCas}). The analysis proceeds in three steps. First we expand the blocks in $\varepsilon$. The leading term fixes a saddle point for the continuous spin, and the integer label of the saddle point combines with the lens spin into one $\Z_{rN}$ spin. The subleading term gives the Boltzmann weights of a $\Z_{rN}$ model, which we compare with the known models.

Every argument in (\ref{eq:Wmaster}) has the form $x=e^{-2iu}(pq)^{\delta/2}$ with $\delta=1$ for the $\mathcal W$-edges and $\delta=0$ for the $\overline{\mathcal W}$-edges and the vector multiplet. We start from the letter form (\ref{eq:Gell}), group the powers of $q$ as $K=K'+rNl$ with $0\le K'<rN$, and sum over $l$ by the Euler-Maclaurin formula
\[
\sum_{l\ge0}\log\big(1-Ye^{-\varepsilon(K'+rNl)}\big)=-\frac{\mathrm{Li}_2(Y)}{rN\varepsilon}+\Big(\frac12-\frac{K'}{rN}\Big)\log(1-Y)+O(\varepsilon).
\]
One finds
\begin{equation}\label{eq:blockasy}
\log\widehat\Gamma_r(x,y)=\frac{\mathcal A(u,y)}{\varepsilon}+\beta(u,y,\delta)+O(\varepsilon),
\end{equation}
where
\begin{equation}\label{eq:Aterm}
\mathcal A=\frac1{rN}\Big[\sum_{\substack{A\ge0,\ 0\le K<rN\\ A+K\equiv y}}\mathrm{Li}_2\big(Z^-_{AK}\big)-\sum_{\substack{A\ge1,\ 1\le K\le rN\\ A+K\equiv-y}}\mathrm{Li}_2\big(Z^+_{AK}\big)\Big],
\end{equation}
\begin{multline}\label{eq:beta}
\beta=\sum_{\substack{A\ge1,\ 1\le K\le rN\\ A+K\equiv-y}}\Big(\frac12-\frac{K-\delta/2}{rN}\Big)\log\big(1-Z^+_{AK}\big)\\-\sum_{\substack{A\ge0,\ 0\le K<rN\\ A+K\equiv y}}\Big(\frac12-\frac{K+\delta/2}{rN}\Big)\log\big(1-Z^-_{AK}\big)\\
+\mathcal E_r(Y)\log(p\varrho)+C(Y)\Big(-2iu+\frac\delta2\log(p\varrho)\Big)+\log\epsilon_r(y),
\end{multline}
with
\[
Z^-_{AK}=e^{-2iu}p^{A+\delta/2}\varrho^{K+\delta/2},\qquad Z^+_{AK}=e^{2iu}p^{A-\delta/2}\varrho^{K-\delta/2},\qquad C(Y)=\frac{Y(r-2-Y)}{2r},
\]
where $\mathcal E_r$ is the Casimir exponent defined before (\ref{eq:ECas}). The last line of (\ref{eq:beta}) comes from the normalization (\ref{eq:GCas}). Summing over $K$ in each residue class modulo $r$, the leading term takes the compact form
\begin{equation}\label{eq:Ahat}
\mathcal A=\frac1{rN^2}\Big[\sum_{A\ge0}\mathrm{Li}_2\big(\hat x^N\hat p^A\big)-\sum_{A\ge1}\mathrm{Li}_2\big(\hat x^{-N}\hat p^A\big)\Big],\qquad \hat x=x\varrho^{y},\qquad \hat p=p^Ne^{-\frac{2\pi i}{r}} .
\end{equation}
For the lens elliptic gamma function the same computation gives $\hat x=x\varrho^{-y}$ and $\hat p=p^Ne^{\frac{2\pi i}{r}}$. Thus at leading order the $L(r,-1)$ block at $\varrho$ coincides with the $L(r,1)$ block at $\varrho^{-1}$.

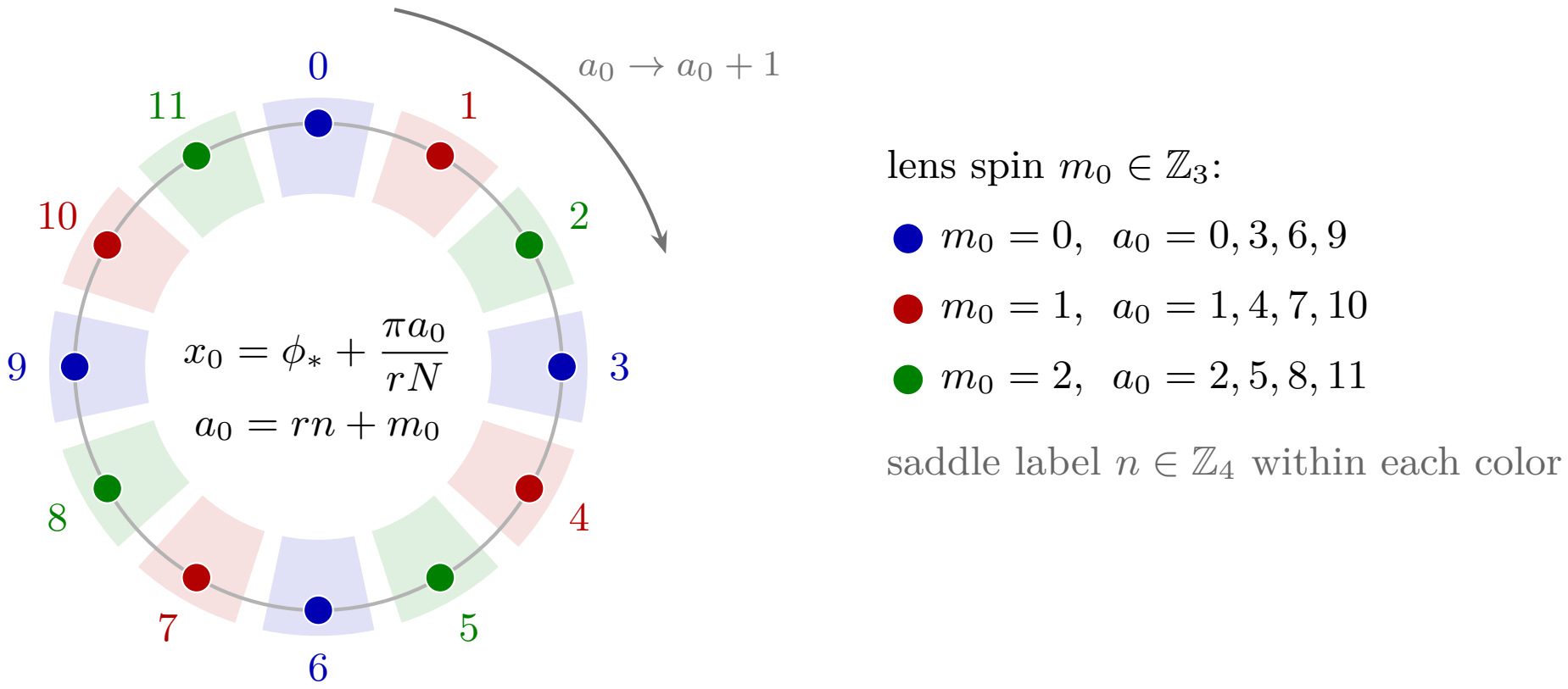
\begin{figure}[t]
\centering
\begin{tikzpicture}[font=\footnotesize]
\def\R{1.9}
\foreach \m/\col in {0/blue!70!black,1/red!70!black,2/green!50!black}{
  \foreach \n in {0,...,3}{\pgfmathsetmacro{\ang}{90-30*(3*\n+\m)}
    \fill[\col!12] (\ang+12:1.35) arc (\ang+12:\ang-12:1.35) -- (\ang-12:\R+0.2) arc (\ang-12:\ang+12:\R+0.2) -- cycle;}}
\draw[black!30,thick] (0,0) circle (\R);
\foreach \a in {0,...,11}{
  \pgfmathtruncatemacro{\m}{mod(\a,3)}
  \pgfmathsetmacro{\ang}{90-30*\a}
  \ifnum\m=0 \def\col{blue!70!black}\fi
  \ifnum\m=1 \def\col{red!70!black}\fi
  \ifnum\m=2 \def\col{green!50!black}\fi
  \node[circle,fill=\col,draw=white,inner sep=0pt,minimum size=6.5pt] at (\ang:\R) {};
  \node[\col] at (\ang:\R+0.45) {$\a$};}
\draw[-{Stealth[length=5pt]},thick,black!55] (78:\R+0.95) arc (78:18:\R+0.95) node[pos=0.5,above right=-1pt,font=\scriptsize]{$a_0\to a_0+1$};
\node[align=flush center] at (0,-0.1) {$x_0=\phi_*+\dfrac{\pi a_0}{rN}$\\[4pt] $a_0=rn+m_0$};
\begin{scope}[xshift=4.6cm,yshift=0.6cm]
\node[anchor=west] at (-0.3,0.95) {lens spin $m_0\in\Z_3$:};
\node[circle,fill=blue!70!black,inner sep=0pt,minimum size=6.5pt,label={[font=\footnotesize]right:{$m_0=0$, \ $a_0=0,3,6,9$}}] at (0,0.4) {};
\node[circle,fill=red!70!black,inner sep=0pt,minimum size=6.5pt,label={[font=\footnotesize]right:{$m_0=1$, \ $a_0=1,4,7,10$}}] at (0,-0.15) {};
\node[circle,fill=green!50!black,inner sep=0pt,minimum size=6.5pt,label={[font=\footnotesize]right:{$m_0=2$, \ $a_0=2,5,8,11$}}] at (0,-0.7) {};
\node[anchor=west,black!60] at (-0.3,-1.35) {saddle label $n\in\Z_4$ within each color};
\end{scope}
\end{tikzpicture}
\caption{The $\Z_{rN}$ spin at a root of unity for $r=3$ and $N=4$. The leading term (\ref{eq:Ahat}) is periodic under $x_0\to x_0+\pi/N$, so each lens spin $m_0$ gives $N$ saddle points. Together they fill the $rN$ points $a_0=rn+m_0$. For $L(r,1)$ the colors are arranged in the opposite order, $a_0=rn-m_0$.}
\label{fig:saddles}
\end{figure}

By (\ref{eq:Ahat}) the leading term depends on a spin $(x_i,m_i)$ only through the combination $x_i-\pi m_i/rN$, and it is periodic under $x_i\to x_i+\pi/N$. In the star the integral over $x_0$ at fixed $m_0$ is dominated by $N$ saddle points
\[
x_0-\frac{\pi m_0}{rN}=\phi_*+\frac{\pi n}{N},\qquad n\in\Z_N,
\]
where $\phi_*$ solves $\partial_{x_0}\mathcal A_\star=0$ for the sum $\mathcal A_\star$ of the leading terms of the star. Since $\partial_u\mathrm{Li}_2(e^{\mp2iu}c)=\pm2i\log(1-e^{\mp2iu}c)$, this is a product equation of the form $\prod(\ldots)=1$. It is the three-leg form of the classical discrete integrable equation Q4, as in the standard case \cite{Bazhanov:2010kz,Kels:2017vbc}. In the trigonometric limit $p\to0$ it degenerates to Q3$_{(\delta=0)}$ \cite{Adler:2003abs}. The saddle point combines the two discrete labels,
\begin{equation}\label{eq:ZrN}
x_0=\phi_*+\frac{\pi a_0}{rN},\qquad a_0=rn+m_0\in\Z_{rN},\qquad m_0=a_0\bmod r ,
\end{equation}
and the same holds for the external spins, $x_i=\phi_i+\pi a_i/rN$. Thus the continuous spin is frozen at the saddle point, and the lens spin and the label of the saddle point combine into one $\Z_{rN}$ spin, see Figure~\ref{fig:saddles}. Note that $a=rn+m$, while for $L(r,1)$ one has $a=rn-m$.

Exponentiating the terms of order one, we obtain the $\Z_{rN}$ Boltzmann weights
\begin{equation}\label{eq:Wdisc}
\begin{aligned}
\mathcal W^{(0)}(\alpha|a_i,a_j)&=\prod_{\epsilon_1,\epsilon_2=\pm1}e^{\beta(\epsilon_1x_i+\epsilon_2x_j+i\alpha,\ \epsilon_1a_i+\epsilon_2a_j-1,\ 1)},\\
\overline{\mathcal W}{}^{(0)}(\alpha|a_i,a_j)&=\prod_{\epsilon_1,\epsilon_2=\pm1}e^{\beta(\epsilon_1x_i+\epsilon_2x_j-i\alpha,\ \epsilon_1a_i+\epsilon_2a_j,\ 0)},\\
S^{(0)}(a)&=e^{-\beta(2x,2a,0)-\beta(-2x,-2a,0)} ,
\end{aligned}
\end{equation}
where $x_i=\phi_i+\pi a_i/rN$ and the dependence on the frozen variables $\phi_i$ is not shown. The subleading order of (\ref{eq:STRmaster}) gives the discrete star-triangle relation
\begin{multline}\label{eq:discSTR}
\sum_{a_0=0}^{rN-1}S^{(0)}(a_0)\,\overline{\mathcal W}{}^{(0)}(\alpha_1|a_0,a_1)\,\mathcal W^{(0)}(\alpha_1+\alpha_3|a_0,a_2)\,\overline{\mathcal W}{}^{(0)}(\alpha_3|a_0,a_3)\\
=R^{(0)}\,\mathcal W^{(0)}(\alpha_1|a_2,a_3)\,\overline{\mathcal W}{}^{(0)}(\alpha_1+\alpha_3|a_1,a_3)\,\mathcal W^{(0)}(\alpha_3|a_1,a_2),
\end{multline}
where $R^{(0)}$ does not depend on the spins $a_i$. Here the integral over $x_0$ became the Gaussian integral around the saddle point, which contributes to $R^{(0)}$ only.

\paragraph{Identification.} We compare (\ref{eq:Wdisc}) with the $\Z_{rN}$ weights obtained in the same way from the lens elliptic gamma function \cite{Kels:2017vbc}. To compare edge weights we use the cross-ratio
\[
\frac{W(a,b)\,W(0,0)}{W(a,0)\,W(0,b)} ,
\]
which for nonzero weights removes all factors depending on either endpoint alone. Equality of the cross-ratios implies that the ratio of two edge weights is $u(a)v(b)$, as follows by fixing one spin at zero. Extending this edge comparison to the star-triangle relation needs two further conditions: the three factors at the internal spin must cancel against the ratio of site weights, and the remaining external factors must agree on the two sides up to a spin-independent scalar. For real $\phi_i$, $\alpha$ and $p$ the comparison of cross-ratios gives
\begin{equation}\label{eq:identroot}
\mathcal W^{(0)}_{L(r,-1),\,\varrho^{1/2}}(\alpha)\simeq\mathcal W^{L(r,1)}_{\varrho^{-1/2}}(-\alpha),\qquad
\overline{\mathcal W}{}^{(0)}_{L(r,-1),\,\varrho^{1/2}}(\alpha)\simeq\overline{\mathcal W}{}^{L(r,1)}_{\varrho^{-1/2}}(-\alpha),
\end{equation}
where $\simeq$ denotes equality of the cross-ratios, i.e.\ up to gauge factors, and the subscript indicates the root $\varrho^{\pm1/2}=e^{\pm i\pi/rN}$ which enters the weights through $(pq)^{1/2}$. Moreover, complex conjugation maps $q\to\bar q$ and $\varrho\to\varrho^{-1}$. In the parametrization $a=rn-m$ of that paper one finds $\mathcal W^{L(r,1)}_{\varrho^{-1/2}}(\phi,a)=\overline{\mathcal W^{L(r,1)}_{\varrho^{1/2}}(-\phi,-a)}$, and the global reflection $(\phi,a)\to(-\phi,-a)$ is a symmetry of the model. Hence
\begin{equation}\label{eq:mirrorchain}
L(r,-1)\text{ at }\varrho^{1/2},\ \alpha\quad\simeq\quad L(r,1)\text{ at }\varrho^{-1/2},\ -\alpha\quad=\quad\overline{L(r,1)\text{ at }\varrho^{1/2},\ -\alpha}\ .
\end{equation}
This edge-weight comparison suggests that at roots of unity the orientation reversal of the lens space acts on the $\Z_{rN}$ model as complex conjugation combined with the reversal of the spectral parameters. The two origins of this map are visible in the derivation. The residue condition $a+c$ instead of $a-c$ replaces $\varrho$ by $\varrho^{-1}$ already at leading order, see (\ref{eq:Ahat}). The R-twist charge $\Delta_0=1$ on the $\mathcal W$-edges shifts the $\Z_{rN}$ spin on these edges. In the same paper, Kels and Yamazaki showed that, after a change of variables, the $L(r,1)$ model coincides with the $\Z_{rN}$ model of Bazhanov and Sergeev \cite{Bazhanov:2011mz}. The proposed identification therefore gives this model with $\theta_i\to-\bar\theta_i$, $\phi_i\to\bar\phi_i$ and $\tau\to-\bar\tau$, where $\theta_i$ are the spectral parameters and $\tau$ is the modular parameter of $p$. On the slice where $\theta_i$ and $\phi_i$ are real and $\tau$ is imaginary, it is the same model with $\theta_i\to-\theta_i$.

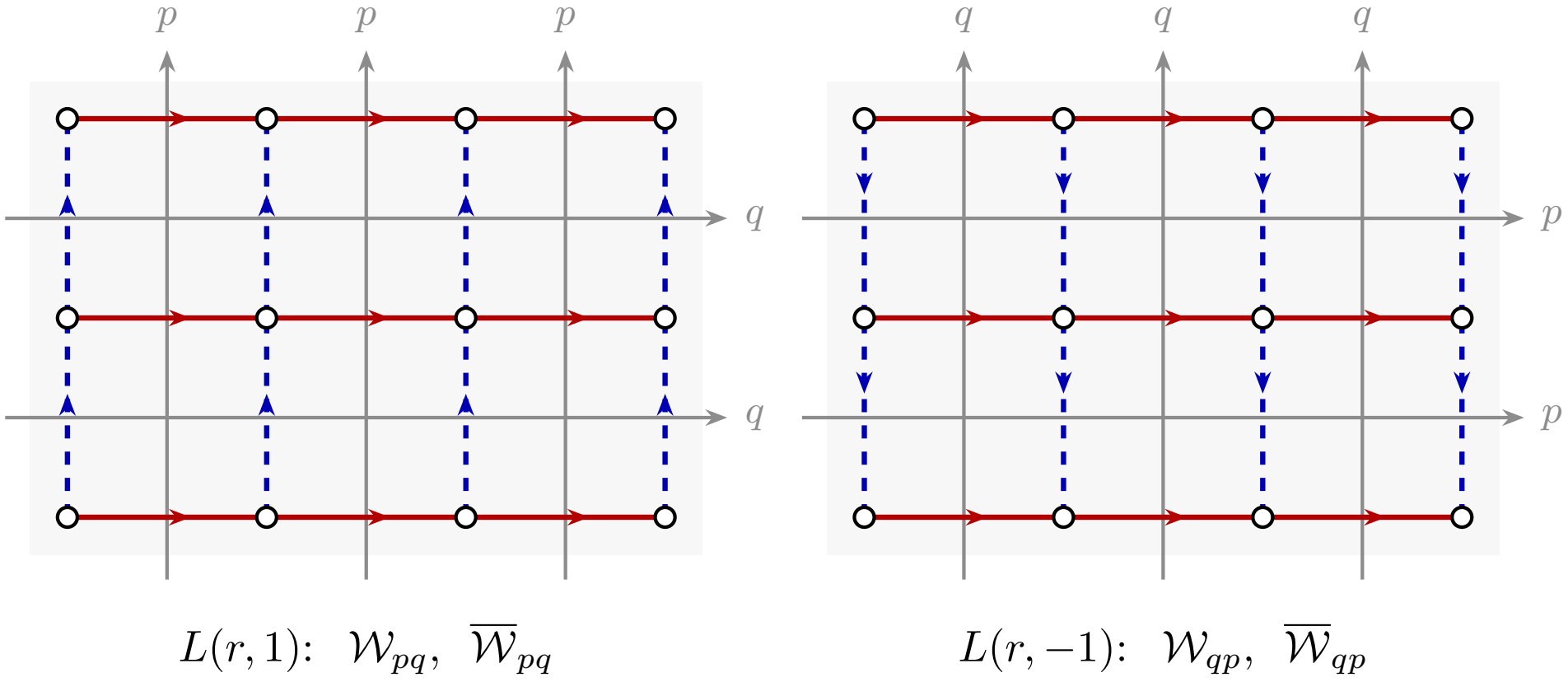
\begin{figure}[t]
\centering
\begin{tikzpicture}[font=\footnotesize,
  rap/.style={-{Stealth[length=5pt]},thick,black!45},
  WW/.style={very thick,red!70!black,postaction={decorate},decoration={markings,mark=at position 0.62 with {\arrow{Stealth[length=5pt]}}}},
  WBup/.style={very thick,blue!70!black,dashed,postaction={decorate},decoration={markings,mark=at position 0.62 with {\arrow[solid]{Stealth[length=5pt]}}}},
  WBdn/.style={very thick,blue!70!black,dashed,postaction={decorate},decoration={markings,mark=at position 0.62 with {\arrowreversed[solid]{Stealth[length=5pt]}}}}]
\foreach \xs/\pl/\ql/\ttl/\dir in {0/p/q/{$L(r,1)$}/WBup,6.4/q/p/{$L(r,-1)$}/WBdn}{
 \begin{scope}[xshift=\xs cm]
  \fill[black!3] (-0.3,-0.3) rectangle (5.1,3.5);
  \foreach \i in {0,1,2}{\draw[rap] (\i*1.6+0.8,-0.5) -- (\i*1.6+0.8,3.75) node[above]{$\pl$};}
  \foreach \j in {0,1}{\draw[rap] (-0.5,\j*1.6+0.8) -- (5.3,\j*1.6+0.8) node[right]{$\ql$};}
  \foreach \y in {0,1.6,3.2}{\foreach \x in {0,1.6,3.2}{\draw[WW] (\x,\y) -- (\x+1.6,\y);}}
  \foreach \x in {0,1.6,3.2,4.8}{\foreach \y in {0,1.6}{\draw[\dir] (\x,\y) -- (\x,\y+1.6);}}
  \foreach \i in {0,...,3}{\foreach \j in {0,1,2}{\node[circle,draw,thick,fill=white,inner sep=1.6pt] at (\i*1.6,\j*1.6) {};}}
  \node[font=\small] at (2.4,-1.05) {\ttl: \ $\mathcal W_{\pl\ql}$, \ $\overline{\mathcal W}_{\pl\ql}$};
 \end{scope}}
\end{tikzpicture}
\caption{The chiral Potts model on the square lattice. Solid edges carry $\mathcal W$ and dashed edges carry $\overline{\mathcal W}$. The arrows give the orientation of the chiral weights, $a=a_i-a_j$, and the grey lines are the rapidity lines. The $L(r,-1)$ model is obtained by exchanging the rapidities and reversing the dashed edges, i.e.\ it is the mirror image of the $L(r,1)$ model.}
\label{fig:mirror}
\end{figure}

\paragraph{Special cases.} The $\Z_{rN}$ model contains several known models as special cases \cite{Kels:2017vbc}. We state them under the proposed identification (\ref{eq:identroot}), and denote by $\mathcal W^{(-)}$ and $\overline{\mathcal W}{}^{(-)}$ the weights (\ref{eq:Wdisc}) of $L(r,-1)$ written in terms of the spectral parameter $\theta$ of that paper. We use the normalization of the crossing parameter $\eta=\pi/2$.
\begin{itemize}
\item \emph{Kashiwara-Miwa model.} For the frozen values $\phi_0=\ldots=\phi_3=\frac\pi2(l+\nu')$ with $l\in\Z$ and $\nu'\in\{0,\frac12\}$, the weights reduce to the Kashiwara-Miwa model \cite{Kashiwara:1986tu}. With their weights $w_4$ and $w_1$ one finds, up to gauge factors,
\[
\mathcal W^{(-)}(\theta|a_i,a_j)\simeq\overline{w_4\big(-\bar\theta\,\big|\,\pi(l+\nu'),a_i+a_j\big)\,w_1\big(-\bar\theta\,\big|\,0,a_i-a_j\big)},\qquad \overline{\mathcal W}{}^{(-)}(\theta)=\mathcal W^{(-)}\Big(-\frac\pi2-\theta\Big),
\]
i.e.\ the Kashiwara-Miwa model with $\theta\to-\theta$ and $\tau\to-\bar\tau$.
\item \emph{Fateev-Zamolodchikov model.} In the trigonometric limit of the same point the weights are real, and one obtains
\begin{equation}\label{eq:FZ}
\mathcal W^{(-)}(\theta|a_i,a_j)=\prod_{k=1}^{|a_i-a_j|}\frac{\sin\big(\frac{\theta}{rN}+\frac{\pi(2k-1)}{2rN}\big)}{\sin\big(-\frac{\theta}{rN}+\frac{\pi(2k-1)}{2rN}\big)}=\frac1{\mathcal W^{\rm FZ}(\theta|a_i,a_j)},\qquad
\overline{\mathcal W}{}^{(-)}(\theta)=\mathcal W^{\rm FZ}\Big(\frac\pi2+\theta\Big),
\end{equation}
where $\mathcal W^{\rm FZ}$ are the weights of \cite{Fateev:1982wi}. This is the Fateev-Zamolodchikov model with reversed spectral parameter, i.e.\ with the crossing parameter $-\pi/2$ instead of $\pi/2$. Since these weights are symmetric and non-chiral, nothing else changes.
\item \emph{Chiral Potts model.} In the chiral Potts parametrization \cite{Baxter:1987eq} the rapidities $p=(x_p,y_p)$ lie on the curve $x_p^{rN}+y_p^{rN}=k(1+x_p^{rN}y_p^{rN})$ up to normalization, and the reversal $\theta\to-\bar\theta$, $\phi\to\bar\phi$ acts as $(x,y)\to(\bar y,\bar x)$. This map preserves the curve. Conjugating the $L(r,1)$ weights at the new rapidities and returning to the original ones, (\ref{eq:identroot}) gives for $a=a_i-a_j\ge1$
\begin{equation}\label{eq:CP}
\mathcal W^{(-)}_{pq}(a)=\Big(\frac{x_p^{rN}-y_q^{rN}}{x_q^{rN}-y_p^{rN}}\Big)^{\frac{a}{rN}}\prod_{k=1}^{a}\frac{x_q-\varrho^{-k}y_p}{x_p-\varrho^{-k}y_q}.
\end{equation}
This is the chiral Potts weight with $x\leftrightarrow y$ and $\varrho\to\varrho^{-1}$. Equivalently,
\begin{equation}\label{eq:CPmirror}
\mathcal W^{(-)}_{pq}(a)=\frac1{\mathcal W_{pq}(a)}=\mathcal W_{qp}(a),\qquad \overline{\mathcal W}{}^{(-)}_{pq}(a)=\overline{\mathcal W}_{qp}(-a).
\end{equation}
Thus, at the level of edge weights, the $L(r,-1)$ chiral Potts model is the $L(r,1)$ model with exchanged rapidities and reversed $\overline{\mathcal W}$-edges. On the lattice this is the mirror image of the original model, see Figure~\ref{fig:mirror}. This motivates the name mirror lens master solution. As a family of Boltzmann weights the chiral Potts model is mapped to itself.
\item For $r=1$ the map (\ref{eq:mirrorchain}) is a self-conjugacy of the $\Z_N$ model of \cite{Bazhanov:2011mz}, and for $r=2$ it relates the two R-twist assignments on $L(2,1)=L(2,-1)$.
\end{itemize}

\subsection{Ising model with antiferromagnetic bonds}\label{sec:ising}

For $rN=2$ the $\Z_{rN}$ models are Ising models with $\sigma=(-1)^a$. The gauge-invariant content of a $\Z_2$ edge weight is its coupling $K$,
\[
e^{4K}=\frac{W(1,1)\,W(0,0)}{W(1,0)\,W(0,1)},
\]
defined modulo $i\pi/2$, since a shift by $i\pi/2$ is the gauge transformation $W\to\sigma_i\sigma_jW$. There are two cases. For $(r,N)=(1,2)$ one has $L(1,1)=L(1,-1)=S^3$, and both families give the same Ising model. For $(r,N)=(2,1)$ the two families have the same blocks but different R-twist charges. Here $\varrho=-1$ is real, but the weights depend on $\varrho^{1/2}=i$, so the two families still differ by conjugation. The Ising spin is the lens holonomy, $a=m\in\Z_2$. For real $\phi_i$ and $\alpha$ one finds
\begin{equation}\label{eq:isingK}
K^{L(2,-1)}_{\mathcal W}=-\overline{K^{L(2,1)}_{\mathcal W}},\qquad K^{L(2,-1)}_{\overline{\mathcal W}}=\overline{K^{L(2,1)}_{\overline{\mathcal W}}}\pmod{i\pi/2}.
\end{equation}
The $\mathcal W$-chirals carry the R-twist charge $\Delta_0=1$, so their labels are shifted by $-1$. For $r=2$ this shifts the relative $\Z_2$ sector, $\sigma_j\to-\sigma_j$, on the $\mathcal W$-edges only.\footnote{Precisely, $\mathcal W^{L(2,-1)}(a_i,a_j)\simeq\overline{\mathcal W^{L(2,1)}(a_i,a_j+1)}$.}

The Ising star-triangle relation holds in the form \cite{Baxter:1982zz}
\[
\sinh2K_i\,\sinh2L_i=k^{-1},\qquad i=1,2,3,
\]
for each pair of opposite edges of the star and the triangle, where $K_i$ and $L_i$ are the couplings of the star and of the triangle. Each opposite pair contains exactly one $\overline{\mathcal W}$-edge, so the gauge transformation of all $\overline{\mathcal W}$-edges flips the sign of $k$. Each pair also contains exactly one $\mathcal W$-edge, and (\ref{eq:isingK}) gives the gauge-invariant statement
\[
\big(k^{L(2,-1)}\big)^2=\overline{\big(k^{L(2,1)}\big)^2}.
\]
At the critical point $k=1$, i.e.\ for the Fateev-Zamolodchikov case with $rN=2$, the weights of the two families are
\begin{equation}\label{eq:isingcrit}
\begin{aligned}
L(2,1):&\qquad e^{-2K_{\mathcal W}}=\tan\Big(\frac\pi4-\frac\theta2\Big),\qquad e^{-2K_{\overline{\mathcal W}}}=\tan\frac\theta2,\\
L(2,-1):&\qquad e^{-2K_{\mathcal W}}=\tan\Big(\frac\pi4+\frac\theta2\Big),\qquad e^{-2K_{\overline{\mathcal W}}}=-\tan\frac\theta2 .
\end{aligned}
\end{equation}
Thus the $L(2,-1)$ couplings are obtained by
\begin{equation}\label{eq:isingmap}
K_{\mathcal W}\to-K_{\mathcal W},\qquad K_{\overline{\mathcal W}}\to K_{\overline{\mathcal W}}+\frac{i\pi}{2},
\end{equation}
where the second shift is a gauge transformation. In both cases the star-triangle condition holds with $k=1$,
\begin{equation}\label{eq:isingk1}
\sinh2K_{\mathcal W}\,\sinh2K_{\overline{\mathcal W}}=
\begin{cases}
\tan\theta\,\cot\theta=1, & L(2,1),\\
(-\tan\theta)(-\cot\theta)=1, & L(2,-1).
\end{cases}
\end{equation}

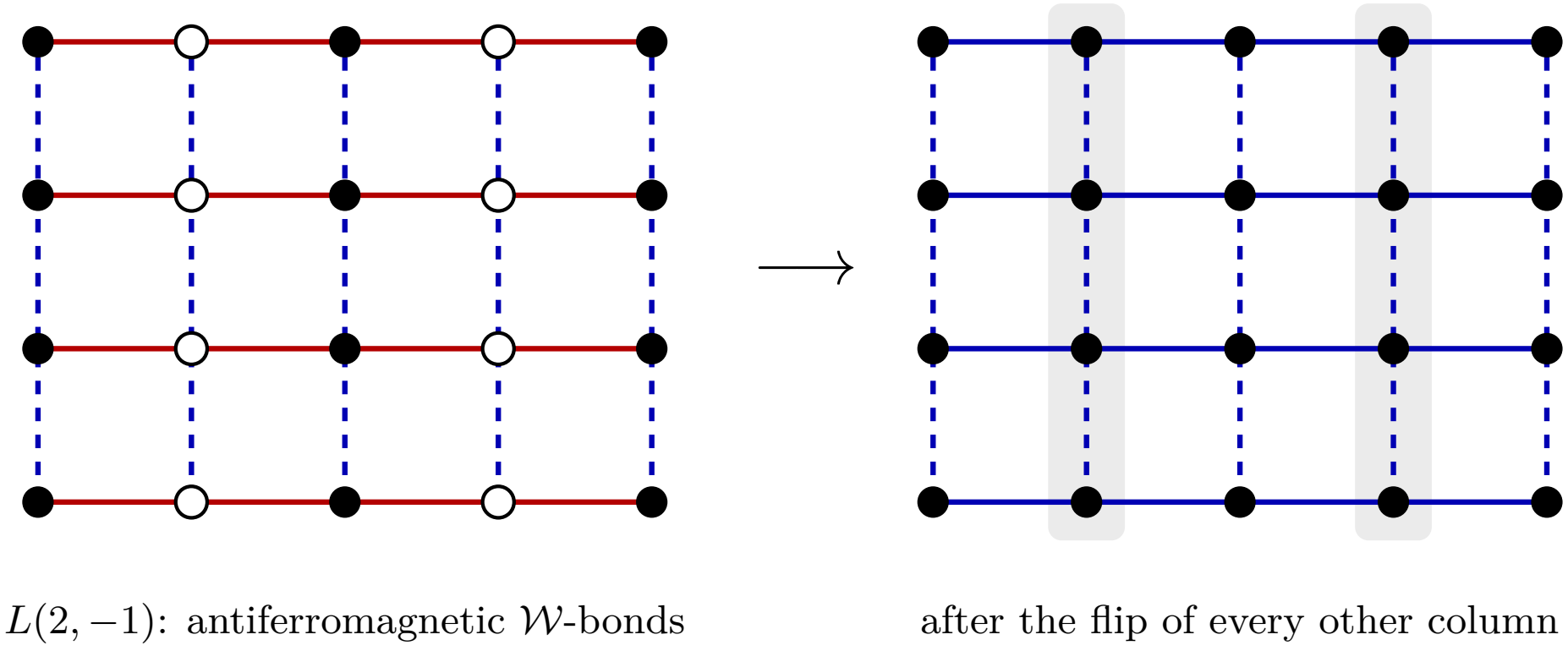
\begin{figure}[t]
\centering
\begin{tikzpicture}[font=\footnotesize,
  AF/.style={very thick,red!70!black},
  FM/.style={very thick,blue!70!black,dashed}]
\foreach \xs/\flip/\ttl in {0/0/{$L(2,-1)$: antiferromagnetic $\mathcal W$-bonds},7/1/{after the flip of every other column}}{
 \begin{scope}[xshift=\xs cm]
  \ifnum\flip=1
   \foreach \i in {1,3}{\fill[black!8,rounded corners=3pt] (\i*1.2-0.3,-0.3) rectangle (\i*1.2+0.3,3.9);}
   \foreach \y in {0,1.2,2.4,3.6}{\draw[very thick,blue!70!black] (0,\y) -- (4.8,\y);}
  \else
   \foreach \y in {0,1.2,2.4,3.6}{\draw[AF] (0,\y) -- (4.8,\y);}
  \fi
  \foreach \x in {0,1.2,2.4,3.6,4.8}{\draw[FM] (\x,0) -- (\x,3.6);}
  \foreach \i in {0,...,4}{\foreach \j in {0,...,3}{
     \pgfmathtruncatemacro{\s}{mod(\i*(1-\flip),2)}
     \ifnum\s=0 \node[circle,fill=black,inner sep=0pt,minimum size=7pt] at (\i*1.2,\j*1.2) {};
     \else \node[circle,draw,thick,fill=white,inner sep=0pt,minimum size=7pt] at (\i*1.2,\j*1.2) {};\fi}}
  \node[align=flush center] at (2.4,-0.95) {\ttl};
 \end{scope}}
\node at (6.0,1.8) {\Large$\longrightarrow$};
\end{tikzpicture}
\caption{The $L(2,-1)$ Ising model on the square lattice. Horizontal bonds carry $\mathcal W$ (R-twist charge one), vertical bonds carry $\overline{\mathcal W}$. Red bonds are antiferromagnetic and blue bonds are ferromagnetic, and filled and open circles denote $\sigma=+1$ and $\sigma=-1$. The ground state of the antiferromagnetic horizontal bonds is shown on the left. The flip $\sigma\to-\sigma$ on the shaded columns makes all bonds ferromagnetic, so the free energy and the critical point agree with those of the $L(2,1)$ model.}
\label{fig:ising}
\end{figure}

For a review of the solutions of the star-triangle relation for the Ising model and of the related decoration and flipping transformations see \cite{Agirbas:2025xgd,Catak:2025fye,Catak:2025hoz}. On the real physical branch where the original couplings are ferromagnetic, the $L(2,-1)$ weights describe an Ising model whose $\mathcal W$-bonds, which carry R-twist charge one, are antiferromagnetic. On the square lattice, where $\mathcal W$ and $\overline{\mathcal W}$ are the two bond directions, the flip of every other column maps it to the ferromagnetic model, see Figure~\ref{fig:ising}. The spin flip preserves open boundaries and periodic boundaries with an even number of columns. For odd periodic width it leaves an antiferromagnetic seam. The bulk free energy and the critical point $|k|=1$ coincide on the real physical branch.

The comparison with the standard family is summarized in Table\footnote{The statements of this subsection and of Section~\ref{sec:roots} rely on asymptotic analysis and numerical comparison.}~\ref{tab:master}.

\begin{table}[t]
\centering
\small
\renewcommand{\arraystretch}{1.25}
\begin{tabular}{@{}lll@{}}
\toprule
 & $L(r,1)$ & $L(r,-1)$\\
\midrule
elliptic block & lens elliptic gamma function \cite{Kels:2015bda} & $\mathcal G_r$, (\ref{eq:Gcal})\\
balancing & $\sum n+3\epsilon=0$ & $\sum n=-2$\\
R-twist charges & equal on all edges & $\Delta_0=1$ on $\mathcal W$, $\Delta_0=0$ on $\overline{\mathcal W}$\\
crossing & $\overline{\mathcal W}(\alpha)=\mathcal W(\eta-\alpha)$ & shifts the R-twist charge\\
$r=1$ & master solution \cite{Bazhanov:2010kz} & master solution \cite{Bazhanov:2010kz}\\
hyperbolic limit & \cite{Gahramanov:2016ilb} & (\ref{eq:hypbeta})\\
$r\to\infty$ & superconformal index on $S^2\times S^1$ & proposed twisted index, (\ref{eq:twbeta})\\
leading order at $\varrho$ & $\hat p=p^Ne^{2\pi i/r}$, $\hat x=x\varrho^{-y}$ & $\hat p=p^Ne^{-2\pi i/r}$, $\hat x=x\varrho^{y}$\\
$\Z_{rN}$ spin & $a=rn-m$ & $a=rn+m$\\
$\Z_{rN}$ model & \cite{Bazhanov:2011mz,Kels:2017vbc} & edge ratios: conjectured conjugation, $\alpha\to-\alpha$\\
Kashiwara-Miwa & \cite{Kashiwara:1986tu} & $\theta\to-\theta$, $\tau\to-\bar\tau$\\
Fateev-Zamolodchikov & crossing $\frac\pi2$ & $1/\mathcal W^{\rm FZ}$, crossing $-\frac\pi2$\\
chiral Potts & $\mathcal W_{pq}$ & $\mathcal W_{qp}$, mirror lattice\\
Ising ($r=2$, $N=1$) & couplings $K_{\mathcal W}$, $K_{\overline{\mathcal W}}$ & $-\bar K_{\mathcal W}$, $\bar K_{\overline{\mathcal W}}$\\
\bottomrule
\end{tabular}
\caption{The two lens master solutions and their limits. The mirror identifications for the $\Z_{rN}$, Kashiwara-Miwa, Fateev-Zamolodchikov and chiral Potts models are proposed at the level of edge weights. Full model equivalence also requires the site and external factors discussed in Section~\ref{sec:roots}.}
\label{tab:master}
\end{table}

\section{Lens \texorpdfstring{$\tau$}{tau}-functions of the elliptic Painlev\'e equation}\label{sec:tau}

The elliptic Painlev\'e equation of Sakai is the top member of the family of discrete Painlev\'e equations. Its symmetry is the affine Weyl group of type $E_8$ \cite{Sakai:2001rat}. Its hypergeometric solutions are given by elliptic hypergeometric integrals with the $W(E_7)$ symmetry of Spiridonov and Rains \cite{Kajiwara:2003ell,Spiridonov:2003theta,Rains:2005lkc}. Noumi formulated the equation as a system of bilinear equations for $\tau$-functions on the $E_8$ lattice and constructed its hypergeometric $\tau$-functions \cite{Noumi:2016tau}, following the $q$-difference case of Masuda \cite{Masuda:2011E8}. Painlev\'e equations also appear directly in solvable lattice models. Bazhanov and Mangazeev found the Painlev\'e VI equation in the eight-vertex model \cite{Bazhanov:2006ic}. Rosengren related special polynomials of the supersymmetric eight-vertex model to $\tau$-functions of the Painlev\'e VI equation \cite{Rosengren:2014yga,Rosengren:2015pra}, and nearest-neighbor correlations of the supersymmetric XYZ chain are expressed through Painlev\'e VI \cite{Hagendorf:2022tev}. In the gauge theory language the elliptic hypergeometric integrals are the superconformal indices of the $SU(2)$ theory with eight fundamental chiral multiplets, and the $W(E_7)$ symmetry is the group of its Seiberg-type dualities \cite{Spiridonov:2009za}.

Kels and Yamazaki generalized this construction to the lens elliptic gamma function on $L(r,1)$ \cite{Kels:2018xnf}. In this section we propose the analogous construction for the sum-residue block $\mathcal G_r$ on $L(r,-1)$. The only analytic input is the elliptic beta integral (\ref{eq:ellbeta}). It gives the $W(E_7)$ transformation of a sum/integral with eight parameters, and the rest of the construction is algebraic. Compared with their construction, the following points change:
\begin{itemize}
\item the lattice step is $T=(\tau,-1)$ instead of $(\tau,1)$;
\item the balancing condition for the discrete variables is exact, $\sum\bar x_i=-4$, for the chosen lifts;
\item a single second-order gamma function replaces the two triple gamma functions of that paper;
\item the normalization constant of the $n$-th $\tau$-function is $(p^2q)^{\binom n2}$.
\end{itemize}
The two constructions are compared in Table~\ref{tab:tau}.

\subsection{Lens theta functions and the second-order gamma function}\label{sec:tautheta}

In this section we use additive variables. Let $\Im\sigma,\Im\tau>0$, $p=e^{2\pi i\sigma}$ and $q=e^{2\pi i\tau}$.\footnote{We follow \cite{Kels:2018xnf} and use $\tau$ both for the modular parameter and for the $\tau$-function. The meaning is always clear from the argument.} We write $\mathcal G(z,y)=\mathcal G_r(e^{2\pi iz},y)$ for the block (\ref{eq:Gcal}). We also need the odd theta function $\mathsf o(u)=e^{-\pi iu}\theta(e^{2\pi iu};p^r)$, which satisfies $\mathsf o(-u)=-\mathsf o(u)$. A sign $\pm$ in an argument denotes a product, e.g.\ $\mathsf o(a\pm b)=\mathsf o(a+b)\,\mathsf o(a-b)$, and in pairs the two signs are correlated, $\mathcal G(a\pm b,c\pm d)=\mathcal G(a+b,c+d)\,\mathcal G(a-b,c-d)$.

We introduce the following lens theta functions for $z\in\C$ and $y\in\Z$:
\begin{equation}\label{eq:lenstheta}
\begin{aligned}
\vartheta_\sigma(z,y)&=\big(-e^{2\pi i(z-\sigma)}\big)^y\,e^{-\pi i\tau y(y+1)}\,\theta\big(e^{2\pi i(z+\sigma y)};p^r\big),\\
\vartheta_\tau(z,y)&=\big(-e^{2\pi i(z-\tau)}\big)^y\,e^{-\pi i\sigma y(y+1)}\,\theta\big(e^{2\pi i(z+\tau y)};q^r\big).
\end{aligned}
\end{equation}
In terms of these functions the recurrence (\ref{eq:Gcalprop}) takes the form
\begin{equation}\label{eq:Grec}
\mathcal G(z+n\tau,y-n)=\mathcal G(z,y)\prod_{j=0}^{n-1}\vartheta_\sigma(z+j\tau,y-j),\qquad
\mathcal G(z+n\sigma,y-n)=\mathcal G(z,y)\prod_{j=0}^{n-1}\vartheta_\tau(z+j\sigma,y-j),
\end{equation}
for $n=0,1,2,\ldots$, and the inversion relation reads $\mathcal G(\sigma+\tau-z,-y-2)\,\mathcal G(z,y)=1$. Thus both lattice steps $(\tau,-1)$ and $(\sigma,-1)$ lower the label. For the lens elliptic gamma function of \cite{Kels:2015bda} the step in $\tau$ raises it, as in Figure~\ref{fig:shifts}. For $r=1$ the core of $\vartheta_\sigma$ is $\theta(e^{2\pi iz}p^y;p)$, and in contrast to \cite{Kels:2018xnf} the discrete variable enters $\vartheta_\sigma$ and $\vartheta_\tau$ with the same sign.

The function $\vartheta_\sigma$ is periodic in $z$ with period one and quasi-periodic in $y$ with period $r$. Its key property is the decomposition
\begin{equation}\label{eq:bracket}
\vartheta_\sigma(Z)=e^{\pi i(z+(1-\sigma-\tau)\bar z)}\,[Z],\qquad [Z]=e^{2\pi i\mathsf q(Z)}\,\mathsf o(z+\sigma\bar z),\qquad \mathsf q(Z)=\bar zz-\frac\tau2\bar z^2 ,
\end{equation}
where $Z=(z,\bar z)$. We call $[Z]$ the bracket and define it for all $(z,\bar z)\in\C^2$. Since $\mathsf q$ is a quadratic form and $\mathsf o$ is odd, the bracket is odd, $[-Z]=-[Z]$, and one has $[A\pm B]=e^{4\pi i(\mathsf q(A)+\mathsf q(B))}\,\mathsf o(a+\sigma\bar a\pm(b+\sigma\bar b))$. Therefore the three-term identity of the odd theta function \cite{Rosengren:2016qtr} gives
\begin{equation}\label{eq:threeterm}
[Z_j\pm Z_k]\,[Z_i\pm Z]+[Z_k\pm Z_i]\,[Z_j\pm Z]+[Z_i\pm Z_j]\,[Z_k\pm Z]=0
\end{equation}
for arbitrary $Z,Z_i,Z_j,Z_k$, also for half-integer discrete parts. In \cite{Kels:2018xnf} the corresponding identity needs an integrality condition on the discrete parts. Moreover,
\begin{equation}\label{eq:brzero}
[(\sigma,-1)]=0,
\end{equation}
since $\mathsf o(0)=0$. With $\ell(A)=a+(1-\sigma-\tau)\bar a$ one has $\vartheta_\sigma(A\pm B)=e^{2\pi i\ell(A)}[A\pm B]$, so (\ref{eq:threeterm}) is also a three-term identity for $\vartheta_\sigma$.

The $\tau$-functions also contain a gamma function of second order. Let
\begin{equation}\label{eq:Phir}
\Phi_r(x,Y)=\prod_{\substack{A,K\ge0\\ A+K\equiv Y}}\big(1-xp^Aq^K\big)^{K+1}\prod_{\substack{A\ge1,\,K\ge2\\ A+K\equiv-Y}}\Big(1-\frac{p^Aq^K}{x}\Big)^{K-1},
\end{equation}
where the congruences are modulo $r$. We define $\mathcal G^{(2)}(z,y)$ by $\mathcal G^{(2)}(z,-1)=\Phi_r(e^{2\pi iz},\red{-1})$ and the recurrence
\begin{equation}\label{eq:G2rec}
\mathcal G^{(2)}(z+\tau,y-1)=\mathcal G(z,y)\,\mathcal G^{(2)}(z,y),\qquad y\in\Z .
\end{equation}
The shift $x\to qx$, $Y\to Y-1$ acts on the bosonic letters as
\begin{equation}\label{eq:Phishift}
xp^Aq^K\ \mapsto\ xp^Aq^{K+1},\qquad A+K\equiv Y-1\ \ \longmapsto\ \ A+(K+1)\equiv Y,\quad K+1\ge1,
\end{equation}
so that it maps the letters of $\Phi_r(qx,\red{y-1})$ to the letters of $\Phi_r(x,\red y)$ with $K\ge1$, and lowers the multiplicity $K+1$ by one. The fermionic letters work in the same way. Therefore
\begin{equation}\label{eq:Phirec}
\Phi_r(qx,\red{y-1})=G_r(x,\red y)\,\Phi_r(x,\red y),
\end{equation}
where $G_r$ is the product (\ref{eq:Gell}). Since $\mathcal G_r(x,-1)=G_r(x,r-1)$, this gives in particular
\begin{equation}\label{eq:G2m2}
\mathcal G^{(2)}(z,-2)=\Phi_r\big(e^{2\pi iz},\red{-2}\big),\qquad
\frac{\mathcal G^{(2)}(z,y)}{\Phi_r(e^{2\pi iz},\red y)}\ \ \text{is a monomial in } e^{2\pi iz}\ \text{for all } y\in\Z .
\end{equation}
For $r=1$ the product (\ref{eq:Phir}) is the elliptic gamma function of second order $\Gamma(x;p,q,q)$ of Nishizawa \cite{Nishizawa:2001ell}, and (\ref{eq:G2rec}) is its relation
\begin{equation}\label{eq:Nishizawa}
\Gamma(qx;p,q,q)=\Gamma(x;p,q)\,\Gamma(x;p,q,q)
\end{equation}
up to monomials.

The function $\mathcal G^{(2)}$ satisfies
\begin{equation}\label{eq:G2refl}
\mathcal G^{(2)}(\sigma+2\tau-z,-3-y)=\mathcal G^{(2)}(z,y),\qquad \mathcal G^{(2)}(\sigma+\tau-z,-2-y)=\mathcal G(z,y)\,\mathcal G^{(2)}(z,y).
\end{equation}
The product (\ref{eq:Phir}) satisfies
\begin{equation}\label{eq:Phirefl}
\Phi_r\Big(\frac{pq^2}{x},\red{-3-y}\Big)=\Phi_r(x,\red y),
\end{equation}
since the bosonic letters on one side are the fermionic letters on the other side. Consider the ratio
\begin{equation}\label{eq:Psi}
\Psi(z,y)=\frac{\mathcal G^{(2)}(z,y)}{\mathcal G^{(2)}(\sigma+2\tau-z,-3-y)} .
\end{equation}
By (\ref{eq:Phirefl}) it equals one at $y=-1$. By (\ref{eq:G2rec}) and the inversion relation of $\mathcal G$ one has
\begin{equation}\label{eq:Psirec}
\Psi(z+\tau,y-1)=\mathcal G(z,y)\,\mathcal G(\sigma+\tau-z,-2-y)\,\Psi(z,y)=\Psi(z,y),
\end{equation}
so $\Psi\equiv1$. The second relation in (\ref{eq:G2refl}) follows from the first one and (\ref{eq:G2rec}). In \cite{Kels:2018xnf} two triple gamma functions are needed, one for the recurrence and one for the reflection. Here the reflection $z\to\sigma+\tau-z$ together with the R-twisted label $-y-2$ combines with the step $T$ into the inversion of $\mathcal G^{(2)}$, and one function suffices.

\subsection{Sum/integral with eight parameters and the \texorpdfstring{$W(E_7)$}{W(E7)} transformation}\label{sec:WE7}

For $x\in\C^8$ with $\Im x_i>0$ and $\bar x\in\Z^8\cup(\Z+\frac12)^8$ we define
\begin{equation}\label{eq:I8}
\mathcal I(x,\bar x)=\frac{(p^r;p^r)_\infty(q^r;q^r)_\infty}{2}\sum_{m\in\nu+\{0,\ldots,r-1\}}\int_0^1dz\ \frac{\prod_{i=0}^7\mathcal G(x_i\pm z,\bar x_i\pm m)}{\mathcal G(\pm2z,\pm2m)} ,
\end{equation}
where $\nu=\bar x_0\bmod1$. It is the lens index \cite{Benini:2011nc,Razamat:2013opa} of the $SU(2)$ theory with eight fundamental chiral multiplets on $L(r,-1)\times S^1$, in the normalization of (\ref{eq:ellbeta}), see \cite{Spiridonov:2008zr} for $r=1$ and \cite{Kels:2017toi} for $L(r,1)$. Half-integer labels are described by the sector $\nu=\frac12$, as in Section~\ref{sec:ell}. For
\begin{equation}\label{eq:bal8}
\sum_{i=0}^7x_i=2(\sigma+\tau),\qquad \sum_{i=0}^7\bar x_i=-4,
\end{equation}
the summand is periodic in $m$ with period $r$. In multiplicative variables the first condition is $\prod_it_i=(pq)^2$. As in (\ref{eq:ellbal}), the condition on the labels specifies the lifts.

Let $T_{\tau,k}$ denote the shift $(x_k,\bar x_k)\to(x_k+\tau,\bar x_k-1)$ and write $X_k=(x_k,\bar x_k)$. By (\ref{eq:Grec}) one has $T_{\tau,k}\Delta=\vartheta_\sigma(X_k\pm Z)\,\Delta$ for the integrand $\Delta$ of (\ref{eq:I8}), where $Z=(z,m)$. The three-term identity (\ref{eq:threeterm}) under the sum and the integral then gives the contiguity relation
\begin{equation}\label{eq:contig}
\Big(e^{2\pi i\ell(X_k)}\vartheta_\sigma(X_j\pm X_k)\,T_{\tau,i}+e^{2\pi i\ell(X_i)}\vartheta_\sigma(X_k\pm X_i)\,T_{\tau,j}+e^{2\pi i\ell(X_j)}\vartheta_\sigma(X_i\pm X_j)\,T_{\tau,k}\Big)\,\mathcal I(x,\bar x)=0
\end{equation}
for any triple $i,j,k$. It holds without the balancing condition.

The main analytic property of (\ref{eq:I8}) is its $W(E_7)$ transformation. For balanced parameters (\ref{eq:bal8}) one has
\begin{equation}\label{eq:WE7}
\mathcal I(x,\bar x)=\mathcal I(\tilde x,\tilde{\bar x})\prod_{\substack{0\le i<j\le3\\ \text{or }4\le i<j\le7}}\mathcal G(x_i+x_j,\bar x_i+\bar x_j),
\end{equation}
where
\begin{equation}\label{eq:tildex}
\tilde x_i=x_i+\frac{\sigma+\tau}2-\frac12\sum_{j\in h(i)}x_j,\qquad \tilde{\bar x}_i=\bar x_i-1-\frac12\sum_{j\in h(i)}\bar x_j,
\end{equation}
$h(i)$ is the half $\{0,1,2,3\}$ or $\{4,5,6,7\}$ which contains $i$, and $\Im x_i,\Im\tilde x_i>0$. In multiplicative variables this is the transformation (\ref{eq:E7mult}) of Section~\ref{sec:E7mult}. The derivation is given in Appendix~\ref{app:WE7}.

\subsection{\texorpdfstring{$\tau$}{tau}-functions on the \texorpdfstring{$E_8$}{E8} lattice}\label{sec:tauE8}

Let us briefly recall the setting of \cite{Noumi:2016tau}. Let $v_0,\ldots,v_7$ be the standard basis of $\C^8$ with the bilinear form $(v_i|v_j)=\delta_{ij}$, and let $Q(E_8)$ be the root lattice of $E_8$, i.e.\ the set of vectors $\sum_ic_iv_i$ with $c\in\Z^8\cup(\Z+\frac12)^8$ and $\sum_ic_i\in2\Z$. A $C_3$-frame is a set $\{\pm a_0,\pm a_1,\pm a_2\}$ of vectors with $(a_i|a_j)=\delta_{ij}$ such that $a_i\pm a_j\in Q(E_8)$. We consider functions of pairs $X=(x,\bar x)$ with $x\in\C^8$ and $\bar x$ in $Q(E_8)$ or in one of its cosets, and write $(a|X)=\big((a|x),(a|\bar x)\big)$. The lattice step is
\[
T=(\tau,-1),\qquad X+aT=(x+\tau a,\ \bar x-a).
\]
A function $\tau(X)$ on a domain $D$ with $D=D+Q(E_8)T$ is called a $\tau$-function if for every $C_3$-frame and every $X$ with $X\pm a_iT\in D$
\begin{equation}\label{eq:Hirota}
[(a_1\pm a_2|X)]\,\tau(X\pm a_0T)+[(a_2\pm a_0|X)]\,\tau(X\pm a_1T)+[(a_0\pm a_1|X)]\,\tau(X\pm a_2T)=0 .
\end{equation}
These are the Hirota bilinear equations of the elliptic Painlev\'e equation, written with the bracket (\ref{eq:bracket}). Since $a_i\notin Q(E_8)$, the base point $X$ lies in a coset $Q(E_8)+a_0$, and all points $X\pm a_iT$ lie in $Q(E_8)$. The simplest example is the Gaussian
\[
\tau(X)=\Big[\Big(\frac{(x|x)}{2\tau}+c,\ -\frac{(\bar x|\bar x)}{2}+\bar c\Big)\Big],
\]
since $\tau(X\pm a_iT)=[Z_0\pm(a_i|X)]$ with $Z_0$ independent of $i$, and (\ref{eq:Hirota}) becomes (\ref{eq:threeterm}). As in \cite{Kels:2018xnf}, $\tau(w^{-1}X)$ is again a $\tau$-function for every $w\in W(E_8)$.

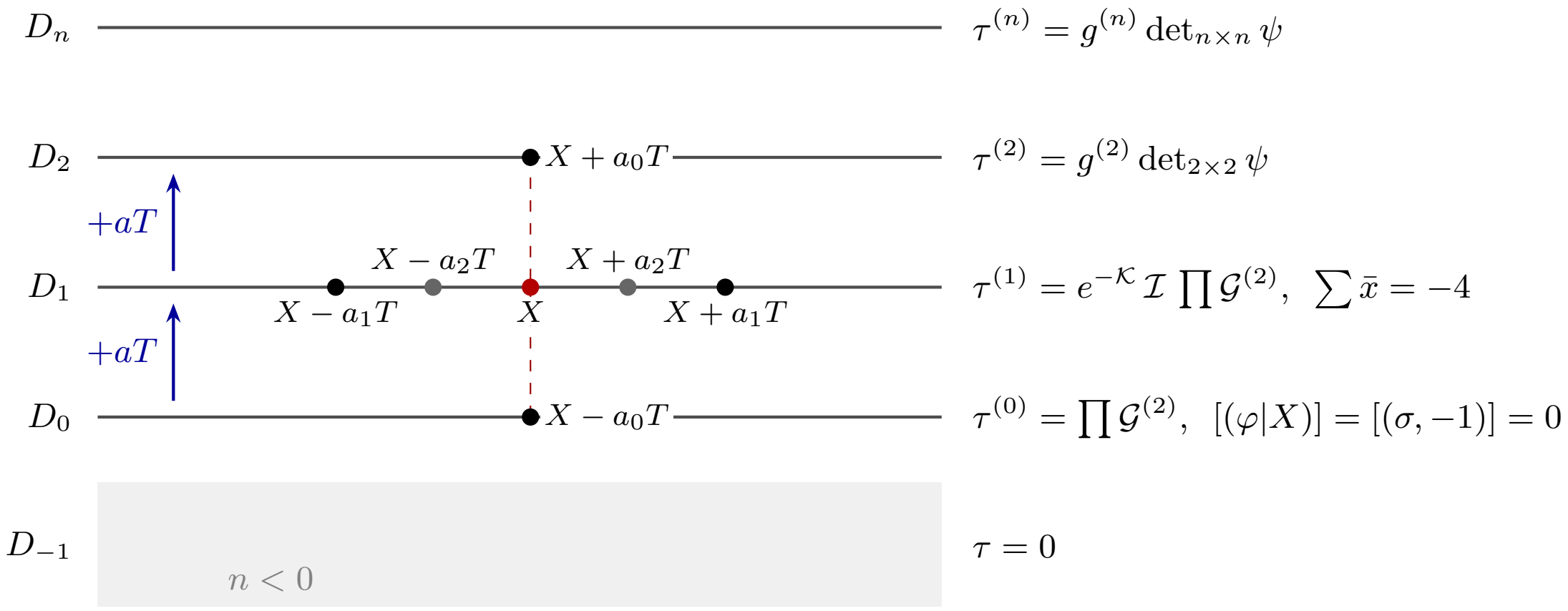
\begin{figure}[t]
\centering
\begin{tikzpicture}[font=\footnotesize,
  pt/.style={circle,fill=#1,inner sep=1.6pt},pt/.default=black,
  ar/.style={-{Stealth[length=5pt]},thick}]
\foreach \n/\y in {-1/-1.2,0/0,1/1.2,2/2.4,n/3.6}{
  \draw[thick,black!70] (-2.2,\y) -- (5.6,\y);
  \node[anchor=east] at (-2.3,\y) {$D_{\n}$};}
\node[anchor=west,align=left] at (5.75,-1.2) {$\tau=0$};
\node[anchor=west,align=left] at (5.75,0) {$\tau^{(0)}=\prod\mathcal G^{(2)}$, \ $[(\varphi|X)]=[(\sigma,-1)]=0$};
\node[anchor=west,align=left] at (5.75,1.2) {$\tau^{(1)}=e^{-\mathcal K}\,\mathcal I\,\prod\mathcal G^{(2)}$, \ $\sum\bar x=-4$};
\node[anchor=west,align=left] at (5.75,2.4) {$\tau^{(2)}=g^{(2)}\det_{2\times2}\psi$};
\node[anchor=west,align=left] at (5.75,3.6) {$\tau^{(n)}=g^{(n)}\det_{n\times n}\psi$};
\fill[black!6] (-2.2,-1.75) rectangle (5.6,-0.6);
\node[black!50] at (-0.6,-1.5) {$n<0$};
\coordinate (X) at (1.8,1.2);
\draw[dashed,red!60!black] (1.8,0) -- (1.8,2.4);
\node[pt=red!70!black,label={[font=\scriptsize,fill=white,inner sep=1pt]below=1pt:$X$}] at (X) {};
\node[pt,label={[font=\scriptsize,fill=white,inner sep=1pt]below=1pt:$X-a_1T$}] at (0.0,1.2) {};
\node[pt,label={[font=\scriptsize,fill=white,inner sep=1pt]below=1pt:$X+a_1T$}] at (3.6,1.2) {};
\node[pt=black!60,label={[font=\scriptsize,fill=white,inner sep=1pt]above=1pt:$X-a_2T$}] at (0.9,1.2) {};
\node[pt=black!60,label={[font=\scriptsize,fill=white,inner sep=1pt]above=1pt:$X+a_2T$}] at (2.7,1.2) {};
\node[pt,label={[font=\scriptsize,fill=white,inner sep=1pt]right=1pt:$X+a_0T$}] at (1.8,2.4) {};
\node[pt,label={[font=\scriptsize,fill=white,inner sep=1pt]right=1pt:$X-a_0T$}] at (1.8,0) {};
\draw[ar,blue!60!black] (-1.5,0.15) -- node[left]{$+aT$} (-1.5,1.05);
\draw[ar,blue!60!black] (-1.5,1.35) -- node[left]{$+aT$} (-1.5,2.25);
\end{tikzpicture}
\caption{The domain of the hypergeometric $\tau$-function. The hyperplanes $D_n$ are labeled by $(\varphi|X)=(n\tau+\sigma,-n-1)$, and a step $aT$ with $(\varphi|a)=1$ moves $D_n$ to $D_{n+1}$. The function vanishes for $n<0$, and on $D_0$ the bracket $[(\varphi|X)]$ vanishes by (\ref{eq:brzero}). The stencil shows the Hirota equation of type $(\mathrm{II}_1)_n$ for $n=1$. It relates $\tau^{(n-1)}\tau^{(n+1)}$ to products of values on $D_n$, and determines $\tau^{(n+1)}$ from $\tau^{(n-1)}$ and $\tau^{(n)}$.}
\label{fig:tauD}
\end{figure}

Let $\varphi=\frac12(v_0+\cdots+v_7)$ be the highest root. We take the domain
\begin{equation}\label{eq:Dn}
D=\bigsqcup_{n\in\Z}D_n,\qquad D_n=\Big\{X\ \Big|\ \sum_ix_i=2(n\tau+\sigma),\ \sum_i\bar x_i=-2(n+1)\Big\},
\end{equation}
i.e.\ $(\varphi|X)=(n\tau+\sigma,-n-1)$. A shift by $aT$ with $(\varphi|a)=1$ maps $D_n$ to $D_{n+1}$. The constant $-1$ in the discrete part is fixed by two requirements. First, $D_1$ carries the balancing condition (\ref{eq:bal8}). Second, on $D_0$ one has $[(\varphi|X)]=[(\sigma,-1)]=0$ by (\ref{eq:brzero}). In \cite{Kels:2018xnf} the discrete part of $D_n$ is $n+r-1$, and the same vanishing comes from their bracket. The domain is shown in Figure~\ref{fig:tauD}.

The $C_3$-frames form four $W(E_7)$-orbits, denoted $(\mathrm I)$, $(\mathrm{II}_0)$, $(\mathrm{II}_1)$ and $(\mathrm{II}_2)$ in \cite{Noumi:2016tau}. Accordingly (\ref{eq:Hirota}) splits into four families of equations $(\mathrm I)_{n+\frac12}$, $(\mathrm{II}_0)_n$, $(\mathrm{II}_1)_n$ and $(\mathrm{II}_2)_n$. The frame argument of \cite{Kels:2018xnf} that the equations $(\mathrm{II}_1)_n$ imply $(\mathrm I)_{n+\frac12}$, $(\mathrm{II}_0)_{n+1}$ and $(\mathrm{II}_2)_n$ uses only the three-term identity. By (\ref{eq:threeterm}) the algebraic identity is available here as well. Its use on the shifted domain requires tracking the frame cosets.

\subsection{A determinant formula for the hypergeometric \texorpdfstring{$\tau$}{tau}-function}\label{sec:hyptau}

A $\tau$-function is called hypergeometric if it vanishes on $D_n$ for $n<0$. In the ordinary elliptic system such a function is determined by its restrictions to $D_0$ and $D_1$ \cite{Noumi:2016tau,Masuda:2011E8}. We fix the $C_3$-frame of type $(\mathrm{II}_1)$
\[
a_0=\tfrac12(v_0+v_1+v_2+v_3),\qquad a_1=\tfrac12(v_0+v_1-v_2-v_3),\qquad a_2=\tfrac12(v_0-v_1+v_2-v_3),
\]
and define
\begin{equation}\label{eq:psi}
\psi(X)=\mathcal I(\tilde x,\tilde{\bar x}),\qquad \psi^{(n)}_{ij}(X)=\psi\big(X+v^{(n)}_{ij}T\big),\qquad v^{(n)}_{ij}=(1-n)a_0+(n+1-i-j)a_1+(j-i)a_2,
\end{equation}
with $(\tilde x,\tilde{\bar x})$ given by (\ref{eq:tildex}). For $X\in D_n$ all points $X+v^{(n)}_{ij}T$ lie in $D_1$, where (\ref{eq:WE7}) holds.

The normalization factors are built from $\mathcal G^{(2)}$, the quadratic form
\[
\mathcal K(X)=2\pi i\Big(\frac{(x|x)}{2\tau}+\frac{\sigma+\tau-1}{2}\,(\bar x|\bar x)\Big),
\]
and theta functions. Let $\kappa(Y)=e^{2\pi i\ell(Y)}e^{4\pi i\mathsf q(Y)}$, $\tilde A_k=\tilde x_k+\sigma\tilde{\bar x}_k$ and $\delta=\tau-\sigma$. The step $T$ shifts $\tilde A_k$ by $\delta$. We define
\begin{equation}\label{eq:normf}
\begin{aligned}
G^{(n)}(X)&=\prod_{i\le3<j}\mathcal G^{(2)}\big((1-n)\tau+x_i+x_j,\,\bar x_i+\bar x_j+n-1\big)\prod_{\substack{i<j\le3\\ \text{or }4\le i<j}}\mathcal G^{(2)}\big(\tau+x_i+x_j,\,\bar x_i+\bar x_j-1\big),\\
e^{(n)}(X)&=(p^2q)^{\binom n2}\,e^{-n\mathcal K(X)},\\
d^{(n)}(X)&=\prod_{i=1}^n\Big[\prod_{l=0}^{n-i-1}\kappa(\tilde X_0+lT)\,\kappa(\tilde X_1+lT)\prod_{l=0}^{i-2}\kappa(\tilde X_3+lT)\,\kappa(\tilde X_2+lT)\Big]\\
&\quad\times\prod_{1\le i<j\le n}\mathsf o\big(\tilde A_3+(i-1)\delta\pm(\tilde A_0+(n-j)\delta)\big)\,\mathsf o\big(\tilde A_2+(i-1)\delta\pm(\tilde A_1+(n-j)\delta)\big),
\end{aligned}
\end{equation}
and $g^{(n)}=e^{(n)}G^{(n)}/d^{(n)}$. Following \cite{Kels:2018xnf}, we conjecture that the function
\begin{equation}\label{eq:taun}
\tau(X)\big|_{D_n}=\tau^{(n)}(X)=
\begin{cases}
g^{(n)}(X)\,\det\big(\psi^{(n)}_{ij}(X)\big)_{i,j=1}^n, & n\ge0,\\
0, & n<0,
\end{cases}
\end{equation}
is a hypergeometric $\tau$-function on $D$, i.e.\ it satisfies (\ref{eq:Hirota}), and each $\tau^{(n)}$ is invariant under $W(E_7)$. Its first two members are
\begin{equation}\label{eq:tau01}
\begin{aligned}
\tau^{(0)}(X)&=\prod_{0\le i<j\le7}\mathcal G^{(2)}\big(\tau+x_i+x_j,\,\bar x_i+\bar x_j-1\big),\\
\tau^{(1)}(X)&=e^{-\mathcal K(X)}\,\mathcal I(x,\bar x)\prod_{0\le i<j\le7}\mathcal G^{(2)}\big(x_i+x_j,\,\bar x_i+\bar x_j\big).
\end{aligned}
\end{equation}
The second form of $\tau^{(1)}$ follows from (\ref{eq:WE7}) and from the recurrence (\ref{eq:G2rec}), which can be written as $\mathcal G^{(2)}(\tau+x,\bar x-1)=\mathcal G(x,\bar x)\,\mathcal G^{(2)}(x,\bar x)$. The function $\tau^{(1)}$ is manifestly symmetric under the permutations of the eight parameters. In the setting of \cite{Noumi:2016tau}, the initial data determine the hypergeometric solution. Uniqueness for the present lens determinant requires the corresponding recursion on the shifted domain $D$. As in the construction of Kels and Yamazaki, we expect that $\tau^{(n)}$ is not identically zero for $n\ge0$. Compared with that construction, the normalization does not contain the factors $\gamma^+_\tau$. These factors are invariant under the steps $T$ and cancel in all ratios there, while here $\mathcal G^{(2)}$ already has the full reflection property (\ref{eq:G2refl}).

The determinant (\ref{eq:taun}) can be written as a multiple sum/integral. The shifts $v^{(n)}_{ij}T$ act on $\tilde X$ as $\tilde v^{(n)}_{ij}T$ with $\tilde v^{(n)}_{ij}=(n-i)v_0+(n-j)v_1+(j-1)v_2+(i-1)v_3$. By (\ref{eq:Grec}) each $\psi^{(n)}_{ij}$ is the sum/integral of the integrand of $\mathcal I(\tilde x,\tilde{\bar x})$ times a product of lens theta functions of the form $f_i(Z)g_j(Z)$. The Cauchy-Binet formula and the elliptic Krattenthaler determinant of Warnaar \cite{Warnaar:2002sum}\footnote{For related elliptic determinant evaluations, see Rosengren and Schlosser \cite{Rosengren:2006det}.} then give
\begin{equation}\label{eq:taunint}
\begin{aligned}
\tau^{(n)}(X)&=e^{(n)}G^{(n)}\,\frac{1}{n!}\Big(\frac{(p^r;p^r)_\infty(q^r;q^r)_\infty}{2}\Big)^n\\
&\quad\times\sum_{m_1,\ldots,m_n}\int_{[0,1]^n}\prod_{1\le k<l\le n}\vartheta_\sigma(\pm Z_k\pm Z_l)\prod_{k=1}^n\frac{\prod_{i=0}^7\mathcal G(\tilde x_i\pm z_k,\tilde{\bar x}_i\pm m_k)}{\mathcal G(\pm2z_k,\pm2m_k)}\,dz_k ,
\end{aligned}
\end{equation}
where $Z_k=(z_k,m_k)$ and the product $\vartheta_\sigma(\pm Z_k\pm Z_l)$ runs over the four choices of signs. Thus $\tau^{(n)}$ is an $n$-fold sum/integral with theta function interactions, as in \cite{Kels:2018xnf}. The factor $d^{(n)}$ is the analogue of the corresponding factor there. It collects the prefactors of Warnaar's formula for the two theta determinants.

\begin{table}[t]
\centering
\small
\renewcommand{\arraystretch}{1.25}
\begin{tabular}{@{}lll@{}}
\toprule
 & lens space $L(r,1)$ \cite{Kels:2018xnf} & lens space $L(r,-1)$, this section\\
\midrule
residue condition & $a-c\equiv m$ & $a+c\equiv y$\\
inversion & $\Gamma(\sigma+\tau-z,-\bar z)\,\Gamma(z,\bar z)=1$ & $\mathcal G(\sigma+\tau-z,-y-2)\,\mathcal G(z,y)=1$\\
recurrence along $T$ & $\Gamma(z+\tau,\bar z+1)=\theta_\sigma\,\Gamma$ & $\mathcal G(z+\tau,y-1)=\vartheta_\sigma\,\mathcal G$\\
lattice step & $T=(\tau,1)$ & $T=(\tau,-1)$\\
bracket & $e^{\pi i(\bar z-z)/r}\theta_\sigma(z,\bar z)$ & $e^{2\pi i(\bar zz-\tau\bar z^2/2)}\,\mathsf o(z+\sigma\bar z)$\\
gamma functions of higher order & $\Gamma^+_\sigma$ and $\Gamma^+_{\sigma\tau}$ & $\mathcal G^{(2)}$ only\\
balancing of $\mathcal I$ & $\sum x=2(\sigma+\tau)$, $\sum\bar x=2r$ & $\sum x=2(\sigma+\tau)$, $\sum\bar x=-4$\\
$W(E_7)$ shift of the labels & $\bar x_i+\frac r2-\frac12\sum_{h(i)}\bar x_j$ & $\bar x_i-1-\frac12\sum_{h(i)}\bar x_j$\\
discrete part of $D_n$ & $(\varphi|\bar x)=n+r-1$ & $(\varphi|\bar x)=-n-1$\\
constant in $e^{(n)}$ & $e^{\frac{2\pi i}{r}(\sigma+1)\binom n2}$ & $(p^2q)^{\binom n2}$\\
half-integer labels & shifted summation variable & sector $\nu=\frac12$\\
\bottomrule
\end{tabular}
\caption{Lens $\tau$-functions of the elliptic Painlev\'e equation on $L(r,1)$ and on $L(r,-1)$.}
\label{tab:tau}
\end{table}

\section{Concluding remarks}\label{sec:concl}

We proved the elliptic beta integral (\ref{eq:ellbeta}) on $L(r,-1)\times S^1$ for the elliptic lift $\mathcal G_r$ of the sum-residue block of \cite{Cetin:2026ctu}, by adapting the method of Spiridonov \cite{Spiridonov:2004short}. From it we obtained the $W(E_7)$ transformation (\ref{eq:E7mult}) and a lens version of the $W(F_4)$ symmetry (\ref{eq:F4}), which takes the form of S-duality for the $\mathcal N=1$ lens index of the $SU(2)$ theory with four flavors. The limits of the beta integral give the lens hyperbolic beta integral and the one-loop determinants of the topologically twisted index. As $p\to0$ they give a lens Nassrallah-Rahman integral and formal lens versions of the residue limits of van de Bult and Rains, both of which are finite sums over holonomy sectors. In the gauge/YBE correspondence the beta integral gives the mirror lens master solution (\ref{eq:STRmaster}), whose two Boltzmann weights carry different R-twist charges. Its quasi-classical limit couples Q4 to a $\Z_r$ spin model (\ref{eq:STRZr}). Finally, following Kels and Yamazaki, we proposed a determinant formula for the hypergeometric $\tau$-function (\ref{eq:taun}) of the elliptic Painlev\'e equation on $L(r,-1)$.

There are several directions in which this work can be extended. The statements of Sections~\ref{sec:roots} and \ref{sec:ising} rest on asymptotic analysis and numerical checks. It would be important to prove the identification (\ref{eq:identroot}) and the constant (\ref{eq:STRCas}) for all $r$. It would also be interesting to understand the role of the two R-twist charges for the star-star relation and the Yang-Baxter equation \cite{Catak:2021coz,Mullahasanoglu:2023nes,Catak:2025hoz}.

Multi-spin versions of the master solution may follow from a lens version of the elliptic hypergeometric integrals on root systems \cite{Rosengren:2017ujl}, as for the solutions of Bazhanov and Sergeev \cite{Bazhanov:2011mz,Gahramanov:2017idz}. For a constant classical solution, it would be interesting to compare the $\Z_r$ model (\ref{eq:STRZr}) with the Kashiwara-Miwa model and with its $L(r,1)$ counterpart.

For the basic hypergeometric limits, it remains to characterize the surviving holonomy sectors for all labels and to prove the convergence bounds behind (\ref{eq:reslim}). It would also be interesting to derive (\ref{eq:lensNR}) as an identity of half-indices on $\R_+\times\C/\Z_r$, as in \cite{Dogan:2026alu}.

On the gauge theory side, it remains to check that the R-symmetry twist is compatible with $\mathcal N=2$ supersymmetry. It would be interesting to find a lens counterpart of the five-dimensional construction behind the $E_6$ enhancement \cite{Gahramanov:2013xsa}, and to construct the two-dimensional topological field theory suggested by (\ref{eq:crossing}) and compare it with the one on $L(r,1)\times S^1$ \cite{Gadde:2009kb,Benini:2011nc,Alday:2013rs,Razamat:2013jxa}. We hope to return to these questions elsewhere.

\acknowledgments
We thank Mustafa Mullahasanoglu for discussions on several topics related to this paper. This work is supported in part by the Istanbul Integrability and Stringy Topics Initiative (istringy.org). Parts of the symbolic computations and of the drafting of this paper were carried out with the assistance of AI systems. We thank Anthropic and OpenAI for access to their models through the Claude Team plan for scientists and the ChatGPT for Academic Researchers program.

\appendix
\section{Special functions}\label{app:sf}

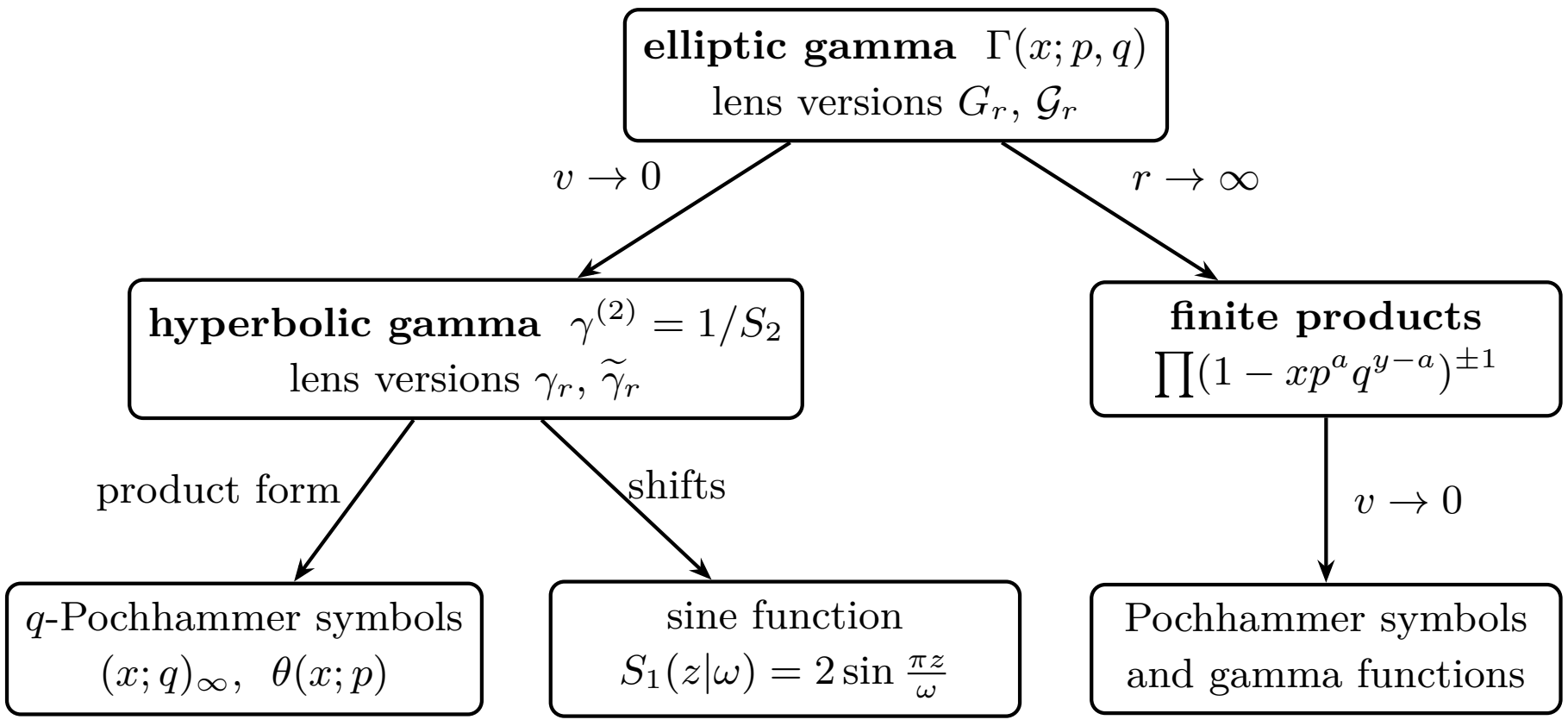
\begin{figure}[ht]
\centering
\begin{tikzpicture}[font=\footnotesize,
  bx/.style={draw,rounded corners=3pt,thick,align=flush center,inner sep=4pt,minimum width=3.6cm,fill=#1},bx/.default=white,
  ar/.style={-{Stealth[length=5pt]},thick}]
\node[bx=white] (E) at (0,0) {\textbf{elliptic gamma} \ $\Gamma(x;p,q)$\\ lens versions $G_r$, $\mathcal G_r$};
\node[bx=white] (H) at (-3.3,-2.1) {\textbf{hyperbolic gamma} \ $\gamma^{(2)}=1/S_2$\\ lens versions $\gamma_r$, $\widetilde\gamma_r$};
\node[bx=white] (T) at (3.3,-2.1) {\textbf{finite products}\\ $\prod(1-xp^aq^{y-a})^{\pm1}$};
\node[bx=white] (Q) at (-5.0,-4.4) {$q$-Pochhammer symbols\\ $(x;q)_\infty$, \ $\theta(x;p)$};
\node[bx=white] (S) at (-0.85,-4.4) {sine function\\ $S_1(z|\omega)=2\sin\frac{\pi z}{\omega}$};
\node[bx=white] (P) at (3.3,-4.4) {Pochhammer symbols\\ and gamma functions};
\draw[ar] (E) -- node[above left=1pt]{$v\to0$} (H);
\draw[ar] (E) -- node[above right=1pt]{$r\to\infty$} (T);
\draw[ar] (H) -- node[left,pos=0.45]{product form} (Q);
\draw[ar] (H) -- node[right,pos=0.4]{shifts} (S);
\draw[ar] (T) -- node[right=2pt]{$v\to0$} (P);
\end{tikzpicture}
\caption{The special functions of this paper and the limits between them.}
\label{fig:sfhier}
\end{figure}

In this appendix we collect the special functions used in the main text and their main properties. For more details on elliptic hypergeometric functions we refer to \cite{Rosengren:2016qtr,Rosengren:2017ujl}. The special functions form a hierarchy. The trigonometric and $q$-functions are the building blocks of the hyperbolic gamma function, which is in turn the building block of the lens hyperbolic gamma functions. At the top of the hierarchy is the elliptic gamma function, whose limits give all the others, see Figure~\ref{fig:sfhier}.

For $|p|,|q|<1$ the elliptic gamma function (\ref{eq:egamma}) is symmetric in $p\leftrightarrow q$ and satisfies (\ref{eq:egprop}) \cite{Ruijsenaars:1997,Felder:1999qhl}. Its poles are at $x=p^{-i}q^{-j}$ and its zeros at $x=p^{i+1}q^{j+1}$ with $i,j\ge0$. One also has $\Gamma(\sqrt{pq};p,q)=1$ and
\begin{equation}\label{eq:egres}
\lim_{x\to1}(1-x)\,\Gamma(x;p,q)=\frac{1}{(p;p)_\infty(q;q)_\infty}.
\end{equation}
For $x=e^{2\pi ivz}$, $p=e^{2\pi iv\omega_1}$, $q=e^{2\pi iv\omega_2}$ and $\Im\omega_1,\Im\omega_2>0$ one has \cite{vandeBult:2007}
\begin{equation}\label{eq:eghyp}
\Gamma\big(e^{2\pi ivz};e^{2\pi iv\omega_1},e^{2\pi iv\omega_2}\big)\ \underset{v\to0^+}{\approx}\ e^{-\frac{\pi i(2z-\omega)}{12v\omega_1\omega_2}}\,\ga(z;\omega_1,\omega_2),
\end{equation}
which is the case $r=1$ of (\ref{eq:ehlim}). The lens elliptic gamma function of \cite{Kels:2015bda} is the product with the residue condition $a-c\equiv m$. It has the two-factor form
\begin{equation}
\prod_{\substack{a,c=0\\ a-c\,\equiv\, m}}^{r-1}\Gamma\big(xp^aq^c;p^r,q^r\big)=\Gamma\big(xp^{m};p^r,pq\big)\,\Gamma\big(xq^{r-m};q^r,pq\big),\qquad 0\le m\le r-1,
\end{equation}
since the lattice $a-c\equiv m$ splits into two cones. The lattice $a+c\equiv y$ of (\ref{eq:Gell}) consists of finite anti-diagonals and has no product form of this type, but by (\ref{eq:Gquotient}) the block $G_r$ is a quotient of two elliptic gamma functions with the common nome $p/q$. Its properties are given in Section~\ref{sec:ellblock}. In the limit $r\to\infty$ only one anti-diagonal survives, and one obtains the finite products (\ref{eq:Ginf}). In the further limit $v\to0$ they become Pochhammer symbols. For example, for $y\ge0$
\[
\prod_{a=0}^{y}\frac{1}{1-e^{2\pi iv(z+a\omega_1+(y-a)\omega_2)}}\ \underset{v\to0^+}{\approx}\ \prod_{a=0}^{y}\frac{1}{-2\pi iv\,(z+a\omega_1+(y-a)\omega_2)} .
\]

\section{Derivation of the \texorpdfstring{$W(E_7)$}{W(E7)} transformation}\label{app:WE7}

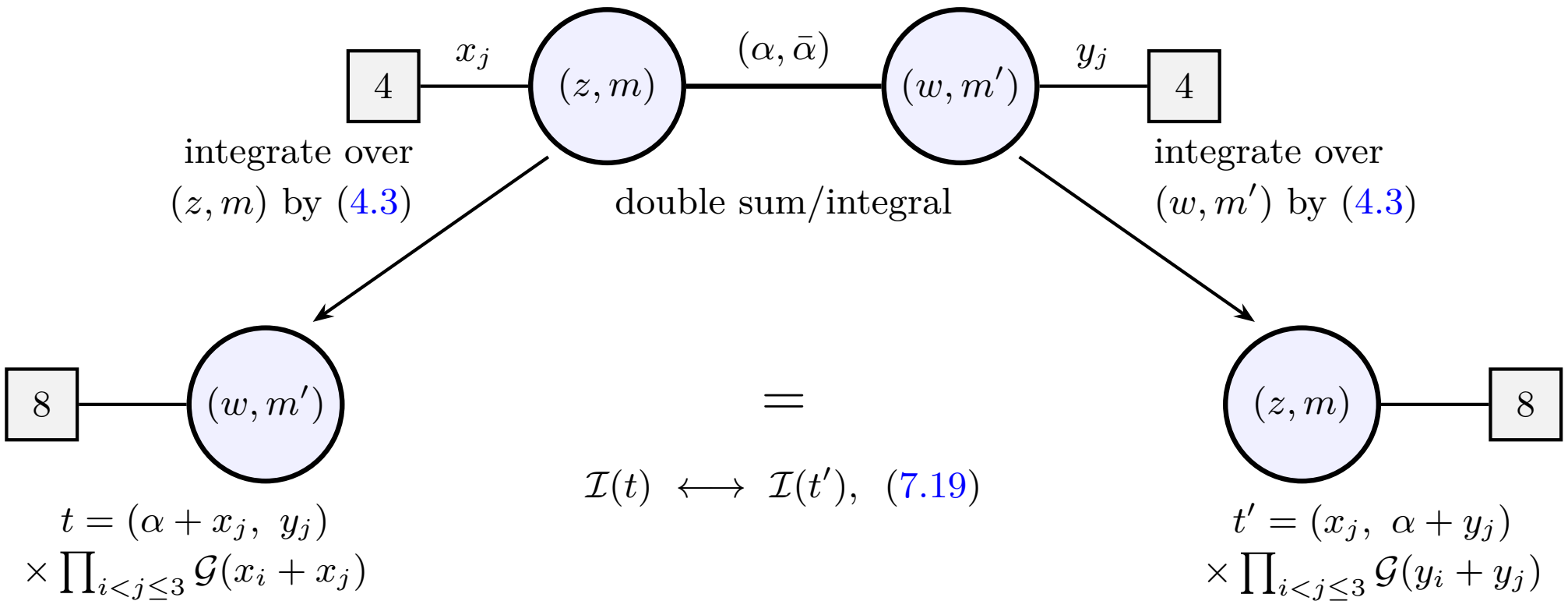
\begin{figure}[ht]
\centering
\begin{tikzpicture}[font=\footnotesize,
  gn/.style={circle,draw,very thick,fill=blue!6,minimum size=1.3cm,inner sep=1pt},
  fl/.style={rectangle,draw,thick,fill=black!5,minimum size=0.6cm,inner sep=1pt},
  ar/.style={-{Stealth[length=5pt]},thick}]
\node[gn] (Z) at (-1.5,0) {$(z,m)$}; \node[gn] (W) at (1.5,0) {$(w,m')$};
\draw[very thick] (Z) -- node[above]{$(\alpha,\bar\alpha)$} (W);
\node[fl] (FX) at (-3.4,0) {$4$}; \node[fl] (FY) at (3.4,0) {$4$};
\draw[thick] (FX) -- node[above]{$x_j$} (Z); \draw[thick] (W) -- node[above]{$y_j$} (FY);
\node at (0,-1.0) {double sum/integral};
\begin{scope}[xshift=-4.4cm,yshift=-2.7cm]
\node[gn] (W1) at (0,0) {$(w,m')$}; \node[fl] (F1) at (-1.9,0) {$8$};
\draw[thick] (F1) -- (W1);
\node[align=flush center] at (-0.6,-1.25) {$t=(\alpha+x_j,\ y_j)$\\ $\times\prod_{i<j\le3}\mathcal G(x_i+x_j)$};
\end{scope}
\begin{scope}[xshift=4.4cm,yshift=-2.7cm]
\node[gn] (Z1) at (0,0) {$(z,m)$}; \node[fl] (F2) at (1.9,0) {$8$};
\draw[thick] (Z1) -- (F2);
\node[align=flush center] at (0.6,-1.25) {$t'=(x_j,\ \alpha+y_j)$\\ $\times\prod_{i<j\le3}\mathcal G(y_i+y_j)$};
\end{scope}
\draw[ar] (-2.0,-0.6) -- node[above left,align=right]{integrate over\\ $(z,m)$ by (\ref{eq:ellbeta})} (-4.0,-2.0);
\draw[ar] (2.0,-0.6) -- node[above right,align=left]{integrate over\\ $(w,m')$ by (\ref{eq:ellbeta})} (4.0,-2.0);
\node at (0,-2.7) {\Large$=$};
\node at (0,-3.4) {$\mathcal I(t)\ \longleftrightarrow\ \mathcal I(t')$, \ (\ref{eq:WE7})};
\end{tikzpicture}
\caption{Derivation of the $W(E_7)$ transformation. The double sum/integral is the lens index of an $SU(2)\times SU(2)$ theory with a bifundamental chiral multiplet and four fundamental chiral multiplets at each node. Each node has six fundamental chiral multiplets, so either node can be integrated out by the elliptic beta integral. The result is the eight-parameter sum/integral (\ref{eq:I8}) for the remaining node, with the parameters $t$ or $t'$. The discrete labels $(\bar x_j,\bar\alpha,\bar y_j)$ accompany the continuous parameters and are not shown.}
\label{fig:WE7}
\end{figure}

In this appendix we derive (\ref{eq:WE7}) from the elliptic beta integral (\ref{eq:ellbeta}), following the method of \cite{Spiridonov:2003theta,Rains:2005lkc}. The logic is shown in Figure~\ref{fig:WE7}.

We use the additive notation of Section~\ref{sec:tau}. Let $\alpha\in\C$ and $x,y\in\C^4$ with
\[
2\alpha+\sum_{j=0}^3x_j=2\alpha+\sum_{j=0}^3y_j=\sigma+\tau,
\]
and let $\bar\alpha$, $\bar x$, $\bar y$ be labels with $2\bar\alpha+\sum_j\bar x_j=2\bar\alpha+\sum_j\bar y_j=-2$. Consider the double sum/integral
\[
\sum_{m,m'}\int dz\,dw\ \mathcal G(\alpha\pm z\pm w,\bar\alpha\pm m\pm m')\,
\frac{\prod_{j=0}^3\mathcal G(x_j\pm z,\bar x_j\pm m)\,\mathcal G(y_j\pm w,\bar y_j\pm m')}{\mathcal G(\pm2z,\pm2m)\,\mathcal G(\pm2w,\pm2m')} ,
\]
where the sums over $m$ and $m'$ run over the same representatives as in (\ref{eq:I8}), and the signs in the first factor take all four values.

Let us first evaluate the sum/integral over $(z,m)$. Its six parameters are $(\alpha\pm w,\bar\alpha\pm m')$ and $(x_j,\bar x_j)$, $j=0,\ldots,3$. They satisfy the balancing conditions (\ref{eq:ellbal}), so (\ref{eq:ellbeta}) gives
\[
\mathcal G(2\alpha,2\bar\alpha)\prod_{0\le i<j\le3}\mathcal G(x_i+x_j,\bar x_i+\bar x_j)\ \times\ \mathcal G(\alpha+x_j\pm w,\bar\alpha+\bar x_j\pm m')\text{ for }j=0,\ldots,3 ,
\]
up to the factor $\mathcal G(\pm2w,\pm2m')^{-1}$ which is not affected. The remaining sum/integral over $(w,m')$ is $\mathcal I(t,\bar t)$ with the eight parameters
\[
(t,\bar t)=\big(\alpha+x_j,\ \bar\alpha+\bar x_j;\ y_j,\ \bar y_j\big)_{j=0,\ldots,3}.
\]
Evaluating first the sum/integral over $(w,m')$ one obtains the same expression with $x$ and $y$ exchanged, i.e.\ $\mathcal I(t',\bar t')$ with $(t',\bar t')=(x_j,\bar x_j;\alpha+y_j,\bar\alpha+\bar y_j)$.

The two results are equal. After the cancellation of $\mathcal G(2\alpha,2\bar\alpha)$ one obtains
\[
\mathcal I(t,\bar t)=\mathcal I(t',\bar t')\,\frac{\prod_{0\le i<j\le3}\mathcal G(y_i+y_j,\bar y_i+\bar y_j)}{\prod_{0\le k<l\le3}\mathcal G(x_k+x_l,\bar x_k+\bar x_l)} .
\]
The parameters $(t,\bar t)$ satisfy (\ref{eq:bal8}). Since $\sum_{j\le3}t_j=4\alpha+\sum_jx_j=\sigma+\tau+2\alpha$ and $\sum_{j\le3}\bar t_j=2\bar\alpha-2$, one has $t_i+\frac{\sigma+\tau}{2}-\frac12\sum_{j\le3}t_j=x_i$ and $\bar t_i-1-\frac12\sum_{j\le3}\bar t_j=\bar x_i$, and in the same way for the second half. In other words, $(t',\bar t')$ is obtained from $(t,\bar t)$ by (\ref{eq:tildex}). In the numerator $y_i+y_j$ are the sums of pairs of $t$ in the second half. In the denominator we use
\[
\mathcal G(x_k+x_l,\bar x_k+\bar x_l)^{-1}=\mathcal G(t_i+t_j,\bar t_i+\bar t_j),\qquad \{i,j,k,l\}=\{0,1,2,3\},
\]
which is the inversion relation of $\mathcal G$, since $x_k+x_l=\sigma+\tau-t_i-t_j$ and $\bar x_k+\bar x_l=-2-\bar t_i-\bar t_j$. This gives (\ref{eq:WE7}) for $(t,\bar t)$. Conversely, every balanced set of eight parameters is of this form, with $2\alpha=\sum_{j\le3}t_j-\sigma-\tau$ and $2\bar\alpha=\sum_{j\le3}\bar t_j+2$. If $\sum_{j\le3}\bar t_j$ is odd, then $\bar\alpha\in\Z+\frac12$, and the inner beta integral is used in the sector $\nu=\frac12$. This is the reason why (\ref{eq:WE7}) relates the two sectors.

\bibliographystyle{utphys}
\bibliography{refs}

\end{document}